\documentclass[prb,aps,nofootinbib,amssymb,twocolumn,superscriptaddress,10pt]{revtex4-2}

\usepackage[utf8]{inputenc}
\usepackage{hyperref}
\usepackage{graphicx,xcolor} 
\usepackage{amsmath}
\usepackage{braket}
\usepackage{float}
\usepackage{mdframed}
\usepackage{comment}
\usepackage[normalem]{ulem}

\begin{document}

\title{Exact matrix product states for fractional Chern insulators in ideal bands}

\author{Carolina Paiva}
\thanks{These authors contributed equally.}
\affiliation{Raymond and Beverly Sackler School of Physics and Astronomy, Tel Aviv University, Tel Aviv 6997801, Israel}
\author{Andreas Feuerpfeil}
\thanks{These authors contributed equally.}
\affiliation{Institut f\"ur Theoretische Physik und Astrophysik, Julius-Maximilians-Universit\"at W\"urzburg, Am Hubland, Campus S\"ud, 97074 W\"urzburg, Germany}
\affiliation{W\"urzburg--Dresden Cluster of Excellence ctd.qmat, 97074 W\"urzburg and 01062 Dresden, Germany}
\affiliation{Center for Computational Quantum Physics, Flatiron Institute, 162 5th Avenue, New York, NY 10010, USA}
\author{Benoit Estienne}
\affiliation{Sorbonne Universit\'{e}, CNRS, Laboratoire de Physique Th\'{e}orique et Hautes \'{E}nergies, LPTHE, F-75005 Paris, France}
\author{Raquel Queiroz}
\affiliation{Department of Physics, Columbia University, New York, NY 10027, USA}
\affiliation{Center for Computational Quantum Physics, Flatiron Institute, 162 5th Avenue, New York, NY 10010, USA}
\author{Ronny Thomale}
\affiliation{Institut f\"ur Theoretische Physik und Astrophysik, Julius-Maximilians-Universit\"at W\"urzburg, Am Hubland, Campus S\"ud, 97074 W\"urzburg, Germany}
\affiliation{W\"urzburg--Dresden Cluster of Excellence ctd.qmat, 97074 W\"urzburg and 01062 Dresden, Germany}
\author{Roni Ilan}
\affiliation{Raymond and Beverly Sackler School of Physics and Astronomy, Tel Aviv University, Tel Aviv 6997801, Israel}
\author{Nicolas Regnault}
\affiliation{Center for Computational Quantum Physics, Flatiron Institute, 162 5th Avenue, New York, NY 10010, USA}
\affiliation{Laboratoire de Physique de l'\'{E}cole normale sup\'{e}rieure, ENS, Universit\'{e} PSL, CNRS, Sorbonne Universit\'{e}, Universit\'{e} Paris-Diderot, Sorbonne Paris Cit\'{e}, F-75005 Paris, France}
\author{Valentin Cr\'epel}
\affiliation{Department of Physics, University of Toronto, 60 St. George Street, Toronto, ON, M5S 1A7, Canada}

\begin{abstract}
We derive an exact matrix product state (MPS) for the conformal field theory (CFT) model states of fractional Chern insulators in ideal Chern bands with Chern number one. The holomorphic structure of ideal bands allows the CFT construction to be carried out in a hybrid Wannier basis. By absorbing the K\"ahler potential, which encodes the nonunitary transformation between Landau-level and hybrid Wannier orbitals, into the measure of the CFT correlator, we obtain an exact MPS representation on the torus and infinite cylinder. 
Focusing on the Laughlin state, we investigate how nonuniform quantum geometry affects the orbital entanglement spectrum, entanglement entropy, and correlation length. The exact MPS construction provides analytical insight into these numerical results. In particular, it shows that the orbital entanglement spectrum is, to a first approximation, a folded version of the lowest Landau level spectrum, and that a large K\"ahler modulation only reorganizes the higher entanglement levels while preserving the low-lying structure. The entanglement entropy develops a dependence on the position of the orbital cut within the magnetic unit cell, which we relate to the modulation of the local orbital occupation. While the correlation length remains of the order of its lowest Landau level value throughout, it exhibits a kink arising from an incommensurate-commensurate transition due to the locking of the intrinsic density oscillations of the Laughlin liquid to the magnetic unit cell.
\end{abstract}

\maketitle

\section{Introduction}\label{sec:introduction}

Fractional Chern insulators (FCIs) are the zero-magnetic field analogs of the fractional quantum Hall (FQH) states, realizing fractionalized topological phases without the need for an external magnetic field~\cite{Neupert2011Quantum,Sheng2011quantum,RegnaultBernevig2011Chern,Tang2011High-Temperature,Sun2011Flatbands,BergholtzLiu2013Flat,Parameswaran2013quantum}. After more than a decade as a primarily theoretical pursuit, FCIs have become an experimental reality, first in twisted MoTe$_2$~\cite{cai2023signatures,zeng2023integer,park2023observation,Xu2023FCItMoTe2} and soon after in rhombohedral multilayer graphene~\cite{Lu2024PGexp,Aronson2025DisplacementFCI,Xiaobohexa2025,Choi_tetralayer2024}. These FCIs go beyond simple lattice realizations of FQH states: they can host phenomena with no direct Landau-level analog, such as dispersive anyons~\cite{barkeshli2009structure, cheng2016a, bultinck2018a, Shi2025,goncalves2025,xiaodong2024, liu2025,schleith2025,iyer2026dispersionanyonblochbands} with potential implications for anyonic superconductivity~\cite{laughlin1988a, fetter1989a, lee1989a, chen1989a, halperin1989a, kim2025topological, divic2025a, Pichler_2025, kuhlenkamp2025robust, nosov2026anyon, chen26, shi2026superconductivity, wang2025chiralsuperconductivitynearfractional, roth2026large}, and allow for direct coupling to superconductors~\cite{jia2024superconductivity,jia2025anomalous}, opening routes toward non-Abelian physics~\cite{vaezi2014superconducting,mong2014universal,lindner2012fractionalizing,crepel2024attractive,clarke2013exotic,gul2022andreev}.
These developments have renewed the demand for controlled analytical and numerical tools adapted to Chern bands, whose quantum geometry generically differs from that of Landau levels~\cite{PhysRevB.88.035101,Roy_2014,Jackson_2015,Bauer_2016,PhysRevB.96.165150,PhysRevB.93.155155,Kwan_2024,Wu_2024,Cano_2026}.

Much of our understanding of the FQH effect has been built around explicit model wave functions, starting with the Laughlin state~\cite{laughlin1983anomalous}. A large class of these states can be expressed as correlators of vertex operators in a chiral conformal field theory (CFT)~\cite{Moore_1991,Nielsen_2012,Tu_2014}. 
This perspective provides a powerful bridge between microscopic wave functions and universal topological properties~\cite{hansson2017quantum}. Indeed, the same chiral CFT that generates the bulk wave function also describes the gapless edge excitations of the topological phase, providing a striking manifestation of the bulk-boundary correspondence~\cite{Moore_1991,Read_1996,Read:2007cv,Wen_2012,hansson2017quantum}.
The CFT construction also provides a direct route to large-scale numerical simulations through exact matrix-product-state (MPS) representations of FQH model states~\cite{cirac2010infinite,Mong_2012,Bernevig_2013,Bernevig_2013_2}.
Expanding the CFT correlator in a one-dimensional basis of Landau orbitals produces matrices acting on the Hilbert space of the underlying CFT. The auxiliary space of the resulting MPS can therefore be naturally identified with the Hilbert space of the edge theory itself, providing a direct link between local entanglement and universal topological properties~\cite{Pollman_2013}. Exact MPS constructions thus provide simultaneous access to microscopic wave functions~\cite{Mong_2012,Bernevig_2013,Bernevig_2013_2}, entanglement properties~\cite{Pollman_2013,Benoit_2019}, and universal topological data~\cite{Pollman_2013}, and have been developed for a wide range of FQH states, including non-Abelian quasiholes~\cite{Bernevig_2015,Fagerlund2025}, multicomponent states~\cite{Crepel_2018}, the Haldane--Rezayi state~\cite{Benoit_2019}, quasielectrons~\cite{Kjall_2018,nielsen2018quasielectrons}, and interfaces between topological phases~\cite{Crepel2019a,Crepel2019b,Regnault_2019,jaworowski2020model}.

For generic Chern bands, however, this framework does not carry over directly. The CFT construction relies on the holomorphic structure of lowest-Landau-level wave functions and on their associated one-dimensional orbital representation in the Landau gauge. Bloch states in a generic Chern band generally lack both of these features.
Ideal Chern bands~\cite{claassen2015position,Mera_2021,mera2021engineering,Mera_2021_2,Jie_2021,Jie_2023,Parker_2023,Crepel_2023,Mera_2024,wang_2025,Wang_2026} constitute a notable exception. By construction, they are endowed with a momentum-independent complex structure and can be shown to support exact zero-energy Laughlin-like states for suitable short-range interactions~\cite{Ashvin_2020,Jie_2021,Jie_2023}. Ideal bands are realized exactly in the chiral limit of twisted bilayer graphene and are approached in a variety of moir\'e and strained-graphene platforms~\cite{Ashvin_2020,Devakul_2021,crepel2023chiral,MoralesDuran_2023,Eslam_2023,Fu_2023,crepel2024chiral,Dong_2023,Ledwith_2025,ding2025topologically}, where deviations from ideality provide a useful diagnostic for FCI stability~\cite{Roy_2014,Jackson_2015,Parker_2021,MoralesDuran_2023,Cano_2026}.

Crucially for the purpose of this work, an ideal band with Chern number $1$ can be mapped to a lowest Landau level in a periodic, spatially modulated magnetic field~\cite{Crepel_2023}. Its single-particle Bloch states retain the holomorphic structure of Landau-level wave functions, dressed by a periodic K\"ahler factor that encodes the nonuniform quantum geometry. The Moore--Read construction of the many-body wave function can therefore still be formulated using the local holomorphic coordinates of the ideal band. What is less obvious is whether the usual passage from the CFT correlator to an exact MPS in the orbital occupation basis also carries over to the ideal band, since the ideal-band orbitals are related to Landau-level orbitals by a nonunitary transformation.

In this work, we answer this question by deriving an exact MPS representation for any CFT-derived model states in an ideal Chern band, focusing for concreteness on the Laughlin state. The key observation is that ideal bands retain the holomorphic structure necessary for the CFT construction (as reviewed in Sec.~\ref{sec:idealbands}), provided one works in the appropriate one-dimensional basis of hybrid Wannier orbitals. We first construct this basis from the eigenstates of the band-projected exponentiated position operator, obtaining the ideal-band analog of the Landau-gauge orbital representation (Sec.~\ref{sec:One-dimensional representation: hybrid Wannier basis}). We then show that the nonunitary transformation relating hybrid Wannier and Landau orbitals can be absorbed into the measure of the auxiliary CFT correlator. As a result, the ideal-band vertex operators are expressed as geometry-dependent linear combinations of their Landau-level counterparts, yielding an exact MPS construction for the Laughlin state in an ideal band (Secs.~\ref{sec:Model states and their matrix-product-state representation} and~\ref{sec:Exact Matrix Product State for the ideal band}). This construction leads to several direct consequences (Sec.~\ref{sec:results}). 
Expressed in their respective hybrid Wannier bases, the ideal-band and FQH Laughlin states have the same CFT Hilbert space as their MPS auxiliary space, differing only through geometry-dependent weights on the vertex modes. 

The resulting MPS also gives access to the infinite cylinder, where it provides an exact reference against which iDMRG can be benchmarked. Its analytical structure explains the folding of the orbital entanglement spectrum and relates the dependence of the entanglement entropy on the position of the cut to the local orbital occupation near the cut. We complement our study with a transfer-matrix analysis of the correlation length on converged iDMRG results. The correlation length remains largely independent of the K\"ahler modulation amplitude, so no correlation length diverges as it is tuned, consistent with the absence of a phase transition. It nevertheless shows a pronounced minimum at intermediate modulation, which we interpret as an incommensurate-to-commensurate transition due to the locking of the intrinsic density oscillations of the Laughlin liquid to the magnetic unit cell. At large modulation it approaches that of a lattice Laughlin state, to which the ideal-band state reduces in the strong-modulation limit.

\section{Review of Ideal Bands}\label{sec:idealbands}

\subsection{Definitions}
\label{subsec:definitions}

We consider a two-dimensional system whose Hamiltonian is invariant under translations by a Bravais lattice generated by the primitive vectors
$(\mathbf{a}_1,\mathbf{a}_2)$. We assume that the single-particle spectrum contains a spectrally isolated band spanned by Bloch states
$\phi_{\mathbf{k}}$ satisfying
\begin{equation}
\phi_{\mathbf{k}}(\mathbf r+\mathbf{a}_j)
=
e^{2\pi i k_j}\phi_{\mathbf{k}}(\mathbf r),
\qquad
k_{j=1,2}\in[0,1).
\end{equation}

We next recall the geometric conditions that will be relevant below. 
A band is called K\"ahler if its Bloch states admit a holomorphic
representative in momentum space, up to normalization and gauge choice~\cite{mera2021engineering, Mera_2021, Mera_2021_2,wang_2025,Wang_2026}. 
Equivalently, the band projector defines a holomorphic map from the
Brillouin zone to the projective Hilbert space~\cite{Mera_2021}. 
Geometrically, this
is equivalent to the saturation of the determinant bound condition
\begin{equation}
2\sqrt{\det g(\mathbf{k})}
=
|\Omega(\mathbf{k})|,
\label{eq:determinant_bound_saturation}
\end{equation}
which is a condition that relates the determinant of the quantum metric of the band, $g(\mathbf{k})$, with the absolute value of the Berry curvature $\Omega(\mathbf{k})$.
K\"ahler geometry is associated with holomorphicity in momentum space. A related but generically distinct notion of vortexability
implies holomorphicity in real space~\cite{Parker_2023}.
A band, or set of bands, is vortexable if multiplication by a vortex function, $z(\mathbf{r})$, preserves
the band subspace: $(1-P)z(\mathbf r)P=0$ for any position $\mathbf{r}=(x,y)$, and with $P$ the projector onto the band.

Ideal Chern bands~\cite{claassen2015position,Mera_2021,Jie_2021,Jie_2023,Crepel_2023,wang_2025,Wang_2026, zhao_2026} lie at the intersection of these two notions. They
possess both the momentum-space holomorphicity of K\"ahler bands and the
real-space holomorphicity of vortexable bands. Equivalently, they can be
defined by the saturation of the stronger trace bound condition
\begin{equation}
\mathrm{tr}_{\widetilde g}\big[g(\mathbf{k})\big]
=
|\Omega(\mathbf{k})|,
\label{eq:saturation_trace_condition}
\end{equation}
with respect to a $\mathbf{k}$-independent positive-definite unimodular metric $\widetilde{g}$. Here
\begin{equation}
\mathrm{tr}_{\widetilde g}\big[g(\mathbf{k})\big]=\widetilde g^{ij}g_{ij}(\mathbf{k}),
\qquad
\sqrt{\det \widetilde g}=1,
\end{equation}
where the trace is over momentum-space indices, with repeated indices summed over using the Einstein summation convention.
The metric $\widetilde{g}$ fixes a momentum-independent anisotropy, or equivalently a momentum-independent complex structure. The trace condition is stronger than the determinant bound. Indeed, for any unimodular $\widetilde{g}$, we have
\begin{equation}
\mathrm{tr}_{\widetilde{g}} g(\mathbf{k})
\geq
2\sqrt{\det g(\mathbf{k})}
\geq
|\Omega(\mathbf{k})| .
\end{equation}
Thus trace-bound saturation implies determinant-bound saturation, but not conversely. From the K\"ahler side, ideal bands are obtained by
requiring a momentum-independent complex structure fixed by
$\widetilde g$~\cite{Mera_2021,Mera_2021_2,Jie_2021,wang_2025,Wang_2026}. From the vortexable side, they correspond to the special
case in which the vortex function $z(\mathbf{r})$ is linear in
$\mathbf{r}$~\cite{Parker_2023}.

\subsection{Chern number $1$ ideal bands}
\label{subsec:chern_number_ideal}

We now specialize to the case most relevant for this work, an ideal Chern band with Chern number $1$ (generalizations to higher Chern numbers are possible~\cite{Mera_2024,Ledwith_2025,wang_2025}). In this case, the ideal band is naturally related to the lowest Landau level in a periodic, spatially modulated magnetic field~\cite{Crepel_2023}. We work with the uniform-metric version of the LLL correspondence~\cite{Crepel_2023}, appropriate to the trace-bound ideal bands considered here~\footnote{The most general curved-space LLL mapping~\cite{Crepel_2023} may also involve a periodic spatial metric in addition to the periodic magnetic field. Such a metric leaves the holomorphic form of the LLL wave functions unchanged, but modifies the scalar product and hence the normalization factors. In isothermal coordinates, its Weyl factor can simply be absorbed into $\widetilde\rho$ and the construction below carries over, a generalization that we omit for clarity.}. The magnetic field of the corresponding Landau-level problem can be decomposed as
\begin{equation}
B(\mathbf r)
=
B_0+\widetilde B(\mathbf r),
\label{eq:total_B}
\end{equation}
where $B_0$ is constant and $\widetilde B(\mathbf r)$ is periodic under lattice translations $\mathbf{a}_1$, $\mathbf{a}_2$ and has zero average over the unit cell, so that the periodic component carries no net flux. The constant part $B_0$ is chosen so that one flux quantum threads each unit cell,
\begin{equation}
|\mathbf{a}_1\times \mathbf{a}_2|
=
2\pi \ell_B^2,
\qquad
\ell_B^2=\frac{\hbar}{e B_0},
\label{eq:magnetic_length}
\end{equation}
where $e>0$ denotes the elementary charge.

The Bloch states of the ideal band can then be written in the form~\cite{Crepel_2023,Mora_2025}
\begin{equation}
\phi_{\mathbf{k}}(\mathbf r)
=
N_{\mathbf k}^{-1/2}
e^{-\widetilde{\rho}(\mathbf r)}
\psi^{\rm LLL}_{\mathbf{k}}(\mathbf r)
\ket{\chi(\mathbf r)} ,
\label{eq:ideal_band_spinor_decomposition}
\end{equation}
where $\psi^{\rm LLL}_{\mathbf{k}}$ denotes an LLL state obeying magnetic boundary conditions, $N_{\mathbf k}$ is chosen so that $\phi_{\mathbf k}$ is normalized, and $\ket{\chi(\mathbf r)}$ is a normalized, $\mathbf{k}$-independent orbital spinor. Since $\ket{\chi(\mathbf r)}$ is normalized everywhere and carries a nontrivial winding, it must have at least two internal components.  
Further details on the magnetic boundary conditions and the modulated LLL construction are given
in Appendix~\ref{app:magneticbloch}.
Under lattice translations, $\psi^{\rm LLL}_{\mathbf{k}}$ acquires both the Bloch phase associated with $\mathbf{k}$ and a gauge-dependent magnetic phase. The role of $\ket{\chi(\mathbf r)}$ is to carry the opposite quasi-periodicity, so that the product in Eq.~\eqref{eq:ideal_band_spinor_decomposition} transforms as an ordinary Bloch state under lattice translations~\cite{Mora_2025,kolavr2025robustness}.

The K\"ahler potential $\widetilde{\rho}(\mathbf r)$ is a smooth, periodic, real-valued function encoding the spatial modulation of $\widetilde B(\mathbf r)$ through the Laplace equation
\begin{equation}
\Delta \widetilde{\rho}(\mathbf r)
=
\frac{e}{\hbar}\widetilde B(\mathbf r).
\label{eq:kahler_potential}
\end{equation}
The exponential factor $e^{-\widetilde{\rho}(\mathbf r)}$ thus captures the nonuniform geometry arising from the modulated magnetic background.
It is convenient to absorb this scalar K\"ahler factor into the LLL wave function by defining
\begin{equation}
\widetilde\psi^{\rm LLL}_{\mathbf{k}}(\mathbf r)
=
N_{\mathbf k}^{-1/2}
e^{-\widetilde\rho(\mathbf r)}
\psi^{\rm LLL}_{\mathbf{k}}(\mathbf r).
\label{eq:modulated_lll_wavefunction}
\end{equation}
The functions $\widetilde\psi^{\rm LLL}_{\mathbf{k}}$ are the normalized single-particle wave functions of the corresponding modulated LLL, with magnetic field
$B(\mathbf r)=B_0+\widetilde B(\mathbf r)$~\cite{Aharonov_Casher_1979,Dubrovin_1980,Crepel_2023}. In this notation, the ideal-band Bloch states differ from the modulated LLL wave functions only by the normalized, $\mathbf{k}$-independent orbital spinor $\ket{\chi(\mathbf r)}$.

The factorized form given by Eq.~\eqref{eq:ideal_band_spinor_decomposition} has two important consequences. The first concerns the
momentum-space geometry of the band. Since the orbital spinor
$\ket{\chi(\mathbf r)}$ is independent of $\mathbf{k}$, it does not
contribute to momentum-space derivatives. The Berry connection of the ideal
band is therefore entirely determined by the scalar modulated LLL wave functions
$\widetilde\psi^{\rm LLL}_{\mathbf k}$. In particular, the Berry curvature
of the ideal band is reproduced by the corresponding LLL with periodic
magnetic field (see Appendix~\ref{app:Berry_curvature_ideal} for more details).

The second consequence concerns projected operators. Let $O(\mathbf{r})$ be
any scalar operator that depends only on position and acts trivially on the
orbital spinor part. Then
\begin{equation}
\braket{\phi_{\mathbf{k}}|O(\mathbf r)|\phi_{\mathbf{k}'}}
=
\braket{\widetilde\psi^{\rm LLL}_{\mathbf{k}}|O(\mathbf r)|
\widetilde\psi^{\rm LLL}_{\mathbf{k}'}} ,
\label{eq:position_operator_equivalence}
\end{equation}
because the spinor part contributes only
$\braket{\chi(\mathbf r)|\chi(\mathbf r)}=1$ inside the real-space integral.
Thus, the ideal band and the corresponding modulated LLL have identical
projected matrix elements for all position-dependent scalar operators.
An important example is the projected density operator~\cite{Girvin_1986}. Let $P$ denote the projector onto the ideal band,
\begin{equation}
P
=\sum_{\mathbf{k}}
\ket{\phi_{\mathbf{k}}}\bra{\phi_{\mathbf{k}}}.
\end{equation}
The Fourier component of the density operator projected to the band is
\begin{equation}
\bar\rho_{\mathbf q}=P e^{i\mathbf q\cdot\mathbf r}P .
\end{equation}
Its matrix elements in the Bloch basis define the band form factors. On the torus, momentum conservation fixes $\mathbf{q}=\mathbf{k}_1-\mathbf{k}_2-\mathbf{G}$, with $\mathbf{G}$ a reciprocal lattice vector. We therefore define
\begin{equation}
F^{\mathbf{k}_1,\mathbf{k}_2}_{\rm ideal}(\mathbf G)=\bra{\phi_{\mathbf{k}_1}}
e^{i(\mathbf{k}_1-\mathbf{k}_2-\mathbf{G})\cdot\mathbf{r}}
\ket{\phi_{\mathbf{k}_2}} .
\label{eq:band_form_factor_definition}
\end{equation}
Since $e^{i\mathbf{q}\cdot\mathbf{r}}$ acts trivially in the orbital spinor space the form factors of the ideal band are identical to those of the corresponding modulated LLL
\begin{equation}
F^{\mathbf{k}_1,\mathbf{k}_2}_{\rm ideal}(\mathbf G)=
\bra{\widetilde\psi^{\rm LLL}_{\mathbf{k}_1}}
e^{i(\mathbf{k}_1-\mathbf{k}_2-\mathbf{G})\cdot\mathbf r}
\ket{\widetilde\psi^{\rm LLL}_{\mathbf{k}_2}}.
\label{eq:ideal_form_factors}
\end{equation}
Thus the projected density operator is completely determined by the modulated LLL form factors
\begin{equation}
\bar\rho_{\mathbf{q}}=\sum_{\substack{\mathbf{k}_1,\mathbf{k}_2\\
\mathbf{k}_1-\mathbf{k}_2-\mathbf G=\mathbf q}}\,
F^{\mathbf{k}_1,\mathbf{k}_2}_{\rm{ideal}}(\mathbf G)\,
\ket{\phi_{\mathbf{k}_1}}\bra{\phi_{\mathbf{k}_2}}.
\end{equation}
Since the form factors agree, any density-density interaction projected to the ideal band has the same matrix elements as the corresponding interaction projected to the modulated LLL. The projected many-body problems are therefore identical for such interactions, leading to identical phase diagrams and the same model zero-energy states. This exact correspondence with the modulated LLL underlies the use of ideal bands as analytically tractable limits of microscopic fractional Chern insulators~\cite{Mueller_2010,RegnaultBernevig2011Chern,Parameswaran_2012,Parameswaran2013quantum,Roy_2014,claassen2015position,Jackson_2015,Ashvin_2020,crepel2020microscopic,Mera_2021,Jie_2021,Lin_2021,Devakul_2021,Parker_2023,Crepel_2023,Dong_2023,Jie_2023,ruixiao2023geometric,Eslam_2023,MoralesDuran_2023,Fu_2023,Wang_2026, Eslam_2025, iyer2026dispersionanyonblochbands}. It also motivates studying nearly ideal microscopic bands, where deviations from ideal geometry can be used as diagnostics for promising fractional Chern insulator platforms~\cite{Roy_2014,Jackson_2015,Bauer_2016,Parker_2021,
MoralesDuran_2023,Eslam_2023,Wu_2024}, even though a given value of the trace violation is not necessarily a good indicator of the FCI robustness~\cite{zhang2025lowestlandaulevelunlocking}.

\section{One-dimensional representation: hybrid Wannier basis}
\label{sec:One-dimensional representation: hybrid Wannier basis}

In this section we construct the hybrid Wannier basis used in the MPS representation. We apply the projected-operator equivalence of Eq.~\eqref{eq:position_operator_equivalence} to the band-projected exponentiated position operator, whose eigenstates define the hybrid Wannier orbitals. The resulting basis retains one of the two magnetic momenta  of the Bloch states and replaces the other with a Wannier-center label. The hybrid Wannier orbitals are thus extended along one direction and localized along the other.

\subsection{Magnetic Bloch states on the torus}

We consider a single charged particle moving on a two-dimensional torus $\mathbb T^2$ in a constant magnetic field. The torus is obtained by quotienting the complex plane by a two-dimensional lattice generated by the vectors
\begin{equation}
\mathbf L_1=(L_1,0),
\qquad
\mathbf L_2=(L_2\cos\theta,L_2\sin\theta).
\end{equation}
Equivalently, identifying the plane with $\mathbb C$, the torus is
\begin{equation}
\mathbb T^2
=
\mathbb C/(L_1\mathbb Z+L_2e^{i\theta}\mathbb Z).
\end{equation}
We discretize the torus into $N_1\times N_2$ magnetic unit cells,
\begin{equation}
\mathbf a_1 = \frac{\mathbf L_1}{N_1},\quad \mathbf a_2 = \frac{\mathbf L_2}{N_2},\quad 
\ell_1\equiv |\mathbf a_1|=\frac{L_1}{N_1}.
\end{equation}
Here $N_1$ and $N_2$ denote the numbers of magnetic unit cells
along the two primitive directions.
The complex structure of the magnetic unit cell is encoded in the modular parameter
\begin{equation}
\tau
=
\frac{|\mathbf a_2|}{|\mathbf a_1|}e^{i\theta}
=
\frac{N_1 L_2}{N_2 L_1}e^{i\theta}
=
\tau_1+i\tau_2,
\qquad
\tau_2>0,
\label{eq:tau_unit_cell}
\end{equation}
so that the modular parameter of the full torus is
\begin{equation}
\tau_{\mathbb T} = \frac{N_2}{N_1}\tau.
\end{equation}
We parametrize points on the torus by dimensionless coordinates $(u,v)$,
\begin{equation}
\mathbf r
=
u\mathbf a_1+v\mathbf a_2,\quad u\equiv u+N_1,\quad v\equiv v+N_2,
\end{equation}
so that a single magnetic unit cell is spanned by $(u,v)\in [0,1)^2$, and use the associated complex coordinate
\begin{equation}
w
=
\ell_1(u+\tau v).
\end{equation}
The number of flux quanta through the torus is
\begin{equation}
N_\phi
=
\frac{L_1L_2\sin\theta}{2\pi \ell_B^2}
=
\frac{N_1N_2\ell_1^2\tau_2}{2\pi \ell_B^2},
\label{eq:magnetic_flux_total}
\end{equation}
with $\ell^{2}_{B}$ given by Eq.~\eqref{eq:magnetic_length}.
We choose one flux quantum per magnetic unit cell, as in Eq.~\eqref{eq:magnetic_length}, that is $\ell_1^2\tau_2=2\pi \ell^2_B$. Thus
\begin{equation}
N_\phi=N_1N_2.
\end{equation}
This choice matches the spatial modulation introduced in Eq.~\eqref{eq:kahler_potential}, the K\"ahler potential of the corresponding modulated LLL is periodic on the same magnetic unit cell.

Magnetic translations, rather than ordinary translations, generate the relevant symmetry algebra in the presence of a magnetic field. Magnetic translations are generally noncommutative, reflecting the Aharonov--Bohm phase associated with the magnetic flux enclosed by the translations. We choose the magnetic translations associated with the magnetic unit-cell vectors,
\begin{equation}
t_1=t(\mathbf a_1),
\qquad
t_2=t(\mathbf a_2).
\label{eq:magnetic_translations}
\end{equation}
Because the flux through the parallelogram spanned by $\mathbf a_1$ and $\mathbf a_2$ is one flux quantum, these two operators commute. We define the magnetic Bloch states $\psi^{\mathrm{LLL}}_{k_u,k_v}$ as simultaneous eigenstates of $t_1$ and $t_2$. Henceforth, we suppress the superscript $\mathrm{LLL}$ and write $\psi_{k_u,k_v}$:
\begin{align}
t_1\psi_{k_u,k_v}
&=
e^{2\pi i k_u/N_1}\psi_{k_u,k_v},
\nonumber\\
t_2\psi_{k_u,k_v}
&=
e^{2\pi i k_v/N_2}\psi_{k_u,k_v},
\end{align}
with
\begin{equation}
k_u=0,\ldots,N_1-1,
\qquad
k_v=0,\ldots,N_2-1.
\end{equation}
Thus magnetic Bloch states are the analogs of ordinary Bloch states, with ordinary translations replaced by magnetic translations. We give the detailed boundary conditions and magnetic-translation algebra in Appendix~\ref{app:magneticbloch}.

In the gauge convention specified in Appendix~\ref{app:magneticbloch}, the magnetic Bloch states take the form
\begin{align}
\psi_{k_u,k_v}(w)
&=
\left(2\tau_2\right)^{1/4}
e^{-\pi \tau_2 v^2}
\nonumber\\
&\quad\times
\sum_{r=0}^{N_2-1}
e^{-2\pi i r k_v/N_2}
f_{k_u+rN_1}(w).
\label{eq:single_particle_new_translations_main}
\end{align}
with
\begin{equation}
f_{k_u+rN_1}(w)
=
\theta
\begin{bmatrix}
\frac{k_u}{N_\phi}+\frac{r}{N_2}\\[2pt]
0
\end{bmatrix}
\left(
\frac{N_2}{\ell_1}w,
N_2^2\tau
\right).
\label{eq:f_s_i_MPS}
\end{equation}
The functions $f_s(w)$ are the holomorphic parts of the uniform-field LLL orbitals $e^{-\pi\tau_2 v^2}f_s(w)$. These orbitals are eigenstates of the elementary magnetic translation $t(\mathbf{L}_1/N_\phi)$ and are therefore delocalized along the $u$ direction and localized along the $v$ direction. The parametrization $s=k_u+rN_1$ reorganizes the orbital label into $k_u=0,\ldots,N_1-1$ and $r=0,\ldots,N_2-1$.
$\theta\bigl[\begin{smallmatrix}a\\ b\end{smallmatrix}\bigr](z,\tau)$ denotes the theta function with characteristics~\cite{Mumford2007Theta}.
We use the convention
\begin{equation}
 \theta \begin{bmatrix}
a\\ b
\end{bmatrix}
(z,\tau)=\sum_{n\in\mathbb Z}
e^{i\pi\tau(n+a)^2+2\pi i(n+a)(z+b)} .  
\end{equation}
The states $\psi_{k_u,k_v}$ 
form an orthogonal basis of the LLL on the torus that diagonalizes the commuting magnetic translations $t_1$ and $t_2$.

We now move from the uniform-field LLL to the corresponding ideal band by working with the full magnetic field defined in Eq.~\eqref{eq:total_B}. As discussed in the previous section, the ideal-band wave functions are obtained by multiplying the LLL wave functions by the exponential of the K\"ahler potential, $e^{-\widetilde\rho(u,v)}$. The normalized ideal-band magnetic Bloch states are therefore
\begin{align}
\widetilde{\psi}_{k_u,k_v}(w)
&=
\frac{e^{-\widetilde\rho(u,v)}}{\sqrt{I(k_u,k_v)}}\psi_{k_u,k_v}(w).
\label{eq:single_particle_ideal}
\end{align}
The factor $I(k_u,k_v)$ contains the extra normalization contribution due to the K\"ahler factor. The multiplication by $e^{-\widetilde\rho(u,v)}$ breaks the continuous magnetic translation symmetry of the uniform-field LLL, but it preserves the lattice magnetic translations because $\widetilde\rho(u,v)$ is periodic over the magnetic unit cell. Therefore the states in Eq.~\eqref{eq:single_particle_ideal} can still be labeled by the discrete magnetic momenta $(k_u,k_v)$, and states with different magnetic momenta remain orthogonal.

The states $\widetilde{\psi}_{k_u,k_v}$ are adapted to the magnetic-field modulation and form the magnetic Bloch basis of the ideal band. However, they remain delocalized in both directions in real space. Next, we convert this two-dimensional momentum basis into a hybrid Wannier basis, which is localized along one direction and therefore provides the one-dimensional orbital labeling that will be used in the matrix product state construction.

\subsection{Hybrid Wannier functions for ideal bands}
\label{sec:hybrid_wannier_function}

We construct this hybrid Wannier basis explicitly from the ideal-band magnetic Bloch states of Eq.~\eqref{eq:single_particle_ideal}. We choose the localization direction to be along $v$. Hybrid Wannier states are defined using the projected exponentiated position operator~\cite{Qi_2011,Wu_2012}
\begin{equation}
\hat{\mathcal V}
=
P_{\rm ideal}e^{2\pi i v/N_2}P_{\rm ideal},
\end{equation}
with $P_{\rm ideal}$ the projector onto the normalized ideal-band magnetic Bloch states
\begin{equation}
P_{\rm ideal}
=
\sum_{k_u=0}^{N_1-1}
\sum_{k_v=0}^{N_2-1}
\ket{\widetilde{\psi}_{k_u,k_v}}
\bra{\widetilde{\psi}_{k_u,k_v}}.
\end{equation}
Although the exponentiated position operator is unitary, its action on a state in the ideal band can generate components outside the ideal band. Projecting out these components makes $\hat{\mathcal V}$ generically nonunitary, and its eigenvectors at fixed $k_u$ need not be orthogonal~\cite{Wu_2012}.
We therefore use its unitary part, denoted $\hat{V}$, to define the hybrid Wannier basis. The operator $\hat V$ is obtained from $\hat{\mathcal V}$ by replacing each
nonzero shift matrix element by its phase and inherits the commutation
relation of $\hat{\mathcal V}$ with the magnetic translation $t_1$.
Its eigenvectors may therefore still be labeled by the conserved momentum
$k_u$. For each fixed $k_u$, $\hat V$ has $N_2$ orthonormal eigenvectors,
which we label by $X_2=0,\ldots,N_2-1$. Explicitly, as derived in
Appendix~\ref{app:Hybrid_wannier_function_ideal_band}, $\hat V$ has the form
of a phase-weighted cyclic shift in $k_v$:
\begin{equation}
\hat{V} = \sum_{k_u=0}^{N_1-1}
\sum_{k_v=0}^{N_2-1}
\Lambda(k_u,k_v)
\ket{\widetilde{\psi}_{k_u,k_v}}
\bra{\widetilde{\psi}_{k_u,k_v-1}},
\label{eq:unitary_V_main}
\end{equation}
with $|\Lambda(k_u,k_v)|=1$. The explicit expression for $\Lambda(k_u,k_v)$ is given in
Appendix~\ref{app:Hybrid_wannier_function_ideal_band}. 

The eigenstates of
$\hat{V}$ are the hybrid Wannier functions $\ket{\phi_{k_u,X_2}}$, where $X_2$ is the discrete Wannier-center label conjugate to $k_v$. Operationally, $\ket{\phi_{k_u,X_2}}$ are obtained by a generalized discrete Fourier transform over $k_v$ of the magnetic Bloch states in Eq.~\eqref{eq:single_particle_ideal}
\begin{equation}
\phi_{k_u,X_2}(w) = \frac{1}{\sqrt{N_2}}\sum_{k_v=0}^{N_2-1}A(k_u,k_v)e^{2\pi i \frac{X_2 k_v}{N_2}}\,\widetilde{\psi}_{k_u,k_v}(w),
\label{eq:hybrid_wannier_def}
\end{equation}
where $A(k_u,k_v)$ is independent of $X_2$ and is fixed by the link phases $\Lambda(k_u,k_v)$, its explicit expression is given in Appendix~\ref{app:Hybrid_wannier_function_ideal_band}. This transform replaces the magnetic momentum label $k_v$ by the Wannier-center label $X_2$, while preserving $k_u$. The resulting states are localized in the $v$ direction while remaining extended along the $u$ direction.

For practical calculations, it is convenient to define the periodic K\"ahler potential as
\begin{equation}
\widetilde\rho(u,v)
= \sum_{\substack{G_u,G_v\in\mathbb Z\\(G_u,G_v)\neq(0,0)}}
\frac{s_{G_u,G_v}}
{2\ell_B^2|\mathbf G|^2}
\, e^{2\pi i G_u u}
e^{2\pi i G_v v},
\label{eq:kaehler_fourier_expansion}
\end{equation}
where
\begin{equation}
\mathbf G = G_u\mathbf b_1+G_v\mathbf b_2,
\qquad \mathbf b_i\cdot\mathbf a_j = 2\pi\delta_{ij},
\end{equation}
and $s_{-G_u,-G_v}=s_{G_u,G_v}^{*}$, so that $\widetilde\rho(u,v)$ is real. Ref.~\cite{iyer2026dispersionanyonblochbands} parametrizes the K\"ahler
potential using Fourier modes with wavevectors $\mathbf G=\pm n\mathbf b_i$, where $i=1,2$ and $n\geq1$.
For these modes, Eq.~\eqref{eq:kaehler_fourier_expansion} agrees with
Ref.~\cite{iyer2026dispersionanyonblochbands} upon identifying $s_{\pm n,0}=s_{0,\pm n}=s_n$.
The factor $1/|\mathbf G|^2$ of Eq.~\eqref{eq:kaehler_fourier_expansion} becomes important when reciprocal-lattice vectors of different magnitude are considered. If the same $s_{G_u,G_v}$ is assigned to such modes, their K\"ahler Fourier amplitudes are different. However, the Laplacian relating the K\"ahler potential to the effective magnetic field modulation in Eq.~\eqref{eq:kahler_potential} contributes a factor $|\mathbf G|^2$, which cancels this difference. Thus, equal $s_{G_u,G_v}$ correspond to equal effective-field amplitudes, but not to equal K\"ahler amplitudes. Conversely, choosing equal K\"ahler amplitudes leads to different effective-field amplitudes when the corresponding $|\mathbf G|$ are different.

\begin{figure*}[t]
    \centering
    \includegraphics[width=0.8\linewidth]{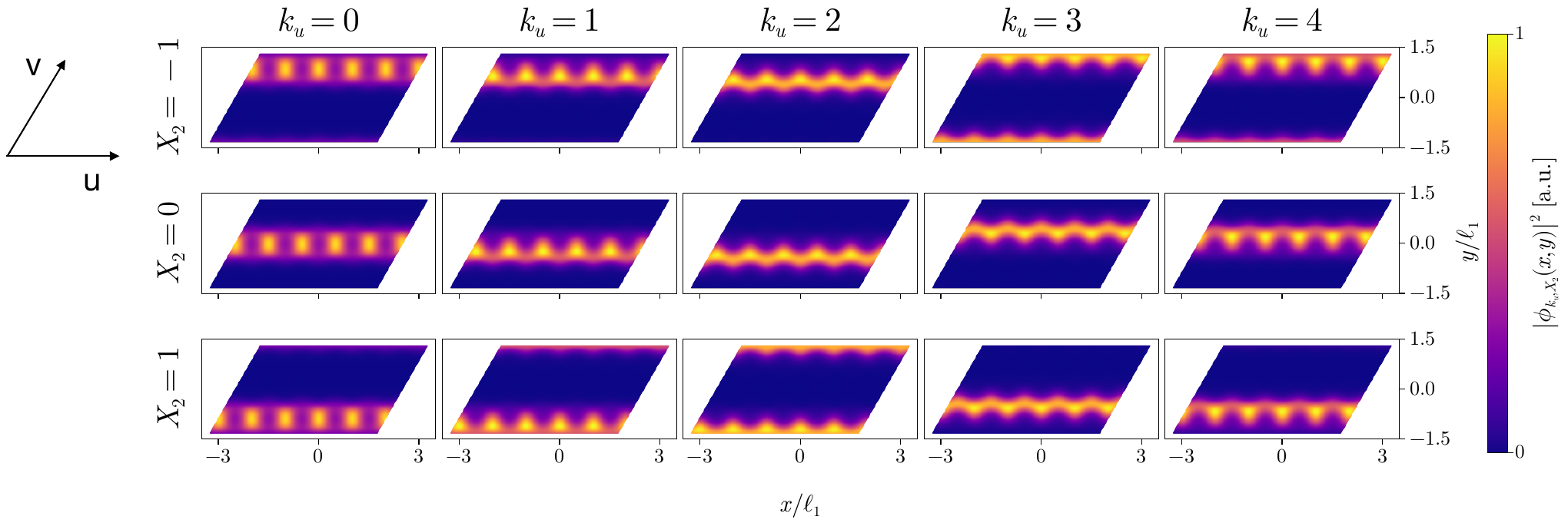}
    \caption{\textbf{Absolute value squared of the hybrid Wannier basis on a torus with $N_1=5$ and $N_2=3$}. The K\"ahler potential is chosen as in Eq.~\eqref{eq:kaehler_fig1_harmonics}, with $s_1=1.0$. Columns are labeled by Bloch momentum $k_u=0,\cdots, 4$ and rows by the Wannier index $X_2=-1,0,1$. The Wannier index is defined modulo $N_2$, the rows $X_2=-1,0,1$ thus correspond to $X_2=2,0,1$.}
    \label{fig:Hybrid_Wannier}
\end{figure*}

In Fig.~\ref{fig:Hybrid_Wannier}, we consider a triangular magnetic unit cell characterized by the modular parameter
\begin{equation}
\tau =
e^{i\pi/3}.
\end{equation}
In this geometry, the reciprocal vectors
$\pm\mathbf b_1$, $\pm\mathbf b_2$, and
$\pm(\mathbf b_1+\mathbf b_2)$ form the first reciprocal-lattice shell
and have equal magnitude. Consequently, the factor $1/|\mathbf G|^2$ is the same for all six first-shell Fourier modes. We therefore retain the harmonics
$(G_u,G_v)=(\pm1,0),(0,\pm1),(1,1),(-1,-1)$ and take the corresponding coefficients to have the same real value $s_1$,
\begin{equation}
s_{1,0}=s_{0,1}=s_{1,1} = s_{-1,0}=s_{0,-1}=s_{-1,-1} = s_1 .
\label{eq:kaehler_fig1_harmonics}
\end{equation}
With this choice and taking $s_1=1.0$, Fig.~\ref{fig:Hybrid_Wannier} shows the density $|\phi_{k_u,X_2}(w)|^2$ on a torus with $N_1=5$ and $N_2=3$. This figure shows that each orbital is localized in $v$ but extended in $u$, with $N_1$ peaks per Wannier index $X_2$. Furthermore, as $k_u$ varies, the Wannier center shifts along $v$. This spectral flow of the hybrid Wannier centers is the Wilson-loop flow and reflects the Chern number of the band~\cite{Qi_2011,Wu_2012}.

Finally, since the magnetic Bloch states are expressed in terms of the LLL orbitals $f_s(w)$ defined in Eq.~\eqref{eq:f_s_i_MPS}, the hybrid Wannier functions can also be written as
\begin{align}
\phi_{k_u,X_2}(w) = &(2\tau_2)^{1/4}\sqrt{N_2}\, e^{-\pi \tau_2 v^2}e^{-\widetilde{\rho}(u,v)}\nonumber\\
&\times\sum_{r=0}^{N_2-1} C_{X_2,r}(k_u)f_{k_u+rN_1}(w).
\label{eq:hybrid_wannier_function_LLL}
\end{align}
Here, the coefficients $C_{X_2,r}(k_u)$ are the change-of-basis matrix elements that map the uniform-field LLL orbitals to the hybrid Wannier orbitals of the ideal band. Their explicit expression is given in Appendix~\ref{app:Hybrid_wannier_function_ideal_band}.
Inverting this map yields
\begin{align}
f_{k_u+rN_1}(w) = &\frac{1}{(2\tau_2)^{1/4}\sqrt{N_2}} e^{\pi \tau_2 v^2}e^{\widetilde{\rho}(u,v)}\nonumber\\
&\times\sum_{X_2=0}^{N_2-1}\widetilde{C}_{r,X_2}(k_u)\phi_{k_u,X_2}(w),
\label{eq:change_basis}
\end{align}
with 
\begin{equation}
\widetilde{C}_{r,X_2}(k_u)\equiv [C(k_u)^{-1}]_{r,X_2}
\label{eq:Ctilde_def}
\end{equation}
the inverse change-of-basis coefficients. Explicitly, these are given by the overlaps
\begin{align}
\widetilde{C}_{r,X_2}(k_u) =& (2\tau_2)^{1/4}\sqrt{N_2}\int_{\mathbb{T}^2} \mathrm{d}^2w \, \phi^{*}_{k_u,X_2}(w)\nonumber\\
&\times e^{-\pi \tau_2 v^2}e^{-\widetilde{\rho}(u,v)}f_{k_u+rN_1}(w),
\label{eq:C_tilde_coefficients}
\end{align}
where the integration is over the entire torus.
An explicit formula for $C_{X_2,r}(k_u)$ and $\widetilde{C}_{r,X_2}(k_u)$ is provided in Appendix~\ref{app:Hybrid_wannier_function_ideal_band}.

Before using Eq.~\eqref{eq:change_basis} to derive the matrix-product-state representation of ideal bands, we emphasize a key symmetry of the change-of-basis coefficients in Eq.~\eqref{eq:Ctilde_def}. This symmetry follows from the action of the magnetic translation operator $t_2$ on the LLL orbitals and on the hybrid Wannier basis. The short derivation is given in Appendix~\ref{app:Hybrid_wannier_function_ideal_band}. The result is
\begin{equation}
\widetilde C_{r+1,X_2}(k_u)
=
\widetilde C_{r,X_2-1}(k_u),
\label{eq:symmetry_C_tilde}
\end{equation}
This identity encodes a discrete translation symmetry connecting the indices $r$ and $X_2$. It will play a central role in ensuring that the MPS representation of the ideal band can be written in a translation-invariant form.

\section{Matrix Product State}
\label{sec:Model states and their matrix-product-state representation}

As outlined in the introduction, the main objective of our work is to derive matrix product state (MPS) representations for model wave functions that describe exact fractional Chern insulators in ideal bands.
This is made possible by the special structure of these wave functions. They can be expressed as correlators of a certain auxiliary-field operator.
In this section, we first recall how such auxiliary-field model states are converted into MPSs once a single-particle orbital basis is chosen. We then specialize the construction to the Laughlin state on the torus in the LLL, in the form that will be convenient to implement below for the ideal-band hybrid Wannier basis.

\subsection{Auxiliary field theory model states}

We consider a class of model states whose many-body wave function $\ket{\Psi}$ for $N$ particles is constructed as a conformal field theory (CFT) correlator of an auxiliary field $\mathcal{V}(\mathbf{r})$, inserted at the particle positions $\mathbf{r}_i$, $i\in\{1,\cdots, N\}$.
Focusing on the holomorphic part, such a model many-body wave function typically reads:
\begin{equation}
\Psi(\mathbf{r}_1,\cdots, \mathbf{r}_{N}) \;\sim\; \langle \mathcal{V}(\mathbf{r}_1) \cdots \mathcal{V}(\mathbf{r}_{N})\rangle,
\label{eq:schematic}
\end{equation}
with $\langle \cdots \rangle$ the expectation value within the CFT, possibly on a non-trivial surface.
To make the construction precise, let $\mathcal H_1$ denote the full one-particle Hilbert space and let $\mathcal{H}_{\rm phys}$ be the corresponding physical many-body Fock space created by acting on the vacuum state $\ket{0}$ successively with the second-quantized unprojected field operator $c^\dagger(\mathbf{r})$. Here, $c^\dagger(\mathbf{r})$ creates a physical particle at position $\mathbf{r}$. In our case, the LLL, or more generally an ideal band, defines a subspace of the full single-particle Hilbert space, and therefore the band Fock space $\mathcal H_{\rm band}$ is a subspace of the full Fock-space $\mathcal H_{\rm phys}$.
Equation~\eqref{eq:schematic} presupposes an auxiliary theory, related to the CFT construction of the model state, whose Hilbert space we denote by $\mathcal{H}_{\rm aux}$. Several operators act on this Hilbert space, among them $\mathcal{V}(\mathbf{r})$ whose correlators encode particle insertions in the many-body state. To recover the correct quantum statistics from Eq.~\eqref{eq:schematic}, we impose a graded-commutation condition:
\begin{equation}
[\mathcal{V}(\mathbf{r})\otimes c^{\dagger}(\mathbf{r}),\mathcal{V}(\mathbf{r}')\otimes c^{\dagger}(\mathbf{r}')] = 0,
\label{eq:graded_commutation_relation}
\end{equation}
which requires $\mathcal{V}(\mathbf{r})$ to have the same statistics as the particles forming the many-body state: for fermionic particles $\{\mathcal{V}(\mathbf{r}) , \mathcal{V}(\mathbf{r}')\} = \{c^{\dagger}(\mathbf{r}), c^{\dagger}(\mathbf{r}')\} = 0$, while for bosonic particles $[\mathcal{V}(\mathbf{r}) , \mathcal{V}(\mathbf{r}')]=[c^{\dagger}(\mathbf{r}), c^{\dagger}(\mathbf{r}')]=0$.

The many-body wave function in Eq.~\eqref{eq:schematic} can now be fully expressed as a state in the physical Fock space. We define a general model state as: 
\begin{equation}
\ket{\Psi} = \left\langle\, P \, \exp \!\left( \int_{\mathcal{M}} {\rm{d}} 
\mathbf{r}\, \zeta(\mathbf{r})\, \mathcal{V}(\mathbf{r}) \otimes c^\dagger (\mathbf{r}) \right) \right\rangle\ket{0}, 
\label{eq:MPS_general}
\end{equation}
where $\mathcal{M}$ is the physical manifold where the particles live, $\zeta(\mathbf{r})$ is a scalar single-particle amplitude factor which we will specify later, and $P$ is a twist operator enforcing global constraints such as charge selection in U(1)-symmetric models, momentum conservation in translation-invariant systems, or topological sector projection in topologically ordered phases. We represent the expectation value $\langle \cdots \rangle$ algebraically as a trace over an auxiliary Hilbert space $\mathcal{H}_{\rm aux}$. 
This trace is defined as 
\begin{equation}
\mathrm{Tr}_{\mathrm{aux}} [\mathcal{O}] = \sum_{i} \braket{i|\mathcal{O}|i}.
\label{eq:trace}
\end{equation}
with $\ket{i}$ running through a basis of $\mathcal{H}_{\rm aux}$. The exponential in Eq.~\eqref{eq:MPS_general} generates a state with, in general, several particle-number components. As shown in Appendix~\ref{app:MPS_general}, the first-quantized wave function of its $N$-particle component is the $N$-point correlator of $\mathcal{V}(\mathbf{r})$ at the electron positions
\begin{align}
\Psi(\mathbf{r}_1,\dots, \mathbf{r}_{N})&= \langle \mathbf{r}_1,\cdots, \mathbf{r}_{N}|\Psi\rangle \nonumber\\
&= \mathrm{Tr}_{\mathrm{aux}}\!\left[P \, \mathcal{V}(\mathbf{r}_1)\cdots \mathcal{V}(\mathbf{r}_{N})\right]\prod_{i}\zeta(\mathbf{r}_i),
\label{eq:first_quantized_correlator}
\end{align}
which is the standard MPS expression for the first-quantized wave function obtained in the literature~\cite{Moore_1991,Mong_2012,Bernevig_2013, Bernevig_2013_2,Bernevig_2015, Crepel_2018, Benoit_2019}. This expression makes explicit the role of $\zeta(\mathbf r)$: scalar single-particle factors multiplying each coordinate of the many-body wave function can be included in $\zeta(\mathbf r)$, which also introduces a measure \begin{equation}
    \mu(\mathbf{r})=|\zeta(\mathbf{r})|^2 ,
    \label{eq:weight_measure}
\end{equation} 
in all single-particle inner product. 
This freedom is important to ensure that $\Psi$ belongs to the band-restricted many-body space $\mathcal H_{\rm band}$ in spite of the unprojected $c^\dagger(\mathbf r)$ fermionic operators. 
We will use it in Sec.~\ref{sec:Exact Matrix Product State for the ideal band} to account for the nonunitary map from LLL orbitals to ideal-band hybrid Wannier orbitals through appropriate choices for amplitude factor $\zeta(\mathbf r)$ and the associated inner-product measure $\mu(\mathbf r)$ for the ideal-band MPS construction.

\subsection{Matrix product state representation}
\label{subsec:matrix_product_state_representation}

Let $\{\phi_\alpha(\mathbf r)\}_{\alpha\in\mathcal I}$ be an
orthonormal basis of the LLL or ideal-band one-particle subspace, and let $\{\chi_\lambda(\mathbf r)\}_{\lambda\in\mathcal I_\perp}$ be an orthonormal basis of its orthogonal complement in the full one-particle Hilbert space, both expressed in the representation where the amplitude factor $\zeta(\mathbf r)$ has been removed. Here and below, orthonormality and orthogonality are understood with respect to the weighted measure $\mu(\mathbf r)\,d\mathbf r$. The corresponding physical orbitals are $\zeta(\mathbf r)\phi_\alpha(\mathbf r)$ and $\zeta(\mathbf r)\chi_\lambda(\mathbf r)$. The unprojected canonical field operator has the expansion
\begin{equation}
c^\dagger(\mathbf{r}) = \zeta^*(\mathbf r)\Big(\sum_{\alpha\in\mathcal{I}}\phi_\alpha^*(\mathbf{r})\,c_\alpha^\dagger + \sum_{\lambda\in\mathcal{I}_\perp}\chi_\lambda^*(\mathbf{r})\,d_\lambda^\dagger\Big),
\label{eq:expansion_creation_operators}
\end{equation}
where $c_\alpha^\dagger$ creates a particle in an LLL or ideal-band
orbital, whereas $d_\lambda^\dagger$ creates a particle in its
orthogonal complement. The set $\mathcal I$ labels the LLL or ideal-band orbitals. It may be infinite, with $\mathcal I=\mathbb Z$ on an infinite cylinder, or finite, with $\mathcal I=\{0,\ldots,N_\phi-1\}$ on a torus.
In the constructions considered here, the choice of $\zeta(\mathbf r)$ and $\mathcal V(\mathbf r)$ automatically implements the projection onto the LLL or ideal-band subspace. Indeed, the mode coefficients associated with orbitals in its orthogonal complement vanish:
\begin{equation}
\mathcal W_\lambda
\equiv
\int_{\mathcal M} d\mathbf r\,
\mu(\mathbf r)\,
\chi_\lambda^*(\mathbf r)\,
\mathcal V(\mathbf r)
=0,
\qquad
\lambda\in\mathcal I_\perp.
\label{eq:band_compatibility}
\end{equation}
Consequently, only the modes belonging to the desired single-particle subspace enter the resulting many-body state. Inserting Eq.~\eqref{eq:expansion_creation_operators} in Eq.~\eqref{eq:MPS_general}, we get (the steps are outlined in Appendix~\ref{app:MPS_general})
\begin{align}
\ket{\Psi} 
&= \mathrm{Tr}_{\mathrm{aux}} \!\Bigg[ P \, \exp \!\Bigg( \sum_{\alpha\in\mathcal{I}}\!\left(\int_{\mathcal{M}} {\rm{d}} 
\mathbf{r}\, \mu(\mathbf{r}) \, \phi^{*}_{\alpha}(\mathbf{r})\, \mathcal{V}(\mathbf{r})\right)\nonumber\\
&\otimes c^\dagger_{\alpha} \Bigg) \Bigg] \ket{0}\nonumber\\
&= \mathrm{Tr}_{\mathrm{aux}} \!\left[ P \, \exp \!\left( \sum_{\alpha\in\mathcal{I}}\mathcal{W}_{\alpha} \otimes c^\dagger_{\alpha} \right) \right] \ket{0},
\label{eq:graded_factorization_interm}
\end{align}
where
\begin{equation}
\mathcal{W}_\alpha = \int_{\mathcal{M}} {\rm{d}} 
\mathbf{r}\, \mu(\mathbf{r})\, \phi_\alpha^*(\mathbf{r})\,\mathcal{V}(\mathbf{r}).
\label{eq:Valpha_main}
\end{equation}

We now fix an ordering of the band-orbital labels, $\alpha_1<\alpha_2<\cdots$.
The normalized occupation states are defined by
\begin{equation}
\ket{\{m_{\alpha}\}}=\frac{(c_{\alpha_1}^\dagger)^{m_{\alpha_1}}}{\sqrt{m_{\alpha_1}!}}
\frac{(c_{\alpha_2}^\dagger)^{m_{\alpha_2}}}{\sqrt{m_{\alpha_2}!}}
\cdots
\ket{0},
\label{eq:occupation_basis}
\end{equation}
Here $m_\alpha \in \{0,1\}$ for spinless fermions and $m_\alpha \in \mathbb{N}$ for bosons. 
The graded commutation relation in Eq.~\eqref{eq:graded_commutation_relation} implies that 
the combined operators $\mathcal{W}_{\alpha}\otimes c^{\dagger}_{\alpha}$ mutually commute. Consequently, the exponential factorizes, and the many-body coefficient in the occupation number basis Eq.~\eqref{eq:occupation_basis} assumes the MPS form
\begin{align}
\label{eq:MPS_representation_generic}
&\braket{\{m_{\alpha}\}|\Psi} = \mathrm{Tr}_{\mathrm{aux}} \left[ P \, \prod_\alpha A_\alpha^{(m_\alpha)} \right], \\
&\qquad A_\alpha^{(m_\alpha)} = \frac{\mathcal{W}_\alpha^{m_\alpha}}{\sqrt{m_\alpha !}},
\end{align}
where $A_\alpha^{(m_\alpha)}$ are operators acting on the auxiliary Hilbert space $\mathcal{H}_{\rm{aux}}$, and the ordered product follows the same orbital
ordering as Eq.~\eqref{eq:occupation_basis}.

\subsection{Example: Exact MPS for the Laughlin state on the torus}
\label{sec:Example_Laughlin}

We now recover the MPS representation of the Laughlin wave function at filling $\nu=1/q$ on the torus~\cite{Haldane_1985,Pollman_2013,Benoit_2019} by explicitly evaluating the operators $\mathcal{W}_{\alpha}$ defined in Eq.~\eqref{eq:Valpha_main}. The auxiliary theory is a chiral CFT. More precisely the Laughlin state is obtained as a holomorphic correlator of vertex operators of the CFT~\cite{Moore_1991}, evaluated at the positions of the physical particles. At filling $\nu = 1/q$, the Laughlin state is described by a $U(1)$ chiral boson field~\cite{Francesco_2012} $\varphi(w)$ with central charge $c=1$, and compactification radius $R=\sqrt{q}$. Here $w$ denotes the complex coordinate of the electron position in real space. The corresponding auxiliary field is the electronic vertex operator
\begin{equation}
\mathcal{V}_{\rm{el}}(w) = :e^{i\sqrt{q}\,\varphi(w)}:,
\end{equation}
where $:\cdots:$ denotes normal ordering. Further details on the chiral bosonic CFT can be found in Appendix~\ref{app:cft}. 

We use the holomorphic representation of the LLL introduced in
Sec.~\ref{sec:One-dimensional representation: hybrid Wannier basis}. For the present Laughlin construction, it is convenient to relabel the
LLL orbitals by a single index $s=0,\ldots,N_\phi-1$ and define
\begin{equation}
\phi_s(w)
= 
\left(2\tau_2\right)^{1/4} \sqrt{N_2} f_s(w),
\label{eq:LLL_single_particle}
\end{equation}
where $f_s(w)$ is the holomorphic LLL function defined in Eq.~\eqref{eq:f_s_i_MPS}. The Gaussian factor is $\zeta(w)=e^{-\pi\tau_2v^2}$ and it is incorporated into the weighted one-particle inner product through $\mu(w)=e^{-2\pi \tau_2v^2}$. The orbitals are normalized on the
torus and satisfy
\begin{equation}
\frac{1}{2\pi \ell_{B}^2 N_{\phi}}\int_{\mathbb{T}^2} d^2w\,
e^{-2\pi \tau_2v^2}
\phi_s^*(w)\phi_\alpha(w)
=
\delta_{s,\alpha},
\label{eq:Normalization_single}
\end{equation}
where $d^2w=\ell^2_1\tau_2\,du\,dv$.
They therefore form an orthonormal basis of the LLL with respect to this weighted inner product.

To distinguish the integrated auxiliary operators from the CFT mode
operators, we denote the former by $\mathcal W_{-s}$. Equation
\eqref{eq:Valpha_main} then gives
\begin{equation}
\mathcal{W}_{-s} = \frac{1}{2\pi \ell_{B}^2 N_{\phi}}\int_{\mathbb{T}^2} d^2w\; e^{-2\pi \tau_2 v^2}\, \phi^{*}_{s}(w)\, \mathcal{V}_{\rm{el}}(w).
\label{eq:V_alpha_laughlin}
\end{equation}
On the torus the expansion of the vertex operator $\mathcal{V}_{\rm el}(w)$ in modes takes the following form (see Appendix~\ref{app:cft} for more details):

\begin{equation}
\mathcal{V}_{\rm el}(w)
=
\sum_{\alpha=0}^{N_{\phi}-1}\, f_{\alpha}(w)\, e^{-i\pi \tau_{\mathbb T} \frac{\alpha^2}{N_\phi}}\,\mathcal{V}_{-\alpha}.
\label{eq:Vel_modeexp_laughlin}
\end{equation}
Here $\mathcal{V}_{-\alpha}$ denotes the CFT mode operator. 
Inserting Eq.~\eqref{eq:Vel_modeexp_laughlin} in Eq.~\eqref{eq:V_alpha_laughlin} yields:
\begin{equation}
\mathcal W_{-s}
=
\frac{1}{\left(2\tau_2\right)^{1/4}\sqrt{N_2}} 
e^{-i\pi\tau_{\mathbb T}\frac{s^2}{N_\phi}}
\mathcal V_{-s}
\propto
e^{-i\pi\tau_{\mathbb T}\frac{s^2}{N_\phi}}
\mathcal V_{-s}.
\label{eq:W_-s_mode}
\end{equation}
The prefactor is independent of $s$ and contributes only the overall factor. Here and below, $\propto$ denotes equality up to a scalar that is independent of the occupation configuration, or depends only on the fixed total particle number, and can therefore be absorbed into the normalization of the many-body wave function.

We thus have an orbital-dependent MPS form for the Laughlin state on the torus:
\begin{equation}
\braket{\{m_{s}\}|\Psi} = \mathrm{Tr}_{\mathrm{aux}} \left[ P \, \prod_{s=N_{\phi}-1}^{0} A_s^{(m_s)} \right],
\label{eq:site_dependant_MPS_laughlin_Torus}
\end{equation}
where products are ordered in descending orbital index and with 
\begin{equation}
A_s^{(m)} = \frac{1}{\sqrt{m!}}\mathcal{W}_{-s}^{m}.
\end{equation}
On the torus, for fermionic particles, the operator 
\begin{equation}
P = P_a X_{AR}X_{P}X_{\rm{Bkg}}
\label{eq:P}
\end{equation}
combines several factors. The projector $P_a$ selects the topological sector labeled by $a=0,\ldots,q-1$, corresponding to auxiliary states with charge $N\equiv a\pmod q$, as defined in Appendix~\ref{app:cft}. $X_{AR}$ enforces fermionic anticommutation relations, $X_{P}$ introduces the phase factors associated with periodic boundary conditions, and $X_{\rm{Bkg}}$ ensures charge neutrality of the CFT correlator. In practice, the projector $P_a$ is implemented by restricting the trace $\mathrm{Tr}_{\rm{aux}}$ to the chosen topological sector, rather than considering the full auxiliary space. The three operators in Eq.~\eqref{eq:P} read~\cite{Benoit_2019}:

\begin{align} 
\label{eq:X_AR}
&X_{AR} = e^{-i\pi (N_e-1)\sqrt{\nu} a_0},\\ 
\label{eq:X_P}
&X_{P} = e^{2\pi i \tau_{\mathbb T} L_0+\pi i \tau_{\mathbb T} N_{\phi}\sqrt{\nu} a_0},\\ 
&X_{\rm{Bkg}} = e^{-i\sqrt{\nu} N_{\phi} \varphi_0}.
\label{eq:X_Bkg}
\end{align} 
In the expressions above, $\varphi_0$ denotes the zero mode of the chiral boson field and $a_0$ its conjugate momentum, satisfying $[\varphi_0,a_0]=i$. The operator $L_0$ is the Virasoro zero mode (the generator of Euclidean time translations). Explicit mode expansions and conventions are provided in Appendix~\ref{app:cft}.

Eq.~\eqref{eq:site_dependant_MPS_laughlin_Torus} yields an orbital-dependent MPS for the Laughlin state on the torus, which matches what is found in the literature~\cite{Mong_2012,Pollman_2013,Benoit_2019}. It is possible to make this MPS site independent by spreading $X_{P}X_{\rm{Bkg}}$ equally between orbitals. More precisely, we introduce the torus operator
\begin{equation}
U_{\mathbb{T}} = \left(X_{P}X_{\rm{Bkg}}\right)^{1/N_{\phi}} \propto e^{2\pi i \tau_{\mathbb T} \frac{L_0}{N_{\phi}}-i\sqrt{\nu}\varphi_0}.
\label{eq:U_torus}
\end{equation}
The subscript $\mathbb T$ indicates that this operator is specific to the torus construction. This operator satisfies
\begin{equation}
U_{\mathbb{T}} A^{(m)}_{s} U^{-1}_{\mathbb{T}} \;\propto\; \mathcal{W}_{-(s-1)}^{m} = A^{(m)}_{s-1}. 
\end{equation}
This follows from the standard CFT mode relations~\cite{ginsparg_1988,Francesco_2012,Crepel_2018}: The zero-mode factor $e^{-i\sqrt{\nu}\varphi_0}$ shifts $\mathcal V_{-s}$ to $\mathcal V_{-(s-1)}$, while the $L_0$ factor produces the corresponding orbital-dependent phase. 
The $U_{\mathbb{T}}$ operator then shifts the orbital number by one. If it is applied uniformly to the entire set of MPS matrices, this shift is merely a relabeling of the orbitals. The operators
\begin{equation}
B^{(m)} = U_{\mathbb{T}} A^{(m)}_0
\end{equation}
thus form a site-independent representation of the MPS, leading to the compact expression:

\begin{align}
\braket{\{m_{s}\}|\Psi} \;&=\; \mathrm{Tr}_{\mathrm{aux}} \left[ P_a X_{AR} \, \prod_{s=N_{\phi}-1}^{0} B^{(m_s)} \right]\nonumber\\
\;&=\; \mathrm{Tr}_{a} \left[X_{AR} \, \prod_{s=N_{\phi}-1}^{0} B^{(m_s)} \right],
\end{align}
with $\mathrm{Tr}_{a} \equiv \mathrm{Tr}_{\mathrm{aux}} \left[ P_a \ldots \right]$.

\section{Exact Matrix Product State for the ideal band}
\label{sec:Exact Matrix Product State for the ideal band}

We can now construct the MPS representation of the Laughlin state in an ideal band. Having established in Sec.~\ref{subsec:matrix_product_state_representation} the general MPS formalism and in Sec.~\ref{sec:hybrid_wannier_function} the hybrid Wannier basis appropriate to ideal bands, we now apply this framework to the present case. The key observation is that the hybrid Wannier functions of an ideal band are related to the LLL orbitals by a nonunitary map [see Eq.~\eqref{eq:hybrid_wannier_function_LLL}]. Consequently, the vertex operators for the ideal band can be expressed in terms of those of the LLL through this transformation between the two single-particle bases.

We first apply the general MPS formalism of Sec.~\ref{subsec:matrix_product_state_representation} to the ideal-band orbitals, showing explicitly how the vertex-mode operators in the ideal-band Hilbert space are obtained from those of the LLL. We then use the symmetry properties of the change-of-basis coefficients derived in Sec.~\ref{sec:hybrid_wannier_function}, together with a cyclic identity obeyed by vertex operators on the torus, to obtain a translation-invariant analytic MPS for the Laughlin state in an ideal band.

\subsection{Vertex operators for the ideal band}

Following Sec.~\ref{subsec:matrix_product_state_representation}, we now compute the mode vertex operators $\mathcal{W}_{\alpha}$ for an ideal band. In Eq.~\eqref{eq:Valpha_main}, we take the orbital label to be $\alpha=(k_u,X_2)$. The hybrid Wannier function $\phi_{k_u,X_2}(w)$ defined in Eq.~\eqref{eq:hybrid_wannier_function_LLL} contains both the universal LLL Gaussian factor and the periodic ideal-band modulation $e^{-\widetilde\rho(w)}$. The orbital $\phi_\alpha(w)$ entering the general MPS definition in Eq.~\eqref{eq:Valpha_main} is obtained by removing these two factors:
\begin{equation}
\phi_\alpha(w)= e^{\pi\tau_2 v^2}
e^{\widetilde\rho(w)} \phi_{k_u,X_2}(w).
\label{eq:stripped_ideal_orbital}
\end{equation}
This identification also fixes $\zeta(w)=e^{-\pi\tau_2 v^2}e^{-\widetilde\rho(w)}$.
Since the physical
hybrid Wannier orbitals are orthonormal with respect to the usual inner
product, the stripped orbitals are orthonormal with respect to the weighted measure of Eq.~\eqref{eq:weight_measure}:
\begin{equation}
\mu(w)
=
e^{-2\pi\tau_2 v^2}
\left|e^{-\widetilde\rho(w)}\right|^2.
\label{eq:ideal_band_measure}
\end{equation}
This measure is also consistent with the inverse change-of-basis
coefficients between LLL orbitals and ideal-band hybrid Wannier orbitals.
Indeed, Eq.~\eqref{eq:C_tilde_coefficients} gives
\begin{align}
\widetilde C_{r,X_2}(k_u)
=
&\frac{(2\tau_2)^{1/4}\sqrt{N_2}}{2\pi \ell_{B}^2 N_{\phi}}\int_{\mathbb{T}^2} d^2w\,
\phi^*_{k_u,X_2}(w)\nonumber\\
&\times e^{-\pi\tau_2 v^2}
e^{-\widetilde\rho(w)}
f_{k_u+rN_1}(w).
\label{eq:C_tilde_physical_orbital}
\end{align}
Using Eq.~\eqref{eq:stripped_ideal_orbital} and Eq.~\eqref{eq:ideal_band_measure}, this can equivalently be written as
\begin{equation}
\widetilde C_{r,X_2}(k_u)
=
\frac{(2\tau_2)^{1/4}\sqrt{N_2}}{2\pi \ell_{B}^2 N_{\phi}}\int_{\mathbb{T}^2} d^2w\,
\mu(w)\,
\phi_\alpha^*(w)
f_{k_u+rN_1}(w).
\end{equation}
Therefore, the projection of the local vertex operator onto the stripped
ideal-band orbital $\phi_\alpha(w)$ reproduces these coefficients after
expanding $\mathcal V_{\mathrm{el}}(w)$ in the LLL functions $f_s(w)$.

Using Eq.~\eqref{eq:Valpha_main} with this measure, the vertex-mode
operators for the ideal band are defined as
\begin{equation}
\widetilde{\mathcal W}_{k_u,X_2}
=
\frac{1}{2\pi \ell_{B}^2 N_{\phi}}\int_{\mathbb{T}^2} d^2w\,
\phi_{k_u,X_2}^*(w)\,
e^{-\pi\tau_2 v^2}
e^{-\widetilde\rho(w)}
\mathcal V_{\mathrm{el}}(w).
\label{eq:definition_modes_ideal_bands}
\end{equation}

We then expand $\mathcal{V}_{\mathrm{el}}(w)$ in the LLL vertex mode $\mathcal{W}_{-s
}$ in Eq.~\eqref{eq:W_-s_mode}. This choice is essential for later obtaining a translation invariant MPS and matches the convention in Ref.~\cite{Benoit_2019}.
Inserting Eq.~\eqref{eq:Vel_modeexp_laughlin} into Eq.~\eqref{eq:definition_modes_ideal_bands} gives
\begin{equation}
\widetilde{\mathcal{W}}_{k_u,X_2}= \sum_{r=0}^{N_2-1} \mathcal{W}_{-(k_u+rN_1)}\,\widetilde{C}_{r,X_2}(k_u),
\label{eq:new_vertex_operators_main}
\end{equation}
where we have used the definition of the coefficients $\widetilde{C}_{r,X_2}(k_u)$ from Eq.~\eqref{eq:C_tilde_coefficients} and the fact that the hybrid Wannier functions at fixed $k_u$ have support only in the $k_u$-momentum sector satisfying $s\equiv k_u \, \mathrm{mod} \; N_1$, i.e. $s=k_u+rN_1$ with $r=0,\cdots, N_2-1$. Alternatively, one can introduce a single-index labeling $h=k_u+X_2N_1$ and define:
\begin{equation}
\widetilde{\mathcal W}_{-h}=\sum_{\substack{s=0\\ s\equiv h\,(\mathrm{mod}\,N_1)}}^{N_\phi-1}
\mathcal W_{-s}\,
\widetilde C_{s,h}.
\label{eq:Vtilde_h}
\end{equation}
where $\widetilde{C}_{s,h}\equiv\widetilde{C}_{r,X_2}(k_u)$ is written in the variables $s$ and $h$ (see Appendix~\ref{app:sec:app_ideal_band_MPS} for details). The constraint $s\equiv h\,(\mathrm{mod}\,N_1)$ ensures that the sum only includes LLL orbitals belonging to the same fixed-$k_u$ sector. Thus, the vertex-mode operators for the Laughlin state in an ideal band can be expressed as weighted sums of the LLL vertex operators within the same momentum sector.

\begin{figure*}
\centering
\includegraphics[width=0.9\linewidth]{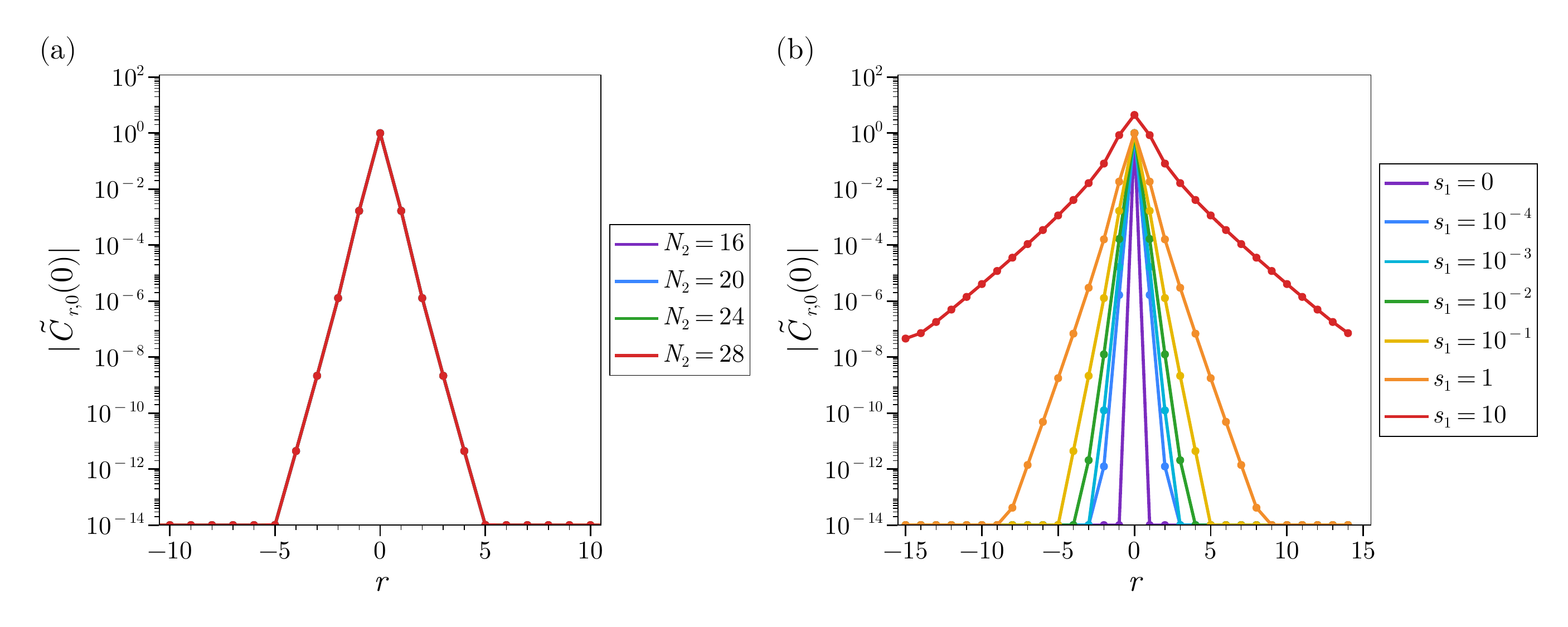}
\caption{\textbf{Decay of the inverse change-of-basis coefficients
$|\widetilde C_{r,X_2=0}(k_u=0)|$}. We use the K\"ahler modulation defined in Eq.~\eqref{eq:kaehler_first_harmonic}.
(a) $|\widetilde C_{r,0}(0)|$ for several values of $N_2$ at fixed $s_1=0.1$ and $N_1=3$, showing that the decay profile is insensitive to the system size.
(b) $|\widetilde C_{r,0}(0)|$ for several values of $s_1$ for fixed $N_1=3$ and $N_2=30$. The coefficients decay approximately exponentially with $|r|$, with a decay rate that decreases as the modulation is increased, so that a broader range of $r$ contributes for larger $s_1$.
The plots show the representative case $X_2=0$. For $X_2\neq0$, the translation property $\widetilde C_{r+1,X_2}(k_u)=\widetilde C_{r,X_2-1}(k_u)$ shifts the peak to $r=X_2\,\mathrm{mod}\,N_2$, while leaving the decay profile unchanged. The saturation of the coefficients at $\bigl|\widetilde C_{r,0}(0)\bigr|\lesssim10^{-14}$ reflects the numerical precision of the calculation.
}
\label{fig:Ctilde_decay}
\end{figure*}

To illustrate the behavior of the coefficients $\widetilde C_{s,h}$, in
Fig.~\ref{fig:Ctilde_decay} we consider a square magnetic unit cell with $\tau=i$. Since each magnetic unit cell contains one flux quantum, the corresponding primitive reciprocal vectors satisfy
\begin{equation}
|\mathbf b_1|^2=|\mathbf b_2|^2=\frac{2\pi}{\ell_B^2}.
\end{equation}
We retain only the Fourier modes with $(G_u,G_v)=(\pm1,0),(0,\pm1)$ in Eq.~\eqref{eq:kaehler_fourier_expansion}, taking them to have a common real amplitude $s_1$. The K\"ahler potential then reads
\begin{equation}
\widetilde\rho(u,v) = \frac{s_1}{4\pi} \left( e^{2\pi i u} + e^{-2\pi i u} + e^{2\pi i v} + e^{-2\pi i v}
\right).
\label{eq:kaehler_first_harmonic}
\end{equation}
As shown in Fig.~\ref{fig:Ctilde_decay}, the coefficients $\widetilde C_{s,h=0}$ decay approximately exponentially with increasing $|s|$. The decay becomes slower as the K\"ahler modulation is increased, so that a broader range of $s$ sectors contributes.

\subsection{Translation invariant torus MPS for the ideal band}
\label{sec:torus_mps_ideal}

The orbital-dependent MPS representation of the Laughlin state in an ideal band is obtained by applying the general formula in Eq.~\eqref{eq:MPS_representation_generic}.
At filling $\nu = 1/q$, the torus supports $q$ topologically distinct ground states, labeled by $a$~\cite{Haldane_1985,Benoit_2019}.
The MPS corresponding to sector $a$ takes the form
\begin{equation}
\braket{\{m_{\alpha}\}|\Psi_{a} } = \mathrm{Tr}_{a} \left[ X_{AR}X_{P}X_{\rm{Bkg}} \, \widetilde{\mathcal{W}}^{m_{N_{\phi}-1}}_{-N_{\phi}+1}\cdots \widetilde{\mathcal{W}}^{m_0}_{0} \right],
\label{eq:MPS_orbital_dependant}
\end{equation}
where $m_j\in\{0,1\}$ are orbital occupations. 

The geometry of the problem and the structure of the hybrid Wannier basis used to construct the MPS representation of the Laughlin state on the torus naturally motivate the search for a translation-invariant formulation. The hybrid Wannier orbitals form a one-dimensional chain, ordered in real space and labeled by the index $X_2$. Because the magnetic field in an ideal band is spatially modulated, translation invariance is restored only after a shift by one complete group of $N_1$ consecutive orbitals. Each group, indexed by $X_2$, thus constitutes an elementary repeating unit of the system.
Following the strategy of Ref.~\cite{Benoit_2019}, we distribute the factors $X_{\rm{P}}X_{\rm{Bkg}}$ uniformly across these $N_1$-orbital blocks, in close spirit to the $U_{\mathbb{T}}$ operator introduced in Eq.~\eqref{eq:U_torus}. To implement this, we introduce the operator
\begin{equation}
\widetilde{\mathcal{O}}_{\mathbb{T}} \equiv (X_{\rm{P}}X_{\rm{Bkg}})^{1/N_2}
\;\propto\; e^{2\pi i \tau_{\mathbb T} \frac{L_0}{N_2} - i\sqrt{\nu}N_{1}\varphi_0}.
\end{equation} 

Using the symmetry properties of the coefficients $\widetilde{C}_{r,X_2}(k_u)$ given in Eq.~\eqref{eq:symmetry_C_tilde} and the periodicity of the vertex-mode operators on the torus (see Appendix~\ref{app:sec:app_ideal_band_MPS}), one finds that:

\begin{align}
\widetilde{\mathcal{O}}_{\mathbb{T}} \, \widetilde{\mathcal{W}}_{k_u,X_2}\, \widetilde{\mathcal{O}}_{\mathbb{T}}^{-1} = \widetilde{\mathcal{W}}_{k_u,X_2-1}.
\end{align}
The operator $\widetilde{\mathcal{O}}_{\mathbb{T}}$ thus implements a translation by one hybrid Wannier block along the $X_2$ direction, enabling the construction of a translation-invariant MPS.

To write the corresponding MPS, we group the orbitals into blocks labeled by $X_2$. We define
\begin{align}
&m_{X_2,k_u}
\equiv
m_{X_2N_1+k_u},\nonumber\\
&\mathbf m_{X_2} = (m_{X_2,0},m_{X_2,1},\ldots,m_{X_2,N_1-1}),
\label{eq:m_X2}
\end{align}
where $\mathbf m_{X_2}$ is the occupation pattern of the $X_2$-th block.

The resulting MPS for the ideal band, introduced in Eq.~\eqref{eq:MPS_orbital_dependant}, can then be rewritten as
\begin{align}
\braket{\{m_{X_2,k_u}\}|\Psi_a}=\mathrm{Tr}_{a}
\left[
X_{AR}
\prod_{X_2=N_2-1}^{0}
\widetilde B_{\mathbb T}[\mathbf m_{X_2}]
\right],
\label{eq:interm_MPS_ideal}
\end{align}
where the product is ordered from left to right with decreasing $X_2$, and
\begin{align}
\widetilde B_{\mathbb T}[\mathbf m_{X_2}]=\widetilde{\mathcal O}_{\mathbb T}
\left(
\widetilde{\mathcal{W}}_{-N_1+1}^{m_{X_2,N_1-1}}
\cdots
\widetilde{\mathcal{W}}_{-1}^{m_{X_2,1}}
\widetilde{\mathcal{W}}_{0}^{m_{X_2,0}}
\right).
\label{eq:block_B_ideal}
\end{align}

The form above is translation invariant only at the level of $X_2$-blocks, each block containing $N_1$ orbitals. We now rewrite each block so that the translation operator $\widetilde{\mathcal{O}}_{\mathbb{T}}$ is distributed between the individual orbitals inside the block. This is useful because conjugating the ideal-band vertex operators by powers of a smaller translation operator brings all of them to a common set of CFT modes $\mathcal{V}_{-rN_1}$. The dependence on $k_u$ then appears only through the coefficients $\widetilde{C}_{r,0}(k_u)$. To implement this finer distribution, we define

\begin{equation}
\widetilde{\mathcal{U}}_{\mathbb{T}} = e^{2\pi i \tau_{\mathbb T} \frac{L_0}{N_{\phi}}-i\sqrt{\nu}\varphi_0},
\end{equation}
such that $\widetilde{\mathcal{O}}_{\mathbb{T}} \propto \widetilde{\mathcal{U}}_{\mathbb{T}}^{N_1}$. The operator $\widetilde{\mathcal{U}}_{\mathbb{T}}$ decreases the mode index $k_u$ by one, while adjusting the exponential prefactor accordingly (see Appendix~\ref{app:sec:app_ideal_band_MPS} for further details). For each $k_u$ we define the shifted operator $\overline{\mathcal{W}}_{0}(k_u)$ as
\begin{align}
\widetilde{\mathcal{U}}^{k_u}_{\mathbb{T}} \widetilde{\mathcal{W}}_{-k_u}\widetilde{\mathcal{U}}_{\mathbb{T}}^{-k_u} 
&= \sum_{r=0}^{N_2-1}e^{-i\pi \tau_{\mathbb T} \frac{(rN_1)^2}{N_{\phi}}}\mathcal{V}_{-rN_1}\widetilde{C}_{r,0}(k_u)\nonumber\\
&= \overline{\mathcal{W}}_{0}(k_u).
\label{eq:final_modes}
\end{align}
Using this definition the matrices $\widetilde{B}_{\mathbb{T}}$ then take the form
\begin{equation}
\widetilde B_{\mathbb T}[\mathbf m_{X_2}]=\widetilde{\mathcal{U}}_{\mathbb T}\overline{\mathcal{W}}^{m_{X_2,N_1-1}}_0(N_1-1)
\cdots
\widetilde{\mathcal{U}}_{\mathbb T}\overline{\mathcal{W}}^{m_{X_2,0}}_0(0).
\label{eq:block_B_fine_definition}
\end{equation}
Since the operators $\mathcal{V}_{-rN_1}$ in $\overline{\mathcal{W}}_0(k_u)$ are identical for all $k_u$, the computation of the $\widetilde{B}_{\mathbb{T}}[\mathbf m_{X_2}]$ matrices becomes considerably more efficient, with only the coefficients $\widetilde{C}_{r,0}(k_u)$ varying between terms. We now define the local orbital tensor
\begin{equation}
B_{k_u}^{(m_{X_2,k_u})}=\widetilde{\mathcal{U}}_{\mathbb T}
\overline{\mathcal W}_{0}^{(m_{X_2,k_u})}(k_u).
\label{eq:local_B_ideal}
\end{equation}
The final translation-invariant MPS then reads
\begin{equation}
\braket{\{m_{X_2,k_u}\}|\Psi_a}=\mathrm{Tr}_{a}
\left[
X_{\rm AR}
\prod_{X_2=N_2-1}^{0}
\prod_{k_u=N_1-1}^{0}
B_{k_u}^{(m_{X_2,k_u})}
\right],
\label{eq:final_MPS_ideal}
\end{equation}
where both products are ordered from left to right with decreasing indices.

\section{Results} \label{sec:results}

Having derived the exact MPS representation of the Laughlin state in an ideal band, we now test the construction numerically and show what information can be extracted from it. We first validate the finite-torus MPS by comparison with the ground-state manifold obtained independently from exact diagonalization (ED). We then turn to the infinite-cylinder formulation, where we benchmark the iDMRG ground state against the exact cylinder MPS. Having established their agreement, we use the converged iDMRG state to study the orbital entanglement spectrum, the cut-dependent entanglement entropy, and the correlation length through the transfer-matrix formalism, and investigate how these quantities evolve with the K\"ahler modulation.

\subsection{Numerical validation of the torus MPS}
\label{sec:numerical_validation_torus}

We first validate the torus MPS derived in Sec.~\ref{sec:Exact Matrix Product State for the ideal band} by comparison with exact diagonalization on finite tori. The $\nu=1/3$  ground-state manifold of the ideal band is obtained independently by exact diagonalization of the projected $V_1$ pseudopotential and compared to the analytical MPS of Eq.~\eqref{eq:final_MPS_ideal}. In both cases the many-body states are expressed in the same hybrid Wannier occupation basis.
The auxiliary space of the exact MPS is the infinite-dimensional CFT Hilbert space. We truncate it by keeping the states $\ket{Q,\eta}$ whose conformal dimension, expressed in terms of the shifted charge label $N=Q+q/2$, satisfies
\begin{equation}
h_{N,\eta}=\frac{(N-q/2)^2}{2q}+|\eta|
\leq P_{\max}+\frac{1}{2}.
\label{eq:conformal_dimension}
\end{equation}
This leads to a finite-dimensional MPS that converges to the exact ground state as $P_{\max}$ increases. 
The truncation is not invariant under the choice of representatives in the mode sum of Eq.~\eqref{eq:final_modes}. Before truncation, any window of $N_2$ consecutive values of $r$ gives the same operator, but a mode $\mathcal V_{-rN_1}$ shifts the level by $rN_1$ and is therefore cut off earlier for larger $|r|$. We use the centered window $-N_2/2 \le r < N_2/2$ throughout to mitigate finite truncation effects (see Appendix~\ref{app:numerical_torus} for more details).

\begin{figure*}
\centering
\includegraphics[width=\textwidth]{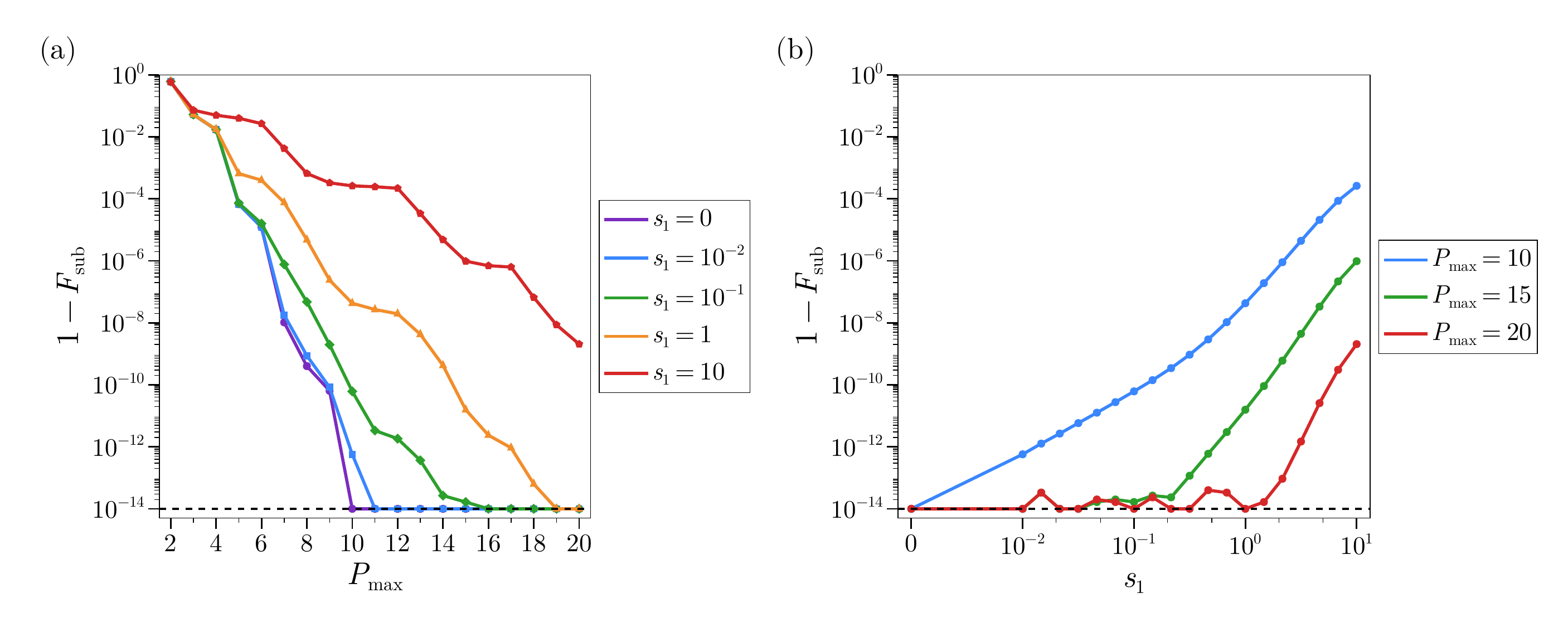}
\caption{
\textbf{Ground-space infidelity between the torus MPS and the exact-diagonalization ground-state manifold} for $\nu=1/3$ on a square torus with $(N_1,N_2,N_e)=(6,4,8)$. The parameter $s_1$ is the amplitude of the first harmonic of the K\"ahler potential, Eq.~\eqref{eq:kaehler_first_harmonic}.
(a) $1-F_{\rm sub}$ as a function of the maximal conformal level $P_{\max}$ for several values of $s_1$. 
(b) $1-F_{\rm sub}$ as a function of $s_1$ for fixed truncations $P_{\max}=10, 15$ and $20$. 
In both panels, the dashed horizontal line marks the numerical-accuracy $10^{-14}$.
}
\label{fig:overlap_ED_MPS_torus}
\end{figure*}

In the absence of K\"ahler potential, the $q$ topological sectors of the Laughlin ground state manifold occur in distinct momentum sectors. In the Bloch or hybrid Wannier bases, these states can appear in the same momentum sector~\cite{Regnault_2012} depending on the choice of $N_1$ and $N_2$. In this case, the MPS states corresponding to different topological sectors have non-zero overlap (their overlap decreasing exponentially with system size) and must be orthonormalized before computing the subspace fidelity
\begin{equation}
F_{\mathrm{sub}}(P_{\max})=
\frac{1}{q} {\mathrm{Tr}} \left[ Q_{\mathrm{ED}}Q_{\mathrm{MPS}}\left(P_{\max}\right)\right],
\label{eq:ED_MPS_subspace_fidelity}
\end{equation}
where $Q_{\rm ED}=\sum_{i=1}^{q}\ket{\Psi_i^{\mathrm{ED} }}\bra{\Psi_i^{\mathrm{ED}}}$ and $Q_{\rm MPS}(P_{\max})=\sum_{i=1}^{q}\ket{\Psi_i^{\mathrm{MPS}}\left(P_{\max}\right)}\bra{\Psi_i^{\mathrm{MPS}}\left(P_{\max}\right)}$ are the projectors onto the ED ground-state manifold and onto the span of the (orthonormalized) truncated MPS states, respectively. 
By construction $0\le F_{\rm sub}\le1$, with $F_{\rm sub}=1$ if and only if the two manifolds coincide.

Figure~\ref{fig:overlap_ED_MPS_torus} (a) shows the ground-space infidelity, $1-F_{\rm sub}$, as a function of $P_{\max}$ for $(N_1,N_2,N_e)=(6,4,8)$ on a square torus \footnote{While the torus has a square aspect ratio, the unit cell is rectangular unless $N_1=N_2$.}. We consider the uniform limit $s_1=0$ together with several nonzero amplitudes of the first harmonic of the K\"ahler potential, up to $s_1=10$, as defined by Eq.~\eqref{eq:kaehler_first_harmonic}.
This includes the strongly modulated regime studied previously  for the ground state~\cite{Shi_2026} and for quasihole excitations~\cite{iyer2026dispersionanyonblochbands}. 
For every $s_1$, the infidelity decreases with $P_{\max}$, validating the ideal-band construction of Sec.~\ref{sec:Exact Matrix Product State for the ideal band}. The convergence with $P_{\max}$, however, slows down as the modulation $s_1$ increases. 
Equivalently, at fixed $P_{\max}$ the infidelity $1-F_{\rm sub}$ grows with $s_1$, as depicted in Fig.~\ref{fig:overlap_ED_MPS_torus}(b). 
This is the behavior expected from Fig.~\ref{fig:Ctilde_decay}. As $s_1$ increases, the coefficients $\widetilde C_{r,0}(k_u)$ spread over a broader range of $r$, so that modes $\mathcal V_{-rN_1}$ with larger $|r|$ contribute to $\overline{\mathcal W}_0(k_u)$ in Eq.~\eqref{eq:final_modes}. Since these modes connect auxiliary states whose conformal dimensions differ by $|r|N_1$, representing them faithfully requires a larger auxiliary space, and hence a larger $P_{\max}$.

\subsection{Infinite cylinder: exact MPS and iDMRG}
\label{sec:numerical_cylinder}

The translation-invariant form of the MPS makes the infinite cylinder geometry directly accessible. 
The cylinder can be viewed as the decompactification limit of the torus geometry introduced in Sec.~\ref{sec:One-dimensional representation: hybrid Wannier basis}, in other words we keep the magnetic unit cell and $N_1$ fixed while taking $N_2\to\infty$. The direction $\mathbf L_1=N_1\mathbf a_1$ remains compact and sets the cylinder circumference 
\begin{equation}
L_1 = N_1\,\ell_1 = N_1 \sqrt{\frac{2\pi}{\tau_2}}\,\ell_B,
\label{eq:cylinder_circumference}
\end{equation}
while $\mathbf L_2=N_2\mathbf a_2$ becomes infinite. For a square magnetic unit cell this reduces to $L_1 = \sqrt{2\pi}\,N_1\ell_B$. A full derivation of the cylinder MPS is given in Appendix~\ref{app:sec:app_ideal_band_MPS_cylinder}.

The exact cylinder MPS provides a reference against which variational methods can be tested. We compare it with the ground state obtained by infinite DMRG (iDMRG) for the model $V_1$ pseudopotential Hamiltonian projected using the modulated form factors of Eq.~\eqref{eq:ideal_form_factors}. For this Hamiltonian, the corresponding ideal-band Laughlin state is an exact zero-energy ground state. Both states are considered in the same topological sector. The iDMRG calculations use an MPO representation with a maximal bond dimension of $1000$ and a Schmidt cutoff of the operator entanglement spectrum at $10^{-10}$, together with randomized 3S subspace expansion~\cite{Hubig_2015,McCulloch_2024}. The exact MPS and iDMRG provide complementary representations of the same state, but truncate their auxiliary spaces differently. In the exact MPS construction, the auxiliary CFT states $\ket{Q,\eta}$ are retained according to their conformal dimension, independently of their Schmidt weights. In contrast, iDMRG retains the states with the largest Schmidt weights, allowing it to reach comparable accuracy with a substantially smaller bond dimension, particularly at larger circumference. 

The properties of an infinite MPS (iMPS) are conveniently expressed in terms of its transfer matrix. For an iMPS with tensors $B_j^{(m)}$, where $j=1,\ldots,N_{\rm cell}$ labels the orbitals within the repeating unit cell of $N_{\rm cell}=\operatorname{lcm}(N_1,q)$ orbitals, the local transfer matrix is
\begin{equation}
E_j
=
\sum_m
B_j^{(m)} \otimes \overline{B_j^{(m)}} ,
\label{eq:local_transfer_matrix}
\end{equation}
and the transfer matrix over one unit cell is the ordered product of the $E_j$
\begin{equation}
E
=
E_{N_{\rm cell}}\cdots E_2E_1 .
\label{eq:unit_cell_transfer_matrix}
\end{equation}
We normalize the infinite MPS such that the dominant eigenvalue of its unit-cell transfer matrix has magnitude one.

To quantify the agreement between the exact MPS and the iDMRG state, we construct their mixed transfer matrix. Denoting the tensors of the exact MPS and iDMRG state by $A_j^{(m)}$ and $B_j^{(m)}$, respectively, its local factors are
\begin{equation}
E_{{\rm mix},j}
=
\sum_m
A_j^{(m)} \otimes \overline{B_j^{(m)}} ,
\end{equation}
and $E_{\rm mix}$ denotes their ordered product over one unit cell. If $\omega_{\rm mix}$ is the eigenvalue of $E_{\rm mix}$ with largest magnitude, we define the fidelity per orbital as
\begin{equation}
F_{\rm orb}
=
|\omega_{\rm mix}|^{1/N_{\rm cell}}.
\label{eq:fidelity_per_orbital}
\end{equation}
Indeed, for a system containing $M$ unit cells the asymptotic overlap is controlled by $|\omega_{\rm mix}|^M$. The $N_{\rm cell}$-th root in Eq.~\eqref{eq:fidelity_per_orbital} therefore converts the overlap per unit cell into an overlap per orbital (or site).

\begin{figure}[t]
    \centering
\includegraphics[width=\columnwidth]{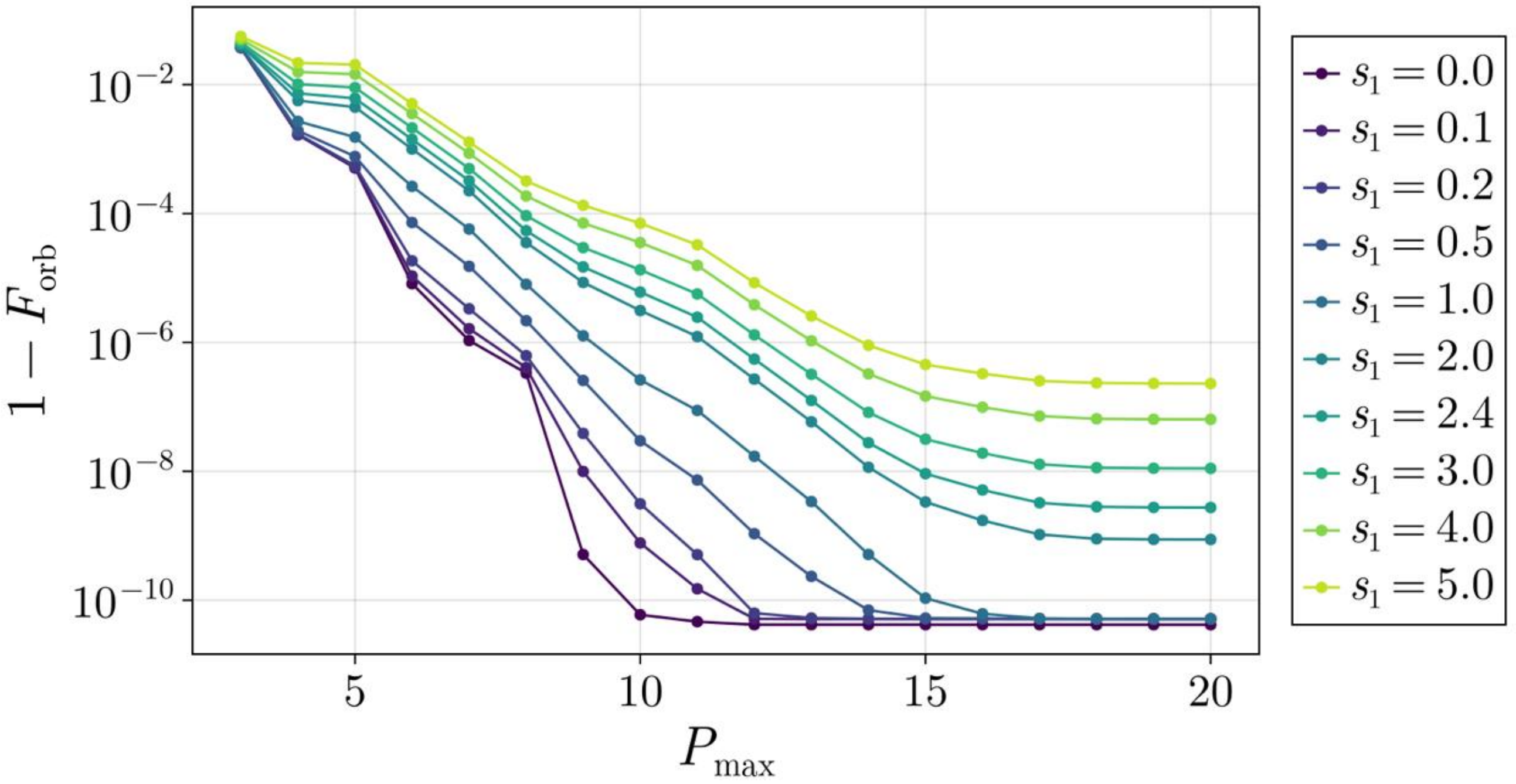}
    \caption{
    \textbf{Infidelity per orbital between the exact cylinder MPS and the iDMRG ground state} for $\nu=1/3$ with $N_1=6$ and $\tau=i$. The parameter $s_1$ is the amplitude of the first harmonic of the K\"ahler potential, Eq.~\eqref{eq:kaehler_first_harmonic}. The infidelity $1-F_{\rm orb}$ is shown as a function of the conformal-dimension cutoff $P_{\max}$ for several values of $s_1$. The exact MPS coefficients are evaluated using $N_2=18$, with the sum over $r$ restricted to $|r|\leq2$. Increasing $P_{\max}$ systematically improves the agreement with the iDMRG state, while stronger K\"ahler modulation leads to a saturation of the infidelity due to the restricted range of $r$. The iDMRG states were initialized from the exact MPS at $P_{\max}=10$ and the corresponding value of $s_1$, with a maximum bond dimension of $\chi=4000$ and a Schmidt truncation cutoff of $10^{-12}$. They were subsequently refined using VUMPS and Grassmann-gradient optimization, with environment-solver tolerances of $10^{-13}$ and a Galerkin error convergence criterion of $10^{-12}$.
    }
    \label{fig:imps_infidelity}
\end{figure}

Figure~\ref{fig:imps_infidelity} shows the corresponding infidelity $1-F_{\rm orb}$ as a function of the conformal-dimension cutoff $P_{\max}$ of the exact MPS, for several values of the K\"ahler modulation $s_1$, retaining contributions with $|r|\leq 2$. For smaller values of $s_1$, increasing $P_{\max}$ systematically improves the agreement with the independently obtained iDMRG state. For weak modulation the convergence is rapid, whereas larger values of $P_{\max}$ are required as $s_1$ is increased. At larger $s_1$, however, the infidelity saturates due to numerical limitations of the exact MPS implementation. As the coefficients $\widetilde C_{r,0}(k_u)$ broaden with increasing $s_1$ (see Fig.~\ref{fig:Ctilde_decay}), the omitted $r=\pm 3$ contributions become increasingly relevant, while their inclusion introduces numerical instabilities. We discuss these numerical limitations further in Appendix~\ref{app:numerical_instabilities}. Unless stated otherwise, the numerical calculations presented below are performed using the more economical iDMRG representation.

\subsection{Physical observables}

All quantities below are extracted from the converged iDMRG state. For observables associated with a particular orbital cut, we denote by $E^{(c)}$ the unit-cell transfer matrix of Eq.~\eqref{eq:unit_cell_transfer_matrix}, with the ordered product chosen to start at the bond $c$ between Wannier orbitals $c$ and $c+1$. Its eigenvalues are
\begin{equation}
    1=|\omega_0|
    \geq
    |\omega_1|
    \geq
    \cdots ,
    \label{eq:order_eigenvalues_transfer}
\end{equation}
where we have used the normalization introduced above, $|\omega_0|=1$. The eigenvalues do not depend on the choice of cut $c$, although the corresponding eigenvectors do.

Cutting the state at bond $c$ gives the Schmidt decomposition $\ket{\Psi}=\sum_i\lambda_i\ket{i_L}\ket{i_R}$, with $\lambda_i\ge0$ and $\sum_i\lambda_i^2=1$. The Schmidt values are encoded in the positive dominant left and right
fixed-point matrices $\rho_L^{(c)}$ and $\rho_R^{(c)}$ of $E^{(c)}$,
which represent the reduced density matrices of the two half-infinite
chains in the auxiliary space. After normalization, the $\lambda_i^2$
are the eigenvalues of
\begin{equation}
\left(\rho_L^{(c)}\right)^{1/2}
\rho_R^{(c)}
\left(\rho_L^{(c)}\right)^{1/2}.
\end{equation}
They define the entanglement energies
\begin{equation}
\xi_i=-\log\lambda_i^2 ,
\label{eq:entanglement_energies}
\end{equation}
which form the orbital entanglement spectrum, and the entanglement entropy
\begin{equation}
S(c)=\sum_i\lambda_i^2\,\xi_i .
\label{eq:entropy_def}
\end{equation}

The rest of the spectrum of $E^{(c)}$ controls how correlations decay along the cylinder. A connected correlation function between orbitals separated by $n$ unit cells decays asymptotically as $|\omega_1|^{n}$. Here $\omega_1$ is the largest subleading eigenvalue within the topological sector under consideration.
Consecutive hybrid Wannier orbitals are separated by $2\pi\ell_B^2/L_1$ along the cylinder axis, so one unit cell corresponds to a distance $2\pi\ell_B^2N_{\rm cell}/L_1$. The correlation length is therefore
\begin{equation}
\ell_{\rm corr}=-\frac{2\pi\ell_B^2N_{\rm cell}}{L_1}\,\frac{1}{\log|\omega_1|}.
\label{eq:correlation_length}
\end{equation}
We focus below on how the orbital entanglement spectrum, entanglement entropy, and correlation length evolve with the K\"ahler modulation $s_1$.

\subsubsection{Orbital entanglement spectrum}

The orbital entanglement spectrum is the set of entanglement energies $\xi_i$ of Eq.~\eqref{eq:entanglement_energies}, resolved by the conserved quantum numbers of the Schmidt states~\cite{Li_Haldane_2008,Lauchli_2010,Sterdyniak_2011}. Because the hybrid Wannier orbitals are localized along the cylinder axis, this orbital cut mimics a real-space cut~\cite{Dubail_2012,Sterdyniak_2012}. 

The continuum LLL of Refs.~\cite{Mong_2012,Bernevig_2013} and the ideal bands considered here differ in which momentum these Schmidt states carry. 
In the LLL, continuous translation symmetry around the circumference conserves the orbital momentum $K_A=\sum_{s\in A}s\,n_s$ of the left half-chain, with $s\in\mathbb Z$ the cylinder-orbital label. Measured from its value in the root partition, $P=K_A-K_A^{(0)}$ is an unbounded non-negative integer. In the auxiliary space, the orbital $s$ corresponds to the mode $\mathcal V_{-s}$, which raises $L_0=Q^2/2q+|\eta|$ by $s$. At fixed auxiliary charge $Q$, the charge-dependent contribution to $L_0$ therefore cancels relative to the root state, and $P$ is identified with the descendant level $|\eta|$. The degeneracies consequently follow the partition counting of the chiral boson~\cite{Li_Haldane_2008}.

In the ideal band, continuous translation symmetry around the circumference is reduced to the discrete magnetic translation $t_1$ by one magnetic unit cell. Since there are $N_1$ magnetic unit cells around the circumference, the corresponding many-body crystal momentum is conserved only modulo $N_1$. A hybrid Wannier orbital $(k_u,X_2)$ has eigenvalue $e^{2\pi ik_u/N_1}$ under $t_1$, so a Schmidt state carries only the crystal momentum
\begin{equation}
P=\sum_{s\in A}k_u(s)\,n_s-K_A^{(0)}\pmod{N_1}.
\label{eq:crystal_momentum}
\end{equation}
The folding of the continuum Laughlin spectrum therefore follows directly from translation symmetry, LLL Schmidt states whose relative momenta differ by an integer multiple of $N_1$ belong to the same crystal-momentum sector of the ideal band. 

The same reduction is
reflected in the exact MPS. The dressed mode $\overline{\mathcal W}_0(k_u)$ of Eq.~\eqref{eq:final_modes} is a sum of modes $\mathcal V_{-rN_1}$, each of which shifts the descendant level by multiples of $N_1$. Thus, at fixed auxiliary charge, the exact MPS tensors preserve the descendant level only modulo $N_1$, which is the CFT counterpart of Eq.~\eqref{eq:crystal_momentum}.

\begin{figure*}[t]
    \centering
\includegraphics[width=\textwidth]{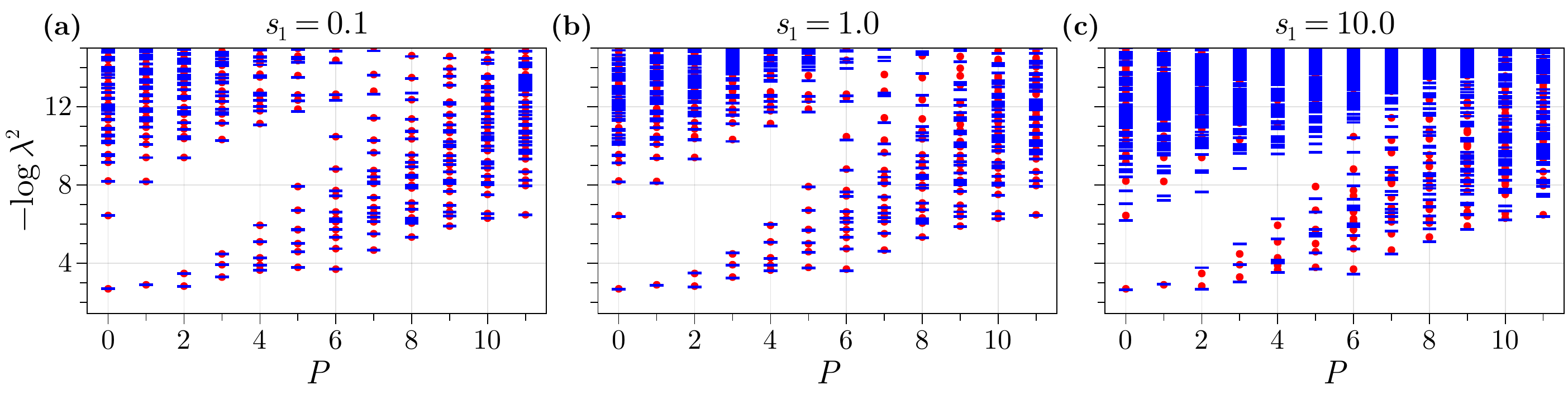}
    \caption{
    \textbf{Orbital entanglement spectrum on the infinite cylinder for $N_1=12$.} The entanglement energies
    $\xi_i$ are obtained from the converged iDMRG state and shown as a function of the many-body momentum sector $P$, measured relative to the root-partition momentum in the same charge sector. Only the $Q=0$ sector is shown. The orbital cut is taken inside the unit cell. Here $s_1$ controls the amplitude of the first harmonic of the K\"ahler potential defined in Eq.~\eqref{eq:kaehler_first_harmonic}. Red markers show the continuum LLL Laughlin spectrum at the same cylinder circumference $L_1\simeq30.08\,\ell_B$ folded modulo $N_1$, while blue markers show the corresponding ideal-band spectrum for (a) $s_1=0.1$, (b) $s_1=1$, and (c) $s_1=10$. 
    }
    \label{fig:oes_cylinder}
\end{figure*}

The ideal-band spectrum should therefore be compared with the Laughlin spectrum folded modulo $N_1$. For $s_1\to0$, $\widetilde C_{r,0}(k_u)\propto\delta_{r,0}$ and the two spectra coincide. At finite $s_1$, Laughlin levels that differ by multiples of $N_1$ fall into the same $P$ sector and can hybridize. In the exact MPS language, this mixing is generated by the $r\neq0$ terms of Eq.~\eqref{eq:final_modes}, whose weights decay with $|r|$ but broaden as $s_1$ increases (Fig.~\ref{fig:Ctilde_decay}).
The lowest level of each sector is well separated in $\xi$ from its folded partners and is barely affected, whereas the dense high-$\xi$ part reorganizes. Figure~\ref{fig:oes_cylinder} shows this behavior for $N_1=12$ ($L_1\simeq30.08\,\ell_B$, $\tau=i$). At $s_1=0.1$ the ideal-band spectrum lies on top of the folded Laughlin spectrum. At $s_1=1$ small shifts become visible. At $s_1=10$ the high-$\xi$ part departs substantially from the folded Laughlin spectrum, while the low-lying structure of each momentum sector retains the characteristic Laughlin counting.

\subsubsection{Entanglement entropy}
\label{subsec:entanglement_entropy}

\begin{figure}[t]
    \centering
\includegraphics[width=1.1\columnwidth]{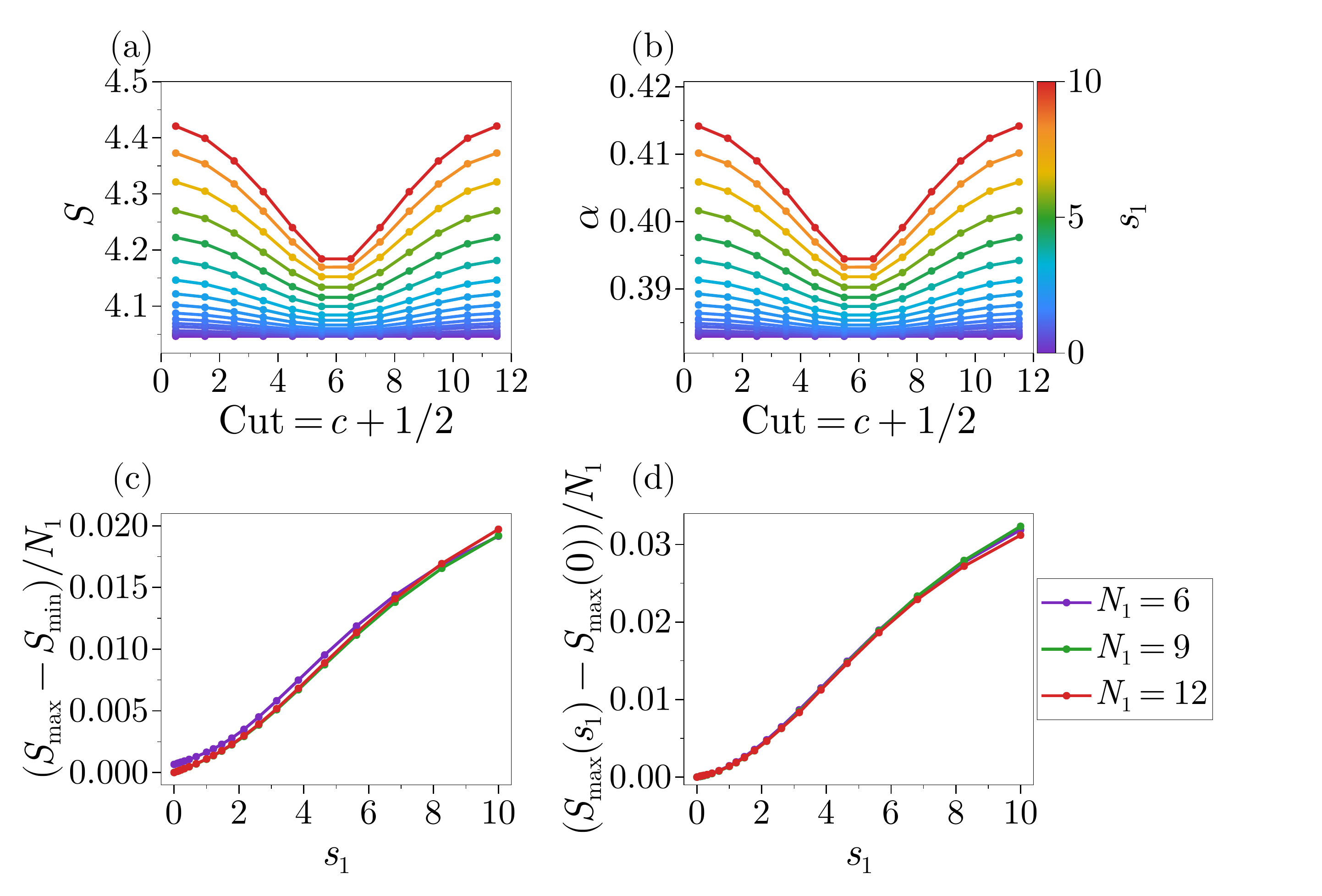}
    \caption{
\textbf{Entanglement entropy on the infinite cylinder as a function of the
K\"ahler modulation.} Here $s_1$ controls the amplitude of the first
harmonic of the K\"ahler potential defined in
Eq.~\eqref{eq:kaehler_first_harmonic}.
(a) Entanglement entropy $S$ as a function of the orbital cut for
$N_1=12$ and selected values of $s_1$.
(b) Corresponding area-law coefficient $\alpha$ as a function of the orbital cut for $N_1=12$, extracted using $\gamma=\log\sqrt{3}$.
(c) Amplitude of the variation of the entanglement entropy over the
different orbital cuts, normalized by $N_1$,
$(S_{\max}-S_{\min})/N_1$, as a function of $s_1$ for
$N_1=6,9,$ and $12$.
(d) Change in the maximal entanglement entropy relative to its value at $s_1=0$, normalized by $N_1$, $(S_{\max}(s_1)-S_{\max}(0))/N_1$, as a function of $s_1$ for $N_1=6,9,$ and $12$.
The iDMRG states are initialized from the root partitions, with a maximum bond dimension of $\chi=10{,}000$ and a Schmidt truncation cutoff of $10^{-8}$.
}
\label{fig:entropy_cylinder}
\end{figure}

For a gapped topological phase, the entropy of Eq.~\eqref{eq:entropy_def} obeys an area law~\cite{Preskill_2006,Wen_2006},
\begin{equation}
S(c)=\alpha N_1-\gamma,
\label{eq:area_law_entropy}
\end{equation}
where $\alpha$ is a nonuniversal coefficient per orbital and $\gamma=\log\sqrt3$ is the topological entanglement entropy of the $\nu=1/3$ Laughlin state~\cite{Preskill_2006,Wen_2006,Dong_2008}. For an orbital cut the same form holds up to finite-size corrections~\cite{Haque_2007,Benoit_2019,estienne2021universal}. In the LLL, $S(c)$ does not depend on the cut because magnetic translation symmetries relate successive cuts. In the ideal band it does, and Fig.~\ref{fig:entropy_cylinder}(a) shows that the dependence of the entropy on the position of the cut grows with $s_1$. For the positive $s_1$ considered here, the entropy is largest for the cut at the unit-cell boundary, $c=0$, and smallest at its center.

The origin of this modulation is more easily understood when the K\"ahler potential varies only along the cylinder axis, $\widetilde\rho=\widetilde\rho(v)$. The hybrid Wannier transformation is then diagonal, $\widetilde C_{r,X_2}(k_u)\propto\delta_{r,X_2}$, and the ideal-band state is a diagonal rescaling of the Laughlin state (Appendix~\ref{app:one_directional_kaehler}),
\begin{equation}
\ket{\Psi_{\rm ideal}}\propto\exp\Big(\frac{1}{2}\sum_j\epsilon_j\hat n_j\Big)\ket{\Psi_{\rm L}},
\qquad
\epsilon_j=\log I\big(k_u(j)\big),
\label{eq:entropy_diagonal_deformation}
\end{equation}
where $j$ orders the orbitals along the axis and $I(k_u)$ is the normalization of Eq.~\eqref{eq:single_particle_ideal}. To gain qualitative insight into the cut dependence of the entanglement entropy, we consider a local quadratic expansion of $\epsilon_j$ around the cut position $y_c=c+\tfrac12$. Within this quadratic approximation, the constant and linear terms are proportional to the particle number and to the conserved momentum, and only change the normalization within a sector. The first nontrivial contribution is therefore the term proportional to the curvature $\epsilon''(y_c)$. 
Using the Gaussian structure of the Laughlin CFT MPS on the cylinder~\cite{Mong_2012,Benoit_2019}, reviewed in Appendix~\ref{app:sec:app_ideal_band_MPS_cylinder}, this quadratic term can be interpreted as a local change of the effective cylinder circumference,
\begin{equation}
    L_{1,\rm eff}(c)
    \simeq
    L_1
    \left[
        1-\frac{\epsilon''(y_c)}
        {4\gamma_{\rm cyl}^2}
    \right],
    \qquad
    \gamma_{\rm cyl}^2=
    \left(\frac{2\pi\ell_B}{L_1}\right)^2 .
    \label{eq:entropy_effective_circumference}
\end{equation}
Within this local approximation, the cut dependence of the entropy can therefore be viewed as arising from a modulation of the effective circumference entering the area law.

For the first harmonic, $\epsilon''(y)=-(2\pi/N_1)^2\epsilon(y)$, so the effective-circumference correction to the entropy is in phase with $\epsilon(y)$. The linear-response result derived in Appendix~\ref{app:one_directional_kaehler} shows that the spatially ordered orbital occupation is also in phase with $\epsilon(y)$. Hence the entropy and the orbital occupation have the same spatial phase. For the orbital ordering used in our numerical calculation, $\epsilon(y)$ is largest near the boundary of the MPS unit cell and smallest near its center. This accounts for the behavior in Fig.~\ref{fig:entropy_cylinder}(a): the entropy is largest for the cut near the unit-cell boundary, corresponding to cut $c=0$ in our convention, and decreases toward the middle of the unit cell, where it reaches its minimum. The persistence of the same qualitative occupation pattern when the K\"ahler potential varies in both directions suggests that this mechanism captures the dominant spatial dependence, while the additional orbital mixing modifies its quantitative form.

However, since the correlation length spans an $O(N_1)$ number of orbitals, comparable to the modulation period, the local quadratic approximation should be understood as a qualitative argument. While it captures the relative spatial phase of the entropy and the orbital occupation, it substantially overestimates the amplitude of the entropy modulation observed numerically.

We now investigate the circumference dependence of the entanglement entropy. Assuming $\gamma=\log\sqrt3$ at every cut, Fig.~\ref{fig:entropy_cylinder}(b) shows the corresponding local coefficient $\alpha(c)=[S(c)+\gamma]/N_1$. If the modulation is an area-law effect, the cut-dependent part of $S$ must scale with $N_1$. Figure~\ref{fig:entropy_cylinder}(c) confirms this: the amplitude $(S_{\max}-S_{\min})/N_1=\alpha_{\max}-\alpha_{\min}$ collapses onto a single curve for $N_1=9$ and $12$, with deviations for $N_1=6$ consistent with $O(1/N_1)$ corrections to Eq.~\eqref{eq:area_law_entropy}. The same collapse holds for the shift of the maximal entropy, $[S_{\max}(s_1)-S_{\max}(0)]/N_1$ [Fig.~\ref{fig:entropy_cylinder}(d)]. The K\"ahler modulation therefore acts on the nonuniversal coefficient $\alpha$, both through its cut dependence and through its overall value, and leaves the topological term unchanged within our resolution.

\subsubsection{Correlation lengths}\label{subsec:correlation}

\begin{figure}[t]
    \centering
    \includegraphics[width=\columnwidth]{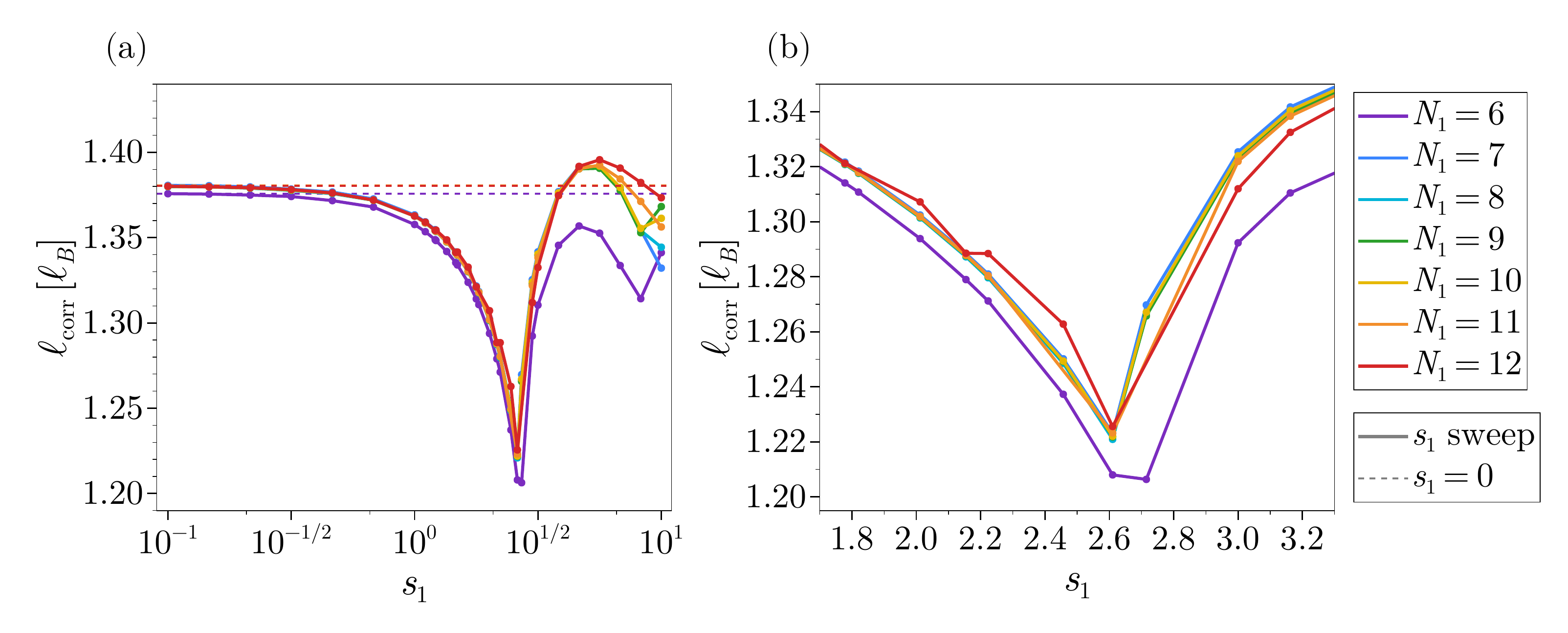}
    \caption{
    \textbf{Correlation length under K\"ahler deformation.}
    Correlation length $\ell_{\rm corr}$ extracted from the largest
    subleading eigenvalue of the iDMRG transfer matrix in the charge-neutral, zero-momentum sector $(N=0,P=0)$ through Eq.~\eqref{eq:correlation_length}, as a function of $s_1$ for
    different $N_1$. 
    (a) Full dependence on $s_1$. The dashed horizontal lines indicate the corresponding
    undeformed values at $s_1=0$.
    (b) Enlarged view of the region around the minimum $s_1\simeq 2.6$.
    The correlation length remains of order
    $\ell_B$ throughout the deformation and exhibits a pronounced
    minimum near $s_1\simeq 2.6$ for all considered $N_1$.
    The iDMRG states are initialized from the root partitions, with a maximum bond dimension of $\chi=10{,}000$ and a Schmidt truncation cutoff of $10^{-8}$. 
    }
    \label{fig:correlation_length}
\end{figure}

We extract the correlation length along the cylinder axis from the transfer matrix of the converged iDMRG state, using Eq.~\eqref{eq:correlation_length}. Figure~\ref{fig:correlation_length}(a) shows the dependence of $\ell_{\rm corr}$ on $s_1$ for different cylinder circumferences, while panel (b) shows a zoom around the minimum. As $s_1$ increases, $\ell_{\rm corr}$ decreases monotonically until it reaches a pronounced minimum around $s_1\simeq 2.6$, whose position is remarkably insensitive to the cylinder circumference. Beyond this minimum, the correlation length increases again toward its LLL value. We first discuss the two limits of small and large $s_1$, which can be compared to previous works, before turning to the intermediate regime.

\begin{figure}[t]
    \centering
    \includegraphics[width=1.1\columnwidth]{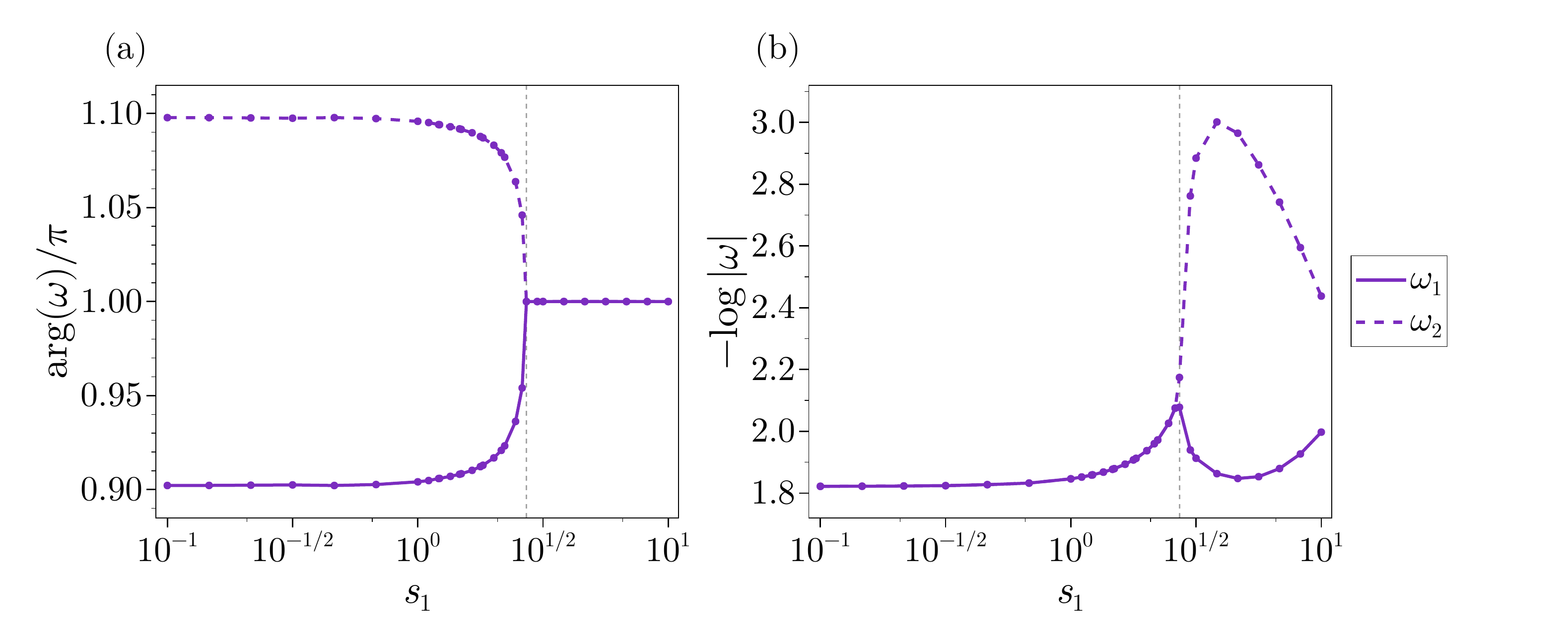}
    \caption{
    \textbf{Evolution of the transfer-matrix spectrum under K\"ahler deformation.}
    Phases and absolute values of the two eigenvalues $\omega_1$
    and $\omega_2$ in the charge-neutral, zero-momentum
    $(N=0,P=0)$ sector for $N_1=6$, as a function of $s_1$.
    (a) Eigenvalue phases $\arg(\omega)/\pi$.
    (b) Negative logarithm of the eigenvalue absolute values $-\log|\omega|$.
    At small $s_1$, the two eigenvalues form a complex-conjugate
    pair and have the same absolute value.
    As $s_1$ increases, they approach the negative real axis,
    where they coalesce and subsequently split into two distinct
    real negative eigenvalues.
    The decrease of $-\log|\omega_1|$ beyond this point accounts
    for the sharp increase of the correlation length observed
    in Fig.~\ref{fig:correlation_length}.
    The vertical dashed line indicates the position of the
    numerically sampled minimum of $\ell_{\rm corr}$ for $N_1=6$.
    }
    \label{fig:transfer_spectrum}
\end{figure}

\paragraph{Weak modulation.} For the Laughlin state at filling $\nu=1/3$ in the LLL, the correlation length rapidly converges with increasing cylinder circumference to the thermodynamic-limit value $\ell_{\rm corr}/\ell_B=1.381(1)$~\cite{Estienne2015}. At small $s_1$ ($s_1\lesssim 0.1$), both the correlation length and its finite-size dependence remain close to those of the LLL, with the thermodynamic-limit value essentially reached for $N_1>7$. In the uniform LLL ($s_1=0$), the pair correlation function $g(r)$ of the $\nu=1/3$ Laughlin state approaches unity at large distances through exponentially damped oscillations~\cite{Levesque_2000,Fulsebakke_2023}.
In the thermodynamic limit, its asymptotic behavior is well described by
\begin{equation}
g(r)-1 \propto \frac{e^{-r/\ell_{\rm corr}}}{\sqrt{r}}\cos(k_0r+\varphi),
\label{eq:asymptotic_correlations}
\end{equation}
where $\ell_{\rm corr}$ is the correlation length,
$k_0$ is the oscillation wavevector, and $\varphi$
is a constant phase. From the Monte Carlo calculations
presented in Appendix~\ref{app:lattice_limit}, we obtain $k_0\simeq 1.38\ell_B^{-1}$. In the transfer-matrix spectrum, these damped oscillations manifest themselves as a complex-conjugate pair of subleading eigenvalues $\omega_1$ and $\omega_2$ in the charge-neutral, zero-momentum $(N=0,P=0)$ sector. While their absolute value determines the correlation length through Eq.~\eqref{eq:correlation_length}, their phases encode the oscillation wavevector $k_0$. For a transfer matrix spanning one magnetic unit cell, the two phases are given by $\pm k_0a$ (modulo $2\pi$), where $a=\sqrt{2\pi}\ell_B$ is the magnetic unit-cell spacing.
Figure~\ref{fig:transfer_spectrum}(a) shows the evolution of the phases of the two eigenvalues $\omega_1$ and $\omega_2$ as a function of $s_1$ for $N_1=6$, while panel (b) shows the negative logarithm of their absolute values, $-\log|\omega|$. At small $s_1$, the two phases are approximately $0.9\pi$ and $1.1\pi$ modulo $2\pi$. Choosing the representative $k_0a\simeq1.1\pi$, we obtain $k_0\simeq1.38\ell_B^{-1}$, consistent with the value extracted from the density-density correlations using Monte Carlo sampling in Appendix~\ref{app:lattice_limit}. We label the two eigenvalues such that $|\omega_1|\geq|\omega_2|$ (according to Eq.~\eqref{eq:order_eigenvalues_transfer}).

\paragraph{Strong modulation.} To understand why the correlation length remains close to its LLL value at large $s_1$, we consider the $s_1\to\infty$ limit. In this limit, the weight of the many-body wave function becomes concentrated around the minima of the K\"ahler potential, and the ideal-band Laughlin state reduces to a lattice Laughlin state~\cite{Tu_2014,Deshpande_2016,Glasser_2016}. In Appendix~\ref{app:lattice_limit}, we compute the density-density correlations in this limit using Monte Carlo sampling. For the square lattice, we find a correlation length of approximately $1.4(1)\ell_B$, consistent with the behavior observed at large $s_1$ in Fig.~\ref{fig:correlation_length}, although the range $s_1\leq10$ considered here has not yet reached the asymptotic lattice Laughlin regime. However, this proximity to the LLL value is not a generic feature of ideal bands, but depends on the geometry of the underlying lattice. In particular, rectangular lattices exhibit anisotropic correlation lengths, while the triangular lattice yields a larger correlation length. 

The approach to this limit is not smooth either. 
At large deformations ($s_1\gtrsim 5$), the absolute value of $\omega_1$ begins to decrease again, as seen in Fig.~\ref{fig:transfer_spectrum}(b), and competes with a separate branch of eigenvalues with phases close to zero (not shown in the figures). This competition may account for the additional features observed in $\ell_{\rm corr}$ at large $s_1$ in Fig.~\ref{fig:correlation_length}(a), where the iDMRG calculations also become more difficult to converge and exhibit a stronger finite-size dependence.

\paragraph{Intermediate modulation.} The nonmonotonic behavior of $\ell_{\rm corr}$ between these two limits, and in particular the pronounced minimum near $s_1\simeq 2.6$, can be understood from the evolution of the transfer-matrix spectrum in Fig.~\ref{fig:transfer_spectrum}. Introducing the periodic K\"ahler modulation
$\widetilde{\rho}(u,v)$ concentrates the electronic
density around the minima of $\widetilde{\rho}$ and
competes with the intrinsic oscillations of the Laughlin liquid. Since the wavevector
\begin{equation*}
2\pi/a\simeq2.51\ell_B^{-1}
\end{equation*}
of the periodic modulation is close to the difference $2k_0\simeq2.76\ell_B^{-1}$ between the wavevectors of the two correlation modes, the modulation induces a nearly resonant coupling between them. As $s_1$ increases, the common absolute value of the two eigenvalues decreases, as shown by the increase of $-\log|\omega|$ in Fig.~\ref{fig:transfer_spectrum}(b), leading to a reduction of $\ell_{\rm corr}$. At the same time, their phases progressively approach $\pi$, as shown in Fig.~\ref{fig:transfer_spectrum}(a).
Near $s_1\simeq 2.6$, the evolution of the transfer-matrix spectrum suggests that the two complex-conjugate eigenvalues meet on the negative real axis and subsequently split into two real negative eigenvalues. Beyond this point, the two branches in Fig.~\ref{fig:transfer_spectrum}(b) separate: $-\log|\omega_1|$ decreases while $-\log|\omega_2|$ increases rapidly. Since the correlation length is determined by the eigenvalue with the largest absolute value, the sharp decrease of $-\log|\omega_1|$ accounts for the sharp increase of $\ell_{\rm corr}$ beyond the minimum. Physically, this corresponds to an incommensurate-to-commensurate crossover, in which the oscillation wavevector becomes locked to $\pi/a$. Consequently, the oscillation wavelength becomes exactly twice the magnetic unit-cell spacing, and the leading density correlations alternate in sign from one magnetic unit cell to the next. 
The weak dependence of the position of the minimum on the cylinder circumference suggests that this crossover is an intrinsic bulk property of the ideal-band Laughlin state. Further insight into this mechanism can be gained by considering a one-directional K\"ahler deformation. In Appendix~\ref{app:correlation_length_1d}, we show that the nonmonotonic behavior of $\ell_{\rm corr}$ persists in this case and derive an approximate analytical expression for the correlation length using perturbation theory on the transfer matrix.

Since the neutral transfer-matrix spectrum encodes the asymptotic behavior of the density-density correlations, it would be interesting to investigate how the observed changes in these correlations are reflected in the neutral collective excitation spectrum. A detailed study of the effect of the K\"ahler potential on the neutral collective mode within the single-mode approximation (SMA) is left for future work~\cite{FutureSMA}.

\section{Conclusion}

In this work, we have extended the exact MPS construction of fractional quantum Hall model states to ideal Chern bands. Although the construction applies more generally to CFT-derived model states, we have focused on the Laughlin state for simplicity. The key observation is that the holomorphic structure of ideal bands allows us to carry out the CFT construction in a hybrid Wannier basis. The K\"ahler factor can then be absorbed into the measure of the CFT correlator. The nonunitary transformation between Landau-level and hybrid Wannier orbitals then expresses the ideal-band vertex operators as linear combinations of Landau-level vertex operators, with coefficients that depend on the K\"ahler potential and encode the nonuniform quantum geometry of the ideal band. We then use these operators to construct a translation-invariant MPS for the Laughlin state on the torus and infinite cylinder.

We validated the construction by comparing the exact MPS with the ground-state manifold obtained from exact diagonalization on the torus and with independently converged iDMRG states on the infinite cylinder. The agreement confirms the analytical construction, but it also reveals numerical difficulties at stronger K\"ahler deformations. As the modulation increases, a broader range of LLL orbitals contributes to the expansion of each hybrid Wannier orbital, requiring larger auxiliary spaces. The corresponding MPS matrix elements can also become very large, leading to numerical instabilities. We showed that these difficulties can be reduced by increasing the numerical precision used to construct and canonicalize the MPS. However, the computational cost becomes prohibitive at larger circumferences. We therefore rely on iDMRG to study the entanglement and correlation properties of the state. The strength of the exact MPS construction lies in the analytical or semi-analytical understanding it provides of the iDMRG results.

As a concrete application, we investigated how the nonuniform quantum geometry affects the properties of the ideal-band Laughlin state at $\nu=1/3$, focusing on the orbital entanglement spectrum, entanglement entropy, and correlation length. As derived from the analytical structure of the exact MPS, the orbital entanglement spectrum is, to a first approximation, a folded version of the LLL spectrum. As the K\"ahler modulation increases, higher entanglement levels undergo a substantial reorganization, while the low-lying structure remains intact. The entanglement entropy develops a dependence on the position of the orbital cut within the magnetic unit cell, in contrast to the uniform LLL. We showed that this modulation approximately scales with the cylinder circumference and that its spatial dependence can be related, within a local approximation, to the modulation of the orbital occupations. Finally, we analyzed the correlation length through the transfer-matrix spectrum of the converged iDMRG states. It remains close to its LLL value $\ell_{\rm corr}\simeq 1.38\,\ell_B$ for weak modulation. At large modulation, it approaches the correlation length of the lattice Laughlin state obtained in the $s_1\to\infty$ limit, which for the square lattice is again close to the LLL value, although the asymptotic regime has not yet been reached for $s_1\leq10$. In between, it exhibits a pronounced minimum around $s_1\simeq 2.6$. We traced this minimum to the nearly resonant coupling between the intrinsic density oscillations of the Laughlin liquid and the periodic modulation, which locks the oscillation wavevector to the magnetic Brillouin-zone boundary.

The exact MPS construction developed here provides a starting point for further investigations of fractional Chern insulators in ideal bands. In particular, it could be used alongside numerical methods such as exact diagonalization and iDMRG to compute overlaps between ideal-band model wave functions and the ground states of more general interacting Hamiltonians, testing how accurately these model states describe fractional Chern insulators beyond their parent Hamiltonians. While our construction was illustrated by considering the Laughlin state, it naturally extends to other CFT-derived model states, including non-Abelian states, and to neutral and charged excitations, allowing their energy dispersions to be investigated.

\acknowledgments

A.F.~and N.R.~acknowledge helpful discussions with M.~Stoudenmire, M.~Fishman, Y.~Kwan, and J.~Herzog-Arbeitman. N.R. thanks Mina-Lou Schleith for fruitful discussions. A.F.~thanks L.~Devos for his help in updating MPSKit.jl. R.I. and C.P. are supported by the Israel Science Foundation (ISF) grant No. 2307/24.
R.I. is grateful for the hospitality of Perimeter Institute, where part of this work was carried out. Research at Perimeter Institute is supported in part by the Government of Canada through the Department of
Innovation, Science and Economic Development and by the Province of Ontario through the Ministry of
Colleges and Universities. This work was supported by a grant from the Simons Foundation (1034867,
Dittrich).
A.F. and R.T. are supported by the Deutsche Forschungsgemeinschaft (DFG, German Research Foundation) through Project-ID 258499086 -- SFB 1170 and through the W\"urzburg-Dresden Cluster of Excellence on Complexity, Topology and Dynamics in Quantum Matter -- ctd.qmat Project-ID 390858490 -- EXC 2147. 
C.P. thanks the Alexander Zaks scholarship for its support. The Flatiron Institute is a division of the Simons Foundation. 
R.Q. is funded by the Army Research Office (ARO) under Early Career Program Grant No. W911NF-26-1-A283 and the Sloan Fellowship.
V.C. is funded by the Natural Sciences and Engineering Research Council of Canada (NSERC), through Discovery Grant RGPIN-2026-07726 and Discovery Launch Supplement DGECR-2026-00075, and by a 2025-2026 Connaught New Researcher Award from the University of Toronto's Connaught Fund. / V.C. est financ\'e par le Conseil de recherches en sciences naturelles et en g\'enie du Canada (CRSNG), au moyen de la subvention \`a la d\'ecouverte RGPIN-2026-07726 et du suppl\'ement Tremplin vers la d\'ecouverte DGECR-2026-00075, ainsi que par un Prix Connaught pour les nouveaux chercheurs 2025-2026 du Fonds Connaught de l'Universit\'e de Toronto.

Large language models (Gemini Neon, Hydrogen, and Helium, Google, and Claude Opus 5.5, Anthropic) were used to reproduce the implementation of the exact MPS construction, to check all numerical results, and to support the analytical derivation of Appendix~\ref{app:correlation_length}.

\bibliography{merged_references}

\clearpage

\widetext

\appendix

\section{Magnetic translations and torus boundary conditions}
\label{app:magneticbloch}

In this appendix we spell out the magnetic translation algebra and torus boundary conditions used in Sec.~\ref{sec:hybrid_wannier_function}. We follow the notations of Ref.~\cite{Benoit_2019}. We consider a single particle in a uniform magnetic field on a two-dimensional torus and work in Landau gauge. We write the physical vector potential as
\begin{equation}
\mathbf A_{\rm phys}=\frac{\hbar}{e}\ell_B^{-2}(-y,0),
\end{equation}
or equivalently introduce the rescaled gauge connection
\begin{equation}
\mathcal A
\equiv
\frac{e}{\hbar}\mathbf A_{\rm phys}=\ell_B^{-2}(-y,0).
\end{equation}
In what follows, $\mathcal A$ is the quantity that enters the covariant derivative.

The torus is generated by the two vectors
\begin{equation}
\mathbf L_1=(L_1,0),
\qquad
\mathbf L_2=(L_2\cos\theta,L_2\sin\theta),
\end{equation}
and we use the dimensionless coordinates $(u,v)\in[0,1)^2$ in the magnetic unit cell, which is defined by the vectors $\mathbf a_1 = \mathbf L_1/N_1$ and $\mathbf a_2 = \mathbf L_2/N_2$, so that
\begin{equation}
\mathbf{r}=u\mathbf{a}_1+v\mathbf{a}_2, \quad u\equiv u+N_1, \quad v\equiv v+N_2.
\end{equation}
Equivalently, after identifying the plane with $\mathbb{C}$, we introduce the complex holomorphic coordinate
\begin{equation}
w=\ell_1(u+\tau v),\qquad \ell_1=|\mathbf a_1| = \frac{L_1}{N_1}
\end{equation}
with 
\begin{equation}
\tau=\frac{N_1L_2}{N_2L_1}e^{i\theta}=\tau_1+i\tau_2
\label{eq:app_tau_unit_cell}
\end{equation}
the modular parameter of the magnetic unit cell. The modular parameter of the full torus is 
\begin{equation}
\tau_{\mathbb T} = (N_2/N_1)\tau.
\label{eq:app_tau}
\end{equation}
The total number of flux quanta through the torus is
\begin{equation}
N_\phi = \frac{\mathbf{L}_1\times \mathbf{L}_2}{2\pi \ell^{2}_{B}}
=
\frac{L_1L_2\sin\theta}{2\pi\ell_B^2}
=
\frac{N_1N_2\ell^2_1\tau_2}{2\pi\ell_B^2}.
\label{eq:app:flux}
\end{equation}

Magnetic translations implement spatial translations together with the gauge transformation required in the presence of the vector potential. For a displacement $\mathbf l=(l_x,l_y)$, we use
\begin{equation}
t(\mathbf l)
=
\exp\!\left[
\mathbf l\cdot(\nabla-i\mathcal A)
-
i\ell_B^{-2}\mathbf l\times\mathbf r
\right],
\label{eq:app_magnetic_translation_operator}
\end{equation}
where $\mathbf l\times\mathbf r=l_xr_y-l_yr_x$.  To express this operator in torus coordinates, we use
\begin{equation}
x=\ell_1(u+\tau_1v),
\qquad
y=\ell_1\tau_2v,
\label{eq:app_coordinates_torus}
\end{equation}
which gives
\begin{equation}
\partial_x=\frac{1}{\ell_1}\partial_u,
\qquad
\partial_y=-\frac{\tau_1}{\ell_1\tau_2}\partial_u
+
\frac{1}{\ell_1\tau_2}\partial_v.
\end{equation}
Writing the displacement in unit cell coordinates as
\begin{equation}
\mathbf l=l_u\mathbf a_1+l_v\mathbf a_2,
\end{equation}
we have
\begin{equation}
l_x=\ell_1l_u+\ell_1\tau_1l_v,
\qquad
l_y=\ell_1\tau_2l_v.
\end{equation}
Substituting these relations into Eq.~\eqref{eq:app_magnetic_translation_operator} gives
\begin{equation}
t(l_u,l_v)
=
\exp\!\left[
l_u\partial_u+l_v\partial_v
+
i\ell_B^{-2}\ell_1^2\tau_2\,l_v(u+\tau_1v)
\right].
\label{eq:app_t_lu_lv}
\end{equation}

We choose as representatives 
\begin{equation}
\gamma_i(s)=s\mathbf L_i,
\qquad s\in[0,1],
\qquad i=1,2,
\end{equation}
of the two fundamental non-contractible cycles, where the endpoints $\mathbf 0$ and $\mathbf L_i$ are identified on the
torus. We parametrize the
corresponding boundary conditions by
$\boldsymbol\varphi=(\varphi_u,\varphi_v)\in [0,1)^2$
\begin{equation}
t(\mathbf{L}_1)\ket{\psi}=e^{2\pi i\varphi_u}\ket{\psi},
\qquad
t(\mathbf{L}_2)\ket{\psi}=e^{2\pi i\varphi_v}\ket{\psi}.
\end{equation}
The boundary conditions with unit eigenvalues correspond to
$\boldsymbol\varphi=\mathbf 0$. 
Using Eqs.~\eqref{eq:app_t_lu_lv} and~\eqref{eq:app:flux}, the generic boundary conditions take the coordinate-space form
\begin{align}
\psi(w+N_1\ell_1)
&=
e^{2\pi i\varphi_u}\psi(w),
\label{eq:app_tbc_L1}
\\
\psi(w+N_2\ell_1\tau)
&=
e^{2\pi i\varphi_v}e^{-2\pi iN_2(u+\tau_1v)-i\pi N_2^2\tau_1}
\psi(w).
\label{eq:app_tbc_L2}
\end{align}
The second phase is the gauge transformation associated with translating around the $\mathbf{L}_2$ cycle in the Landau gauge. They can be derived using the Baker--Hausdorff identity for the magnetic translation operators $t(\mathbf{L}_1)$ and $t(\mathbf{L}_2)$.

It is useful to separate the Gaussian factor from the holomorphic part of a LLL wave function:
\begin{equation}
\psi(w)
=
e^{-\pi \tau_2v^2}f(w).
\end{equation}
Then Eqs.~\eqref{eq:app_tbc_L1}--\eqref{eq:app_tbc_L2} imply
\begin{align}
f(w+N_1\ell_1)
&=
e^{2\pi i\varphi_u} f(w),
\label{eq:app_f_periodic_1}
\\
f(w+N_2\ell_1\tau)
&=
e^{2\pi i\varphi_v} e^{-i\pi N_2^2\tau}
e^{-2\pi iN_2 w/\ell_1}
f(w).
\label{eq:app_f_periodic_2}
\end{align}

Besides having to satisfy the periodic boundary conditions of Eq.~\eqref{eq:app_tbc_L1} and Eq.~\eqref{eq:app_tbc_L2} we also want the single-particle states to be eigenstates of the magnetic translation operators:
\begin{equation}
t_1=t(1,0)=e^{\partial_u},
\qquad
t_2=t(0,1) = e^{2\pi i (u+\tau_1 v)+\pi i \tau_1}e^{\partial_v}.
\end{equation}
These satisfy the commutation relation:
\begin{equation}
t_1t_2=e^{2\pi i \frac{N_{\phi}}{N_1N_2}}\, t_2t_1.
\end{equation}
Thus $t_1$ and $t_2$ commute when there is one flux quantum per magnetic unit cell,
\begin{equation}
N_\phi=N_1N_2.
\end{equation}

The two operators $t_1$ and $t_2$ can therefore be simultaneously diagonalized.
The simultaneous eigenstates of $t_1$ and $t_2$ are the magnetic Bloch states~\cite{Zak_1964,Haldane_1985}:
\begin{align}
t_1\psi_{k_u,k_v,\boldsymbol\varphi}
&=
e^{2\pi i (k_u+\varphi_u)/N_1}\psi_{k_u,k_v,\boldsymbol\varphi},
\\
t_2\psi_{k_u,k_v,\boldsymbol\varphi}
&=
e^{2\pi i (k_v+\varphi_v)/N_2}\psi_{k_u,k_v,\boldsymbol\varphi},
\end{align}
with
\begin{equation}
k_u=0,\ldots,N_1-1,
\qquad
k_v=0,\ldots,N_2-1.
\end{equation}
A convenient representative satisfying the boundary conditions is 
\begin{align}
\psi_{k_u,k_v,\boldsymbol\varphi}(w)
&=
\mathcal N_{\rm LLL}
e^{-\pi \tau_2v^2} e^{2\pi i\frac{(k_u+\varphi_u)\varphi_v}{N_\phi}}
\sum_{r=0}^{N_2-1}
e^{-2\pi i r k_v/N_2}
f_{k_u+\varphi_u+rN_1,\varphi_v}(w),
\label{eq:app_magnetic_bloch_state}
\end{align}
where
\begin{equation}
f_{k_u+\varphi_u+rN_1,\varphi_v}(w)
=
\theta
\begin{bmatrix}
\frac{k_u+\varphi_u}{N_\phi}+\frac{r}{N_2}\\[2pt]
-\varphi_v
\end{bmatrix}
\left(
\frac{N_2}{\ell_1}w,
N_2^2\tau
\right).
\end{equation}
$\mathcal N_{\rm LLL}$ is the normalization of the magnetic Bloch states and it is independent of $k_u$, $k_v$ and $\boldsymbol{\varphi}$. Using properties of the theta functions, magnetic Bloch states can be also written in the following way:

\begin{equation}
\psi_{k_u,k_v,\boldsymbol\varphi}=\mathcal{N}_{\rm LLL} e^{-\pi \tau_2 v^2} e^{2\pi i\frac{(k_u+\varphi_u)(k_v+\varphi_v)}{N_{\phi}}}\theta\begin{bmatrix} \frac{k_u+\varphi_u}{N_1} \\ -\frac{k_v+\varphi_v}{N_2} \end{bmatrix}\left(\frac{w}{\ell_1}, \tau\right),
\label{eq:app:alternative_magnetic_bloch}
\end{equation}
with

\begin{equation}
\mathcal{N}_{\rm LLL} = \left(2\tau_2\right)^{1/4}.
\end{equation}

Equation~\eqref{eq:single_particle_new_translations_main} of the main text is recovered by
setting $\boldsymbol\varphi=\mathbf 0$.

\section{Berry curvature from the normalization in a holomorphic gauge}
\label{app:Berry_curvature_ideal}

In Sec.~\ref{subsec:chern_number_ideal} of the main text, we stated that the Berry curvature of the ideal band is reproduced by the corresponding modulated lowest Landau level. Here we give the details of that statement. The Berry curvature considered here is obtained by varying the external fluxes through the two noncontractible cycles of the torus. The only ingredient needed is that, in a holomorphic gauge on the flux torus, the Berry curvature is determined by the normalization of the holomorphic representative~\cite{klevtsov_2016}.

The construction can be carried out on a general torus containing $N_{\phi}=N_1N_2$ flux quanta. For simplicity, we present the argument on
the minimal torus containing a single flux quantum,
\begin{equation}
N_1=N_2=N_\phi=1.
\end{equation}
In this case, the vector space at each value of the boundary fluxes is one-dimensional, so the argument can be formulated directly in terms of a line bundle over the flux torus.

We introduce external fluxes
\begin{equation}
\boldsymbol\varphi=(\varphi_u,\varphi_v),
\qquad
\varphi_u,\varphi_v\in[0,1),
\end{equation}
which specify the boundary conditions along the two noncontractible cycles (see Appendix~\ref{app:magneticbloch}). They therefore parametrize the flux torus $\mathbb{T}_{\varphi}^{2}$. We combine them into the complex coordinate
\begin{equation}
\kappa(\boldsymbol\varphi)
=
-\varphi_v+\tau\varphi_u,
\end{equation}
where $\tau$ is the modular parameter of the magnetic unit cell, which here coincides with that of the torus since $N_1=N_2$, and which determines the complex structure (see Eq.~\eqref{eq:app_tau_unit_cell} in Appendix~\ref{app:magneticbloch}). The derivatives entering the Berry curvature act on the continuous flux variables, or equivalently on $\kappa$ and $\bar\kappa$.

We first recall a general local relation between Berry curvature and normalization in a holomorphic gauge. Let $\mathcal H$ be a fixed Hilbert space, and suppose that a family of one-dimensional state spaces $\mathcal L_\kappa\subset\mathcal H$, parametrized by the torus $\mathbb T_{\varphi}^{2}$, forms a Hermitian holomorphic line bundle. We consider a nonzero, unnormalized vector
$\ket{\Phi_\kappa}\in\mathcal L_\kappa$ spanning the state at $\kappa$.
Locally, it is chosen to depend holomorphically on $\kappa$,
\begin{equation}
\partial_{\bar\kappa}\ket{\Phi_{\kappa}}=0 .
\end{equation}
The normalized state is
\begin{equation}
\ket{\widetilde{\Phi}_{\kappa}}=Z(\kappa,\bar\kappa)^{-1/2}\ket{\Phi_{\kappa}},
\qquad
Z(\kappa,\bar\kappa)=\braket{\Phi_{\kappa}|\Phi_{\kappa}} .
\end{equation}
With the Berry-connection convention
\begin{equation}
\mathcal A=i\braket{\widetilde{\Phi}_{\kappa}|d \widetilde{\Phi}_{\kappa}},
\end{equation}
one finds
\begin{equation}
\mathcal A_{\kappa}=\frac{i}{2}\partial_{\kappa}\log Z,
\qquad
\mathcal A_{\bar\kappa}=-\frac{i}{2}\partial_{\bar\kappa}\log Z .
\end{equation}
Therefore the Berry curvature reads,
\begin{equation}
\Omega=d\mathcal A=-i\,\partial_{\kappa}\partial_{\bar\kappa}
\log Z\,
d\kappa\wedge d\bar\kappa .
\label{eq:berry_curvature_from_holomorphic_norm}
\end{equation}
Thus the Berry curvature is fixed by the Hermitian norm $Z(\kappa,\bar\kappa)$ of the holomorphic representative.

We now apply this to the modulated LLL wave function. We start by defining the periodic part of the unnormalized modulated LLL wave function

\begin{equation}
\phi_{\kappa}(\mathbf r)
=
e^{-\widetilde{\rho}(\mathbf r)}
\psi^{\rm LLL}_{\kappa}(\mathbf r),
\end{equation}
as
\begin{equation}
u_{\kappa}(\mathbf r)= e^{-2\pi i (\varphi_u u+\varphi_v v)}\phi_{\kappa}(\mathbf r),
\label{eq:app_periodic_part}
\end{equation}
with $\psi^{\rm LLL}_{\kappa}(\mathbf r)$ the LLL states in Eq.~\eqref{eq:app:alternative_magnetic_bloch} with $N_1=N_2=1$ and $\widetilde{\rho}(\mathbf r)$ the K\"ahler potential. Inserting Eq.~\eqref{eq:app:alternative_magnetic_bloch} in Eq.~\eqref{eq:app_periodic_part} and using properties of the theta function, we obtain
\begin{align}
u_{\kappa}(\mathbf r) &=e^{-\widetilde{\rho}(\mathbf{r})} e^{-2\pi i uv}e^{-\pi i \tau_1v^2}e^{i\pi \tau \varphi^2_u} \theta
\begin{bmatrix}
v\\
u
\end{bmatrix}
\left(
\kappa,
\tau
\right),\nonumber\\
&= e^{i\pi \tau \varphi^2_u} e^{-2\pi i \varphi_u\varphi_v} u^{\mathrm{hol}}_{\kappa}(\mathbf r)
\label{eq:app_periodic_part_2}
\end{align}
where $(u,v)$ are unit cell coordinates as defined in Eq.~\eqref{eq:app_coordinates_torus}, and
\begin{equation}
u^{\mathrm{hol}}_{\kappa}(\mathbf r)=e^{-\widetilde\rho(\mathbf{r})} e^{-2\pi i uv}e^{-\pi i \tau_1v^2}\theta
\begin{bmatrix}
v\\
u
\end{bmatrix}
\left(
\kappa,
\tau
\right)
\end{equation}
is holomorphic in $\kappa$. From Eq.~\eqref{eq:app_periodic_part_2}, $u_{\kappa}(\mathbf r)$ differs from $u^{\mathrm{hol}}_{\kappa}(\mathbf r)$ by the nonzero scalar factor
\begin{equation}
S_{\kappa}=
e^{i\pi \tau \varphi^2_u} e^{-2\pi i \varphi_u\varphi_v},
\end{equation}
Since $S_{\kappa}$ is nonzero and independent of the real-space coordinate $\mathbf r$, it multiplies the entire wave function by the same
scalar. Consequently, $u_{\kappa}$ and
$u^{\mathrm{hol}}_{\kappa}$ describe the same normalized physical state up to the phase $S_{\kappa}/|S_{\kappa}|$. They therefore yield the same Berry curvature. In particular, the Berry curvature may be computed using the holomorphic representatives and their norms. From Eq.~\eqref{eq:berry_curvature_from_holomorphic_norm}, it is completely determined by the Hermitian norm
\begin{equation}
Z(\kappa,\bar \kappa)=
\braket{u^{\mathrm{hol}}_{\kappa}|u^{\mathrm{hol}}_{\kappa}}=e^{2\pi \tau_2\varphi^2_u}
\braket{u_{\kappa}|u_{\kappa}}
\end{equation}

We now compare this modulated LLL representative with the corresponding ideal-band representative. The holomorphic representative of the ideal-band state is obtained by multiplying the scalar modulated LLL representative by the orbital spinor,
\begin{equation}
\phi^{\mathrm{hol}}_{\kappa}(\mathbf r)=u^{\mathrm{hol}}_{\kappa}(\mathbf r)
\ket{\chi(\mathbf r)} .
\end{equation}
Here $\ket{\chi(\mathbf r)}$ is allowed to depend on position, but it is independent of the fluxes $\varphi_u,\varphi_v$, or equivalently of $\kappa$, and is pointwise normalized:
\begin{equation}
\braket{\chi(\mathbf r)|\chi(\mathbf r)}=1 .
\end{equation}
The Hermitian norm of the ideal-band holomorphic representative is therefore
\begin{equation}
Z^{\mathrm{ideal}}(\kappa,\bar\kappa)=\braket{\phi^{\mathrm{hol}}_{\kappa}|\phi^{\mathrm{hol}}_{\kappa}}.
\end{equation}
Writing this overlap explicitly gives
\begin{equation}
Z^{\mathrm{ideal}}(\kappa,\bar\kappa)=\int d^2r\,
\left|u^{\mathrm{hol}}_{\kappa}(\mathbf r)\right|^2
\braket{\chi(\mathbf r)|\chi(\mathbf r)} .
\end{equation}
Using the pointwise normalization of the spinor, this reduces to
\begin{equation}
Z^{\mathrm{ideal}}(\kappa,\bar\kappa)=\int d^2r\,
\left|u^{\mathrm{hol}}_{\kappa}(\mathbf r)\right|^2=Z^{\mathrm{mLLL}}(\kappa,\bar\kappa).
\end{equation}
Thus the ideal-band and modulated LLL holomorphic representatives have the same Hermitian norm as functions of the fluxes.

Since the Berry curvature in a holomorphic gauge is determined by this Hermitian norm, we obtain
\begin{equation}
\Omega^{\mathrm{ideal}}=-i\,\partial_{\kappa}\partial_{\bar\kappa}
\log Z^{\mathrm{ideal}}\,
d\kappa\wedge d\bar\kappa=-i\,\partial_{\kappa}\partial_{\bar\kappa}
\log Z^{\mathrm{mLLL}}\,
d\kappa\wedge d\bar\kappa=\Omega^{\mathrm{mLLL}}.
\end{equation}
Equivalently, the Berry curvature of the ideal band is reproduced by the corresponding modulated LLL. The orbital spinor does not modify the curvature because it is normalized pointwise and carries no dependence on the external fluxes.

\section{Hybrid Wannier function ideal band}
\label{app:Hybrid_wannier_function_ideal_band}

In this appendix, following the hybrid Wannier constructions of Refs.~\cite{Qi_2011,Wu_2012} and using the ideal-band--modulated LLL correspondence of Ref.~\cite{Crepel_2023}, we construct the hybrid Wannier basis used in Sec.~\ref{sec:hybrid_wannier_function} of the main text.

\subsection{Construction of the hybrid Wannier basis}

The natural basis for ideal bands is the set of magnetic Bloch wave functions---eigenstates of commuting magnetic translation operators whose periodicities match a spatially modulated magnetic field. These wave functions introduced in Eq.~\eqref{eq:single_particle_ideal} of the main text are:

\begin{align}
\widetilde{\psi}_{k_u,k_v}(w) = \left(2\tau_2\right)^{1/4}\frac{e^{-\widetilde{\rho}(u,v)}}{\sqrt{I(k_u,k_v)}}e^{-\pi \tau_2 v^2} \sum_{r=0}^{N_2 - 1} e^{-2\pi i r \frac{k_v}{N_2}} f_{k_u+rN_1}(w),
\label{eq:single_particle_new_translations}
\end{align}
with 
\begin{equation}
\psi_{k_u,k_v}(u,v) = \left(2\tau_2\right)^{1/4} e^{-\pi \tau_2 v^2} \sum_{r=0}^{N_2 - 1} e^{-2\pi i r \frac{k_v}{N_2}} f_{k_u+rN_1}(\ell_1(u+\tau v)),
\end{equation}
and
\begin{align}
f_{k_u+rN_1}(w)&=\theta\begin{bmatrix} \frac{k_u}{N_\phi} + \frac{r}{N_2} \\ 0 \end{bmatrix}\left(\frac{N_2}{\ell_1} w, N_2^2 \tau\right),
\label{app:eq:f_s_i_MPS}
\end{align}
and $w=\ell_1(u+\tau v)$. Here $k_u=0,\cdots, N_1-1$ and $k_v=0,\cdots N_2-1$, where $N_1$ and $N_2$ are the number of unit cells in the $1$ and $\tau$ direction of the torus and $N_{\phi}=N_1N_2$. The normalization factor $I(k_u,k_v)$ is defined as:
\begin{equation}
I(k_u,k_v) = \frac{1}{2\pi \ell^2_{B}}\int_{\mathrm{uc}}\,d^2w\; \left|e^{-\widetilde \rho(u,v)} \psi_{k_u,k_v}(u,v)\right|^2,
\end{equation}
where the integral is over one magnetic unit cell and
$d^2w=2\pi\ell_B^2\,du\,dv$. 

The hybrid Wannier states are defined as the eigenstates of the projected position operator along the localization direction. In our case, we choose the $v$-direction. On the torus, the projected position operator is:

\begin{align}
&\hat{\mathcal{V}} = P_{\text{ideal}}e^{2\pi i v/N_2}P_{\text{ideal}},
\end{align}
with 

\begin{equation}
P_{\text{ideal}} = \sum_{k_u=0}^{N_{1}-1}\sum_{k_v=0}^{N_{2}-1}\ket{\widetilde{\psi}_{k_u,k_v}}\bra{\widetilde{\psi}_{k_u,k_v}}
\end{equation}
where $P_{\mathrm{ideal}}$ is the projector onto the ideal band, written in terms of the normalized magnetic Bloch states $\ket{\widetilde{\psi}_{k_u,k_v}}$. As noted in Ref.~\cite{Wu_2012}, the projected position operator $\hat{\mathcal{V}}$ is not unitary, thus its eigenvectors at fixed $k_u$ are not orthogonal. To obtain an orthonormal set of hybrid Wannier functions, we work with the unitary part $\hat{V}$ of the polar decomposition of $\hat{\mathcal{V}}$. In practice, this simply replaces each hopping amplitude in $\hat{\mathcal{V}}$ by its phase without altering the shift structure. 
Its eigenstates are then an orthonormal basis.

We now compute the matrix elements of $\hat{\mathcal{V}}$. Multiplication by $e^{2\pi i v/N_2}$ translates into a simple shift of momenta :
\begin{equation}
(k_u,k_v) \to (k_u,k_v+1)
\end{equation}
and the projected position  $\hat{\mathcal{V}}$ is of the form
\begin{equation}
\hat{\mathcal{V}}=  \sum_{k_u=0}^{N_{1}-1}\sum_{k_v=0}^{N_{2}-1} \hat{\mathcal{V}}(k_u,k_v) \ket{\widetilde{\psi}_{k_u,k_v}}\bra{\widetilde{\psi}_{k_u,k_v-1}},
\end{equation}
where $\hat{\mathcal{V}}(k_u,k_v)$ is the matrix element
\begin{align}
\hat{\mathcal{V}}(k_u,k_v) = \bra{\widetilde{\psi}_{k_u,k_v}} e^{2\pi i v/N_2} \ket{\widetilde{\psi}_{k_u,k_v-1}}
\end{align}
In order to compute these matrix elements, we first expand the factor $\left|e^{-\widetilde\rho(u,v)}\right|^2$ in Fourier harmonics, since this is the periodic weight that appears in the matrix elements. Because $\widetilde{\rho}(u,v)$ is periodic under translations by one magnetic unit cell, $u\to u+1$ and $v\to v+1$, the same is true of $|e^{-\widetilde{\rho}(u,v)}|^2$. We therefore write:
\begin{equation}
|e^{-\widetilde{\rho}(u,v)}|^2 = \sum_{G_u,G_v=-\infty}^{+\infty} w_{G_u,G_v} e^{2\pi i G_u u}e^{2\pi i G_v v}.
\label{eq:fourier_transform_varying_B}
\end{equation}
Here, $w_{G_u,G_v}$ denote the Fourier coefficients of the exponential weight $|e^{-\widetilde{\rho}}|^2$, rather than the K\"ahler potential itself.
We then have that:
\begin{equation}
\mathcal{\hat V}(k_u,k_v) = 
\frac{1}{\sqrt{I(k_u,k_v)I(k_u,k_v-1)}}
\sum_{G_u,G_v}w_{G_u,G_v}
\, 
\bra{\psi_{k_u,k_v}}
e^{2\pi iG_uu}
e^{2\pi i\left(\frac{1}{N_2}+ G_v\right)v}
\ket{\psi_{k_u,k_v-1}} .
\end{equation}
The remaining matrix element is evaluated using the theta-function expansion and performing the Gaussian integral over $v$. One obtains
\begin{equation}
\mathcal{\hat V}(k_u,k_v) =
\frac{e^{-2\pi i k_u/N_\phi}\tilde{I}(k_u,k_v-1) }
{\sqrt{I(k_u,k_v)I(k_u,k_v-1)}},
\end{equation}
with 
\begin{equation}
\tilde{I}(k_u,k_v-1)=\sum_{G_u,G_v\in\mathbb Z}
w_{G_u,G_v}
e^{2\pi i\frac{G_u(k_v-1)}{N_2}}
e^{i\pi\tau G_u^2}
e^{-2\pi i\frac{G_vk_u}{N_1}}
e^{-\frac{\pi}{2\tau_2}\left(-\frac{1}{N_2}-G_v+\tau G_u\right)^2}.
\end{equation}
Taking the phase of the above expression defines the unitary operator $\hat{V}$:
\begin{equation}
\hat{V} =  \sum_{k_u=0}^{N_{1}-1}\sum_{k_v=0}^{N_{2}-1}\Lambda(k_u,k_v)\ket{\widetilde{\psi}_{k_u,k_v}}\bra{\widetilde{\psi}_{k_u,k_v-1}},
\end{equation}
where
\begin{equation}
\Lambda(k_u,k_v) = \frac{e^{-2\pi i \frac{k_u}{N_{\phi}}}\tilde{I}(k_u,k_v-1)}{|\tilde{I}(k_u,k_v-1)|}
\end{equation}
Since $\hat V$ acts at fixed $k_u$ as a phase-weighted cyclic shift, its eigenvectors follow from the standard Fourier-type ansatz $\ket{\phi_{k_u}}=\sum_{k_v=0}^{N_2-1}a(k_v)\ket{\widetilde{\psi}_{k_u,k_v}}$, whose coefficients satisfy $a(k_v)=\chi_{k_u}^{-1}\Lambda(k_u,k_v)\,a(k_v-1)$. Imposing periodicity, $a(N_2)=a(0)$, quantizes the eigenvalues:
\begin{equation}
(\chi_{k_u})^{N_2} = \prod_{j=1}^{N_2}\Lambda(k_u,j)\equiv W(k_u).
\end{equation}
The $N_2$ distinct roots of $W(k_u)$ are labeled by $X_2=0,\cdots, N_2-1$.

To make the connection with the hybrid Wannier center explicit, we parametrize the principal root as $W(k_u)^{1/N_2}=e^{2\pi i\,x_2(k_u)/N_2}$, where $x_2(k_u)$ is the Wannier center in units of $\mathbf a_2$ (modulo a lattice vector) associated with the Wilson-loop eigenvalue; the lowercase, continuous $x_2(k_u)$ is not to be confused with the integer branch index $X_2$. The eigenvalues then read
\begin{equation}
\chi_{k_u,X_2} = e^{-2\pi i \frac{X_2}{N_2}}(W(k_u))^{1/N_2} = e^{\frac{2\pi i}{N_2}\left(x_2(k_u)-X_2\right)},
\end{equation}
making their interpretation as eigenvalues of the projected position operator $e^{2\pi i v/N_2}$ transparent, with $X_2$ accounting for the different branches of the logarithm.

Thus, the hybrid Wannier functions are:

\begin{align}
\ket{\phi_{k_u,X_2}} &=a(0)\sum_{k_v=0}^{N_2-1}\left(\prod_{j=1}^{k_v}\Lambda(k_u,j)\right) e^{\frac{2\pi i}{N_2}\left(X_2-x_2(k_u)\right)k_v}\ket{\widetilde{\psi}_{k_u,k_v}}.
\end{align}
Requiring normalization fixes $|a(0)|=1/\sqrt{N_2}$ 
we choose the overall phase such that $a(0)=1/\sqrt{N_2}$, leading to the final expression: 
\begin{equation}
\ket{\phi_{k_u,X_2}} = \frac{1}{\sqrt{N_2}}\sum_{k_v=0}^{N_2-1}\left(\prod_{j=1}^{k_v}\Lambda(k_u,j)\right)e^{\frac{2\pi i}{N_2} \left(X_2-x_2(k_u)\right)k_v}\ket{\widetilde{\psi}_{k_u,k_v}}.
\label{eq:hybrid_ideal_band}
\end{equation}
Comparing with Eq.~\eqref{eq:hybrid_wannier_def}, we thus identify
\begin{equation}
A(k_u,k_v) = e^{-\frac{2\pi i}{N_2}x_2(k_u)k_v} \prod_{j=1}^{k_v}\Lambda(k_u,j).
\end{equation}

\subsection{Transformation LLL to hybrid Wannier functions}

We now construct the transformation between the lowest Landau level (LLL) single-particle wave functions, $f_{k_u+rN_1}(w)$, given in Eq.~\eqref{app:eq:f_s_i_MPS}, and the hybrid Wannier states of the ideal band from Eq.~\eqref{eq:hybrid_ideal_band}. 

Substituting Eq.~\eqref{eq:single_particle_new_translations} into Eq.~\eqref{eq:hybrid_ideal_band}, we obtain:

\begin{equation}
\phi_{k_u,X_2}(w) = \left(2\tau_2\right)^{1/4}e^{-\widetilde{\rho}(u,v)}e^{-\pi \tau_2 v^2}\frac{1}{\sqrt{N_2}}\sum_{k_v=0}^{N_2-1}\sum_{r=0}^{N_2-1}\frac{\left(\prod_{j=1}^{k_v}\Lambda(k_u,j)\right)}{W(k_u)^{k_v/N_2}}\frac{1}{\sqrt{I(k_u,k_v)}}e^{-2\pi i \frac{k_v}{N_2}(r-X_2)}f_{k_u+rN_1}(w).
\label{eq:hybrid_wannier_LLL_WF}
\end{equation}
This identifies the transformation matrix $C_{X_2,r}(k_u)$ relating LLL and hybrid Wannier wave functions:
\begin{equation}
C_{X_2,r}(k_u) = \frac{1}{N_2}\sum_{k_v=0}^{N_2-1} \widetilde{\Lambda}(k_u,k_v) e^{-2\pi i \frac{k_v}{N_2}(r-X_2)}, \qquad \widetilde{\Lambda}(k_u,k_v) =  \frac{1}{\sqrt{I(k_u,k_v)}}\prod_{j=1}^{k_v} \frac{\Lambda(k_u,j)}{W(k_u)^{1/N_2}}.
\label{eq:transformation_matrix_C}
\end{equation}
Since the coefficients depend only on the difference $X_2-r$, the matrix $C(k_u)$ is circulant. It therefore satisfies
\begin{equation}
C_{X_2-1,r}(k_u)=C_{X_2,r+1}(k_u),
\end{equation}
and is diagonalized by the discrete Fourier transform, as is manifest in \eqref{eq:transformation_matrix_C}. The inverse matrix is easily obtained by inverting the eigenvalues $\widetilde{\Lambda}(k_u,k_v)$:  
 \begin{equation}
\widetilde C_{r,X_2}(k_u)\equiv [C(k_u)^{-1}]_{r,X_2}  = \frac{1}{N_2}\sum_{k_v=0}^{N_2-1} \frac{1}{\widetilde{\Lambda}(k_u,k_v)} e^{2\pi i \frac{k_v}{N_2}(r-X_2)}.
\end{equation}
that is to say 
    \begin{equation}
\widetilde C_{r,X_2}(k_u) = \frac{1}{N_2}
\sum_{k_v=0}^{N_2-1}
\left(
\frac{\prod_{j=1}^{k_v}\Lambda(k_u,j)}
{W(k_u)^{k_v/N_2}}
\right)^*
\sqrt{I(k_u,k_v)}
e^{2\pi i\frac{k_v}{N_2}(r-X_2)} .
\end{equation}
Because the inverse of a circulant matrix is also circulant, we have
\begin{equation}
\widetilde C_{r+1,X_2}(k_u)=\widetilde C_{r,X_2-1}(k_u).
\label{eq:property_C_tilde}
\end{equation}

The same identity can also be understood directly from magnetic translation symmetry. Define the dressed LLL orbitals
\begin{equation}
g_{k_u,r}(w)=(2\tau_2)^{1/4}\sqrt{N_2}e^{-\pi \tau_2 v^2}
e^{-\widetilde\rho(u,v)}
f_{k_u+rN_1}(w).
\label{eq:app_dressed_LLL_orbitals}
\end{equation}
In terms of these orbitals, the inverse transformation reads
\begin{equation}
g_{k_u,r}(w)=\sum_{X_2=0}^{N_2-1}
\widetilde C_{r,X_2}(k_u)
\phi_{k_u,X_2}(w).
\end{equation}
The magnetic translation $t_2$ acts on the two bases as
\begin{equation}
t_2 g_{k_u,r}=g_{k_u,r+1},
\qquad
t_2\phi_{k_u,X_2}=\phi_{k_u,X_2+1},
\end{equation}
with all indices understood modulo $N_2$. Applying $t_2$ to the inverse transformation gives
\begin{equation}
g_{k_u,r+1}(w)=\sum_{X_2=0}^{N_2-1}
\widetilde C_{r,X_2}(k_u)
\phi_{k_u,X_2+1}(w).
\end{equation}
Relabeling $X_2+1\mapsto X_2$, we obtain
\begin{equation}
g_{k_u,r+1}(w)=\sum_{X_2=0}^{N_2-1}
\widetilde C_{r,X_2-1}(k_u)
\phi_{k_u,X_2}(w).
\end{equation}
Comparing with the inverse transformation for $g_{k_u,r+1}$,
\begin{equation}
g_{k_u,r+1}(w)=\sum_{X_2=0}^{N_2-1}
\widetilde C_{r+1,X_2}(k_u)
\phi_{k_u,X_2}(w),
\end{equation}
reproduces Eq.~\eqref{eq:property_C_tilde}. Thus Eq.~\eqref{eq:property_C_tilde} is the coefficient-level expression of the magnetic-translation symmetry. At fixed $k_u$, the translation $t_2$ shifts both the LLL index $r$ and the Wannier-center label $X_2$ by one unit. This is the symmetry used in the main text to write the MPS in a translation-invariant form.

Using this inverse transformation, the hybrid Wannier expression can be inverted:

\begin{equation}
f_{k_u+rN_1}(w) = \frac{1}{(2\tau_2)^{1/4}\sqrt{N_2}} e^{\pi \tau_2 v^2}e^{\widetilde{\rho}(u,v)} \sum_{X_2=0}^{N_2-1} \widetilde{C}_{r,X_2}(k_u)\phi_{k_u,X_2}(w).
\label{eq:hybrid_wannier_inverse}
\end{equation}
Relabeling $s = k_u + rN_1$ and $h = k_u + X_2 N_1$, this becomes:

\begin{equation}
f_{s}(w) = \frac{1}{(2\tau_2)^{1/4}\sqrt{N_2}}\sum_{\substack{
    h = 0 \\[3pt]
    h \, \mathrm{mod}{N_{1}} = s \, \mathrm{mod}{N_{1}}
  }}^{N_{\phi}-1} \widetilde{C}_{s,h} e^{\pi \tau_2 v^2}e^{\widetilde{\rho}(u,v)}\phi_{h}(w) \equiv \frac{1}{(2\tau_2)^{1/4}\sqrt{N_2}}\sum_{h=0}^{N_{\phi}-1}{}' \widetilde{C}_{s,h} \widetilde{\phi}_{h}(w),
  \label{eq:f_s_phi_h}
\end{equation}
where
\begin{align}
&\widetilde{\phi}_{h}(w) = e^{\pi \tau_2 v^2}e^{\widetilde{\rho}(u,v)}\phi_{h}(w),\nonumber\\
\\
\text{and}&\sum_{\substack{
    h = 0 \\[3pt]
    h \, \mathrm{mod}{N_{1}} = s \, \mathrm{mod}{N_{1}}
  }}^{N_{\phi}-1}  \equiv  \sum_{h=0}^{N_{\phi}-1}\hspace{-0.5cm}{\phantom{\sum}}'.
\end{align}
The transformation matrix $\widetilde{C}_{s,h}$ becomes:
\begin{equation}
\widetilde{C}_{s,h} = \frac{1}{N_2}\sum_{k_v=0}^{N_2-1} \left(\frac{\left(\prod_{j=1}^{k_v}\Lambda(h\mod{N_{1}},j)\right)}{W(h \mod{N_{1}})^{k_v/N_2}}\right)^{*}\sqrt{I(h\mod{N_{1}},k_v)} e^{2\pi i \frac{k_v}{N_2}\left(-\left[\frac{h}{N_1}\right]+\left[\frac{s}{N_1}\right]\right)},
\end{equation}
we have suppressed explicit $k_u$ dependence in $\widetilde{C}_{s,h}$ for brevity.
Here $\left[\frac{h}{N_1}\right]$ and $\left[\frac{s}{N_1}\right]$ denote the integer part of
$\frac{h}{N_1}$ and $\frac{s}{N_1}$, respectively. Thus, for
$h=k_u+X_2N_1$ and $s=k_u+rN_1$, one has
\begin{equation}
\left[\frac{h}{N_1}\right]=X_2,
\qquad
\left[\frac{s}{N_1}\right]=r.
\end{equation}

Finally, from Eq.~\eqref{eq:property_C_tilde}, the matrix $\widetilde{C}_{s,h}$ satisfies the following identity:

    \begin{equation}
     \widetilde{C}_{s+N_1,h} = \widetilde{C}_{s,h-N_1}.
\label{eq:property_C_tilde_MPS}
    \end{equation}

This shift property is critical in constructing a translation-invariant MPS on the torus.

\section{Recovering the usual form of the MPS and MPS for model states}
\label{app:MPS_general}

In this appendix, we derive from the general second-quantized model state
introduced in Eq.~\eqref{eq:MPS_general} both the first-quantized
correlator in Eq.~\eqref{eq:first_quantized_correlator} and the
occupation-basis MPS representation in
Eq.~\eqref{eq:MPS_representation_generic}. The starting point is
\begin{equation}
\ket{\Psi} = \mathrm{Tr}_{\mathrm{aux}} \!\left[ P \, \exp \!\left( \int {\rm{d}} 
\mathbf{r}\, \zeta(\mathbf{r}) \, \mathcal{V}(\mathbf{r}) \otimes c^\dagger (\mathbf{r}) \right) \right] \ket{0}.
\label{eq:general_MPS_appendix}
\end{equation}
Here $\zeta(\mathbf{r})$ is the scalar single-particle amplitude factor, $\mathcal{V}(\mathbf{r})$ is an auxiliary-space operator, $c^\dagger(\mathbf{r})$ is the unprojected canonical field operator creating a physical particle at position $\mathbf{r}$, $P$ enforces the physical constraints (such as $U(1)$ charge neutrality or, on the torus, the selection of the topological sector, cf.\ Eq.~\eqref{eq:P}),
and $\mathrm{Tr}_{\mathrm{aux}}$ denotes the trace over the auxiliary Hilbert space as defined in Eq.~\eqref{eq:trace}.

We assume that the operators appearing in the exponential commute for both bosons and fermions:
\begin{equation}
[\mathcal{V}(\mathbf{r}) \otimes c^\dagger (\mathbf{r}),\mathcal{V}(\mathbf{r}') \otimes c^\dagger (\mathbf{r}')] = 0,
\end{equation}
and we can expand the exponential as

\begin{align}
\ket{\Psi} &= \mathrm{Tr}_{\mathrm{aux}} \!\left[ P \, \exp \!\left( \int {\rm{d}} 
\mathbf{r}\, \zeta(\mathbf{r}) \, \mathcal{V}(\mathbf{r}) \otimes c^\dagger (\mathbf{r}) \right) \right] \ket{0}\nonumber\\
&= \mathrm{Tr}_{\mathrm{aux}} \!\left[ P \, \sum_{n=0}^{\infty} \,\frac{1}{n!} \, \int d\mathbf{r}_1 \, \cdots\, \int d\mathbf{r}_n\, \zeta(\mathbf{r}_1)\,\cdots \, \zeta(\mathbf{r}_n)\, (\mathcal{V}(\mathbf{r}_1)\,\cdots\, \mathcal{V}(\mathbf{r}_n))\otimes(c^{\dagger}(\mathbf{r}_1)\,\cdots\, c^{\dagger}(\mathbf{r}_n)) \right]\ket{0}\nonumber\\
&= \sum_{n=0}^{\infty}\, \frac{1}{n!}\, \int d\mathbf{r}_1\, \cdots\, \int d\mathbf{r}_n\, \zeta(\mathbf{r}_1)\,\cdots \, \zeta(\mathbf{r}_n)\,\mathrm{Tr}_{\mathrm{aux}} \!\left[P \, \mathcal{V}(\mathbf{r}_1)\, \cdots \, \mathcal{V}(\mathbf{r}_n)\right] c^{\dagger}(\mathbf{r}_1)\, \cdots\, c^{\dagger}(\mathbf{r}_n) \, \ket{0}.
\end{align}
The $N$-particle wave function is obtained by projecting
$\ket{\Psi}$ onto the position basis $\Psi(\mathbf{r}_1,\ldots,\mathbf{r}_{N})
\equiv
\bra{0}
c(\mathbf{r}_{N})\cdots c(\mathbf{r}_1)
\ket{\Psi}$. Inserting Eq.~\eqref{eq:general_MPS_appendix}, only the term with $n=N$ contributes. Using the canonical bosonic or fermionic
(anti)commutation relations, together with the matching statistics of
the auxiliary operators $\mathcal V(\mathbf{r})$, the $N!$ permutation terms
cancel the factor $1/N!$. We therefore obtain
\begin{equation}
\Psi(\mathbf{r}_1,\ldots, \mathbf{r}_{N}) = \mathrm{Tr}_{\mathrm{aux}}\!\left[P \, \mathcal{V}(\mathbf{r}_{1})\cdots \mathcal{V}(\mathbf{r}_{N})\right]\prod_{i}\zeta(\mathbf{r}_i).
\end{equation}
In other words, the model state is proportional to the $N$-point correlator of the auxiliary operators $\mathcal{V}(\mathbf{r})$. This establishes
the first-quantized correlator in Eq.~\eqref{eq:first_quantized_correlator}.

We now return to the second-quantized state in
Eq.~\eqref{eq:general_MPS_appendix} and derive its occupation-basis MPS representation. Substituting the complete expansion
\begin{equation}
c^\dagger(\mathbf r)
= \zeta^*(\mathbf r)\Big(
\sum_{\alpha\in\mathcal I}
\phi_\alpha^*(\mathbf r)c_\alpha^\dagger
+
\sum_{\lambda\in\mathcal I_\perp}
\chi_\lambda^*(\mathbf r)d_\lambda^\dagger \Big)
\end{equation}
into Eq.~\eqref{eq:general_MPS_appendix} and using
Eq.~\eqref{eq:weight_measure}, we obtain
\begin{align}
\ket{\Psi}
={}&
\mathrm{Tr}_{\mathrm{aux}}\!\left[
P\exp\!\left(
\int_{\mathcal M}d\mathbf r\,
\mu(\mathbf r)\mathcal V(\mathbf r)
\otimes
\left[
\sum_{\alpha\in\mathcal I}
\phi_\alpha^*(\mathbf r)c_\alpha^\dagger
+
\sum_{\lambda\in\mathcal I_\perp}
\chi_\lambda^*(\mathbf r)d_\lambda^\dagger
\right]
\right)
\right]\ket{0}
\nonumber\\
={}&
\mathrm{Tr}_{\mathrm{aux}}\!\left[
P\exp\!\left(
\sum_{\alpha\in\mathcal I}
\mathcal W_\alpha\otimes c_\alpha^\dagger
+
\sum_{\lambda\in\mathcal I_\perp}
\mathcal X_\lambda\otimes d_\lambda^\dagger
\right)
\right]\ket{0}
\nonumber\\
={}&
\mathrm{Tr}_{\mathrm{aux}}\!\left[
P\exp\!\left(
\sum_{\alpha\in\mathcal I}
\mathcal W_\alpha\otimes c_\alpha^\dagger
\right)
\right]\ket{0},
\label{eq:graded_factorization_appendix}
\end{align}
where
\begin{align}
\label{eq:app:Valpha}
\mathcal W_\alpha
&=
\int_{\mathcal M}d\mathbf r\,
\mu(\mathbf r)\phi_\alpha^*(\mathbf r)\mathcal V(\mathbf r),
\\
\mathcal X_\lambda
&=
\int_{\mathcal M}d\mathbf r\,
\mu(\mathbf r)\chi_\lambda^*(\mathbf r)\mathcal V(\mathbf r)
=0. \nonumber
\end{align}
The vanishing of $\mathcal X_\lambda$ in Eq.~\eqref{eq:app:Valpha}
follows from Eq.~\eqref{eq:band_compatibility}, showing explicitly why the operators $d_\lambda^\dagger$ do not appear in the resulting state.

The integrated auxiliary operators inherit the graded exchange relation,
\begin{equation}
\mathcal W_\alpha\mathcal W_\beta
=
\eta\,\mathcal W_\beta\mathcal W_\alpha,
\label{eq:Valpha_graded_relation_appendix}
\end{equation}
with $\eta=+1$ for bosons and $\eta=-1$ for fermions.
The orbital creation operators satisfy the same relation. With orthonormality defined with respect to the measure $\mu(\mathbf r)d\mathbf r$, the inverse mode expansion is
\begin{equation}
c_\alpha^\dagger
=
\int_{\mathcal M}d\mathbf r\,\zeta(\mathbf r)
\phi_\alpha(\mathbf r)c^\dagger(\mathbf r).
\end{equation}
Since $c^{\dagger}_{\alpha}$ is a linear combination of the mutually (anti)commuting $c^{\dagger}(\mathbf{r})$, it obeys the same graded relation $c^{\dagger}_{\alpha}c^{\dagger}_{\beta} = \eta c^{\dagger}_{\beta}c^{\dagger}_{\alpha}$. Exchanging two combined operators therefore produces two factors of
$\eta$, and since $\eta^2=1$,
\begin{equation}
\left[
\mathcal W_\alpha\otimes c_\alpha^\dagger,
\mathcal W_\beta\otimes c_\beta^\dagger
\right]
=0.
\label{eq:app:graded-commutations}
\end{equation}
The exponential in Eq.~\eqref{eq:graded_factorization_appendix} therefore factorizes, and the state can be written as
\begin{equation}
\ket{\Psi} = \mathrm{Tr}_{\mathrm{aux}} \!\left[ P \, \prod_{\alpha}\exp \!\left( \mathcal{W}_{\alpha} \otimes c^\dagger_{\alpha} \right) \right] \ket{0}.
\end{equation}
Projecting onto the normalized occupation basis
\begin{equation}
\ket{\{m_{\alpha}\}}=\prod_{\alpha}\frac{(c_\alpha^\dagger)^{m_\alpha}}{\sqrt{m_{\alpha}!}}\ket{0},
\end{equation}
using the orbital ordering specified in
Eq.~\eqref{eq:occupation_basis}, we obtain
\begin{equation}
\bra{\{m_{\alpha}\}}\Psi\rangle = \mathrm{Tr}_{\mathrm{aux}} \!\left[ P \, \prod_{\alpha}\bra{0} \frac{c^{m_{\alpha}}_{\alpha}}{\sqrt{m_{\alpha}!}} \exp\!\left( \mathcal{W}_{\alpha} \otimes c^\dagger_{\alpha} \right) \ket{0}\right].
\end{equation}
We define the tensors
\begin{equation}
A_\alpha^{(m_\alpha)}
=
\bra{0}
\frac{c_\alpha^{m_\alpha}}{\sqrt{m_\alpha!}}
\exp\!\left(
\mathcal W_\alpha\otimes c_\alpha^\dagger
\right)
\ket{0},
\label{eq:local_tensor_operators_interm}
\end{equation}
such that
\begin{equation}
\bra{\{m_{\alpha}\}}\Psi\rangle = \mathrm{Tr}_{\mathrm{aux}} \!\left[ P \, \prod_{\alpha} A^{(m_{\alpha})}_{\alpha} \right].
\end{equation}
Expanding the exponential gives the compact expression
\begin{equation}
A^{(m_{\alpha})}_{\alpha} = \frac{\mathcal{W}^{m_{\alpha}}_{\alpha}}{\sqrt{m_{\alpha}!}},
\end{equation}
where $m_\alpha\in\mathbb N$ for bosons and
$m_\alpha\in\{0,1\}$ for spinless fermions. Together with the preceding
equation, this reproduces the generic occupation-basis MPS representation stated in Eq.~\eqref{eq:MPS_representation_generic}.

\section{CFT conventions: free massless chiral boson}
\label{app:cft}

While our main focus will be the torus geometry, it is useful to begin with the conformal field theory construction of the Laughlin state in the simpler setting of the plane. In fact, the same CFT description applies on the sphere, cylinder, torus, and more generally on any surface. The Laughlin wave function at filling factor $\nu = 1/q$ can be expressed as a correlator in a $U(1)$ chiral boson theory~\cite{Moore_1991, Francesco_2012,Benoit_2019} with central charge $c = 1$. The bosonic field $\varphi(z)$ has the two-point function
\[
\langle \varphi(z_1)\varphi(z_2)\rangle = -\ln(z_1-z_2),
\]
and admits the mode expansion
\begin{equation}
\varphi(z) = \varphi_0 - i a_0 \ln z + i \sum_{n \neq 0} \frac{a_n}{n} z^{-n}.
\end{equation}
The modes obey the $U(1)$ Kac--Moody algebra $[a_n, a_m] = n\,\delta_{n+m,0}$. The zero mode $a_0$ measures the $U(1)$ charge, and its conjugate $\varphi_0$ satisfies $[a_0, \varphi_0] = -i$.

We work with a compact chiral boson $\varphi \sim \varphi + 2\pi R$, where $R = \nu^{-1/2}=\sqrt{q}$ is the compactification radius ensuring charge quantization. In these units, the zero mode $R a_0$ measures charge in integer multiples of the quasiparticle charge.
The corresponding vertex operators
\begin{equation}
\mathcal{V}_{Q}(z)=:\exp\!\left(i\frac{Q}{R}\varphi(z)\right):, 
\end{equation}
carry $U(1)$ charge $Q \in \mathbb{Z}$, in the sense that 
\begin{equation}
\left[ a_0 , \mathcal{V}_{Q}(z) \right] = \frac{Q}{R} \, \mathcal{V}_{Q}(z)
\end{equation}
Each vertex operator creates a primary state $\ket{Q}=\mathcal{V}_{Q}(0)\ket{0}$, and the CFT Hilbert space is generated by acting with the bosonic creation operators $a_{-n}$ ($n > 0$) on the primary states. A convenient orthonormal basis is
\begin{equation}
\ket{Q,\eta} = \frac{1}{\sqrt{\epsilon_{\eta}}}\prod_{i} a_{-\eta_{i}}\ket{Q} = \frac{1}{\sqrt{\epsilon_{\eta}}}\prod_{i \geq 1} (a_{-i})^{n_i}\ket{Q}, \qquad \epsilon_\eta = \prod_i i^{n_i} n_i! 
\label{eq:cft_Q_eta_basis}
\end{equation}
where $\eta$ is a partition with $n_i$ parts of size $i$.  
These states have a well-defined $U(1)$ charge and conformal dimension:
 \begin{equation}
a_0 \ket{Q,\eta} = \frac{Q}{R} \ket{Q,\eta}, \qquad L_0 \ket{Q,\eta} = \left(\tfrac{Q^2}{2 R^2}+|\eta|\right)\ket{Q,\eta}, \qquad |\eta| = \sum_{i} \eta_i \,. 
\label{eq:cft_Q_eta_quantum_numbers}
\end{equation}
Here the Virasoro zero mode $L_0$ is 
\begin{equation}
L_0=\tfrac{1}{2}a_0^2 + \sum_{n>0} a_{-n}a_n,
\label{eq:app:L_0}
\end{equation}
Matrix elements of the vertex operators in the basis $\ket{Q,\eta}$ are given explicitly in Ref.~\cite{Mong_2012,Bernevig_2013,Bernevig_2013_2,Crepel_2018}.

The electron operator corresponds to a vertex operator with the charge $Q = q$, i.e. the electron charge in units of the anyonic charge $e/q$,
\begin{equation}
\mathcal{V}_{\rm{el}}(z)=\mathcal{V}_{Q=q}(z),
\end{equation}
which satisfies
\begin{equation}
\mathcal{V}_{\rm{el}}(z_1)\,\mathcal{V}_{\rm{el}}(z_2) = e^{-i\pi q} \,\mathcal{V}_{\rm{el}}(z_2)\,\mathcal{V}_{\rm{el}}(z_1).
\end{equation}
From this commutation relation, it follows that the electron operator obeys fermionic statistics when $q$ is odd and bosonic statistics when $q$ is even.

The same CFT framework applies to other geometries. In particular, the flat cylinder (with perimeter $L_1$) is conformally equivalent to the plane via the identification
\begin{equation}
z = e^{2\pi i w/L_1}, \quad w=x+iy\, , \qquad  x \equiv x+L_1\,.
\label{eq:conformal_map}
\end{equation}
The electron vertex operator is a primary field of conformal dimension $q/2$ and therefore transforms as
\begin{equation}
    \mathcal V_{\rm el}(w)
    =
    \left(\frac{dz}{dw}\right)^{q/2}
    \mathcal V_{\rm el}(z)
    \propto z^{q/2}\mathcal V_{\rm el}(z),
\end{equation}
where the coordinate-independent prefactor can be absorbed into the normalization of the many-body wave function. Making the zero-mode normal ordering explicit, we obtain
\begin{equation}
    \mathcal V_{\rm el}(w)
    \propto
    e^{i\sqrt q\,\varphi_0}
    z^{\sqrt q\,a_0+q/2}
    :\exp\left(
        -\sqrt q\sum_{n\neq0}\frac{a_n}{n}z^{-n}
    \right):.
\end{equation}
When acting on a state of charge $Q$, the powers of $z$ appearing in the vertex operator differ from $Q+q/2$ by integers. To obtain a periodic vertex operator along the compact direction of the cylinder, we therefore choose the auxiliary charge lattice such that
\begin{equation}
    N=Q+\frac q2\in\mathbb Z.
    \label{eq:cft_shifted_charge}
\end{equation}
Thus, for odd $q$, the auxiliary zero-mode charges $Q$ are half-integers in the periodic cylinder construction. We label the corresponding auxiliary states by $\ket{N,\eta}\equiv\ket{Q=N-q/2,\eta}$.

Under the map of Eq.~\eqref{eq:conformal_map}, a translation $w \to w + \tau_{\mathbb T} L_1$ on the cylinder corresponds to a dilation $z \to pz$ on the plane, with $p = e^{2\pi i \tau_{\mathbb T}}$. 
The torus geometry is obtained by identifying the ends of the cylinder, introducing a modular twist determined by the modular parameter $\tau_{\mathbb T}$~\cite{ginsparg_1988,Francesco_2012}. 
The same $U(1)$ chiral CFT describes the Laughlin state on different geometries, although the conformal blocks must be adapted to the geometry.

Laughlin states on the torus are obtained as conformal blocks of the form \cite{Benoit_2019}
\begin{align}
\Psi_a(w_1,\ldots,w_{N_e}) =
\mathrm{Tr}_a
\left[
X_{AR}X_{P}X_{\rm{Bkg}}\,
\mathcal{V}_{\rm el}(w_1)\cdots
\mathcal{V}_{\rm el}(w_{N_e})
\right]
\label{eq:conformal_block_torus}
\end{align}
Here $a=0,\ldots,q-1$ labels the topological sector of the torus Laughlin
state, and $\mathrm{Tr}_a$ denotes the auxiliary-space trace
restricted to sector $a$, as introduced in Sec.~\ref{sec:Example_Laughlin}. The operators $X_{\rm AR}$, $X_{\rm P}$, and $X_{\rm Bkg}$ are defined in Eqs.~\eqref{eq:X_AR}--\eqref{eq:X_Bkg} of the main text.
The mode expansion of the electron operator on the torus is same as on the cylinder, that is
\begin{equation}
\mathcal{V}_{\rm el}(w) = \sum_{\lambda\in\mathbb{Z}} e^{2\pi i \lambda \frac{w}{L_1}}\, \mathcal{V}_{-\lambda}.
\label{eq:Vel_modeexp_cylinder}
\end{equation}
On the torus, there are $N_{\phi}$ flux and, correspondingly, $N_{\phi}$ distinct single-particle orbitals. The modes $\lambda$ and $\lambda'$ in the above expansion contribute to the same orbital whenever
\begin{equation}
\lambda' - \lambda \in N_{\phi} \mathbb{Z}\,.
\end{equation}
It is therefore convenient to rewrite the mode expansion of the vertex operator as 
\begin{equation}
\mathcal{V}_{\rm el}(w) = \sum_{s=0}^{N_{\phi}-1}\sum_{n\in\mathbb{Z}} e^{2\pi i (s+nN_{\phi}) \frac{w}{L_1}}\, \mathcal{V}_{-(s+nN_{\phi})}.
\end{equation}
Inside a conformal block \eqref{eq:conformal_block_torus}, the following relation holds (see Eq. C3 in Ref.~\cite{Benoit_2019}),
\begin{equation}
\mathcal{V}_{-(s+nN_{\phi})} = e^{2\pi i \tau_{\mathbb T}\left(n s+\frac{n^2 N_{\phi}}{2}\right)}\mathcal{V}_{-s},
\label{eq:periodicity_mode}
\end{equation}
and one can effectively use the following mode expansion 
\begin{align}
\mathcal{V}_{\rm el}(w)
&= \sum_{s=0}^{N_{\phi}-1} e^{-i\pi \tau_{\mathbb T} \frac{s^2}{N_{\phi}}}\, f_{s}(w) \, \mathcal{V}_{-s}\,.
\label{eq:mode_expansion_torus}
\end{align}
The holomorphic functions $f_s(w)$ are precisely the lowest-Landau-level orbitals on the torus. They can be expressed in terms of Jacobi theta functions (see Eq.~\eqref{eq:f_s_i_MPS} in the main text) as
\begin{align}
f_{s}(w) = \theta
\begin{bmatrix}
\frac{s}{N_\phi}\\[2pt]
0
\end{bmatrix}
\left(
N_2 \frac{w}{\ell_1},
N_2^2\tau
\right)= \sum_{n \in \mathbb{Z}} e^{i\pi N_2^2 \tau\left( n+ \frac{s}{N_{\phi}}\right)^2} e^{2\pi i \left( n+ \frac{s}{N_{\phi}}\right) N_2 \frac{w}{\ell_1}} 
\end{align}
Note that the orbital label $s$ should be understood modulo $N_{\phi}$. In particular, the theta-function representation implies
\begin{align}
f_{s+N_\phi}(w)=f_s(w),
\end{align}
while relation \eqref{eq:periodicity_mode} ensures that
\begin{align}
e^{-i\pi \tau_{\mathbb T} \frac{s^2}{N_{\phi}}}\, \mathcal{V}_{-s} = e^{-i\pi \tau_{\mathbb T} \frac{(s+N_{\phi})^2}{N_{\phi}}}\,  \mathcal{V}_{-s - N_{\phi}}\,.
\end{align}
Consequently, the summation range in Eq.~\eqref{eq:mode_expansion_torus} is arbitrary, provided the sum is over all $N_\phi$ orbitals. For example, one may equivalently write
\begin{align}
\mathcal{V}_{\rm el}(w)
&= \sum_{s=1}^{N_{\phi}} e^{-i\pi \tau_{\mathbb T} \frac{s^2}{N_{\phi}}}\, f_{s}(w) \, \mathcal{V}_{-s}\,.
\end{align}
More generally, any choice of $N_\phi$ representatives of the orbital labels yields the same expression, in particular the representatives need not be consecutive. This freedom is exact in the full CFT Hilbert space, but different choices are not numerically equivalent once the auxiliary space is truncated. In practice, choosing representatives that keep the mode indices $|s|$ small, corresponding to a centered window in $r$, substantially improves convergence, see Appendix~\ref{app:numerical_torus}.

\section{MPS ideal band torus}
\label{app:sec:app_ideal_band_MPS}

In this appendix, we derive the translation-invariant torus MPS presented
in Sec.~\ref{sec:torus_mps_ideal}. Starting from the torus Laughlin MPS
of Ref.~\cite{Benoit_2019}, we use the inverse transformation in
Eq.~\eqref{eq:f_s_phi_h} and the shift property in
Eq.~\eqref{eq:property_C_tilde_MPS}, both derived in Appendix~\ref{app:Hybrid_wannier_function_ideal_band}, to construct the corresponding
ideal-band vertex operators and organize the resulting MPS into repeating
blocks of $N_1$ hybrid Wannier orbitals.

\subsection{Ideal-band vertex operators and orbital-dependent MPS}

We first express the holomorphic part of the torus Laughlin state in the ideal-band hybrid Wannier
basis. We denote this holomorphic part by $\Psi_a^{\rm hol}(w_1,\ldots,w_{N_e})$. The corresponding physical ideal-band wave function is given, up to normalization, by
\begin{equation}
    \Psi_a(w_1,\ldots,w_{N_e})
    =
    \Psi_a^{\rm hol}(w_1,\ldots,w_{N_e})
    \prod_{i=1}^{N_e}\zeta(w_i),
\end{equation}
where $\zeta(w)=e^{-\pi\tau_2v^2}e^{-\widetilde\rho(w)}$ is the amplitude factor introduced in Sec.~\ref{sec:Exact Matrix Product State for the ideal band}. Substituting the mode expansion \eqref{eq:mode_expansion_torus} in the conformal blocks \eqref{eq:conformal_block_torus}, one recovers the expansion of Ref.~\cite{Benoit_2019} for the holomorphic part of the Laughlin ground-states on the torus :
\begin{equation}
\Psi^{\rm hol}_a(w_1,\ldots,w_{N_e})
=
\sum_{s_1,\ldots,s_{N_e}=0}^{N_\phi-1}
\mathrm{Tr}_a
\left[
X_{AR}X_{P}X_{\rm{Bkg}}
\prod_{i=1}^{N_e}
e^{-i\pi\tau_{\mathbb T} s_i^2/N_\phi}\mathcal V_{-s_i}
\right]
\prod_{i=1}^{N_e}f_{s_i}(w_i).
\label{eq:LLL_wavefunction_app}
\end{equation}
Substituting the inverse change of basis in
Eq.~\eqref{eq:f_s_phi_h} and collecting the terms multiplying each $\widetilde\phi_h(w)$ gives
\begin{equation}
\Psi^{\rm hol}_a(w_1,\ldots,w_{N_e})
=
\sum_{h_1=0}^{N_\phi-1}\cdots
\sum_{h_{N_e}=0}^{N_\phi-1}
\mathrm{Tr}_a
\left[
X_{AR}X_{P}X_{\rm{Bkg}}\,
\widetilde{\mathcal W}_{-h_1}\cdots
\widetilde{\mathcal W}_{-h_{N_e}}
\right]
\prod_{i=1}^{N_e}\widetilde\phi_{h_i}(w_i),
\label{eq:ideal_wavefunction_app}
\end{equation}
where we have defined the ideal-band vertex modes
\begin{equation}
\widetilde{\mathcal W}_{-h}
=
\sum_{s=0}^{N_\phi-1} \hspace{-0.5cm}{\phantom{\sum}}'
e^{-i\pi\tau_{\mathbb T} s^2/N_\phi}
\mathcal V_{-s}\widetilde C_{s,h}.
\label{eq:new_vertex_operators}
\end{equation}
As in Eq.~\eqref{eq:f_s_phi_h}, the primed sum is restricted to
$s\equiv h\pmod{N_1}$.
Equivalently, writing
\begin{equation}
s=k_u+rN_1,
\qquad
h=k_u+X_2N_1,
\end{equation}
the transformed vertex modes take the form
\begin{equation}
\widetilde{\mathcal W}_{k_u,X_2}
=
\sum_{r=0}^{N_2-1}
e^{-i\pi\tau_{\mathbb T}(k_u+rN_1)^2/N_\phi}
\mathcal V_{-(k_u+rN_1)}
\widetilde C_{r,X_2}(k_u),
\label{eq:new_Vertex_operators_X_2}
\end{equation}
which is Eq.~\eqref{eq:new_vertex_operators_main} of the main text.
Since the operators $\widetilde{\mathcal W}_{-h}$ are linear combinations
of the fermionic CFT modes, they satisfy the fermionic anticommutation relations
\begin{equation}
\left\{
\widetilde{\mathcal W}_{-h},
\widetilde{\mathcal W}_{-h'}
\right\}
=0.
\end{equation}
We may therefore reorganize the sums in
Eq.~\eqref{eq:ideal_wavefunction_app} in terms of strictly ordered sets of
occupied orbitals,
\begin{align}
\Psi^{\rm hol}_a(w_1,\ldots,w_{N_e})
&=
\sum_{N_\phi>h_1>h_2>\cdots>h_{N_e}\geq 0}
\mathrm{Tr}_a
\left[
X_{AR}X_{P}X_{\rm{Bkg}}\,
\widetilde{\mathcal W}_{-h_1}\cdots
\widetilde{\mathcal W}_{-h_{N_e}}
\right]
\nonumber\\
&\qquad\times
\sum_{\sigma\in\Sigma_{N_e}}
\operatorname{sgn}(\sigma)
\prod_{i=1}^{N_e}
\widetilde{\phi}_{h_{\sigma(i)}}(w_i),
\label{eq:MPS_ideal_torus_interm}
\end{align}
where $\Sigma_{N_e}$ is the symmetric group on $N_e$ elements. Multiplying by the amplitude factors $\prod_{i=1}^{N_e}\zeta(w_i)$ restores the physical ideal-band wave function without changing the expansion coefficients.
We now switch to the occupation-number basis by interpreting
$\{h_i\}$ as the set of occupied orbitals:
\begin{equation}
\ket{m_0\cdots m_{N_\phi-1}}
=
c_{h_1}^{\dagger}\cdots c_{h_{N_e}}^{\dagger}
\ket{\Omega},
\end{equation}
with $m_j\in\{0,1\}$ and $c_h^\dagger$ the creation operator for the physical ideal-band orbital $\zeta(w)\widetilde{\phi}_h(w)$. 
With the same decreasing orbital ordering,
\begin{equation}
\prod_{i=1}^{N_e}
\widetilde{\mathcal W}_{-h_i}
=
\prod_{j=N_\phi-1}^{0}
\left(\widetilde{\mathcal W}_{-j}\right)^{m_j},
\end{equation}
leading to the orbital-dependent MPS representation
\begin{equation}
\braket{m_0\cdots m_{N_\phi-1}|\Psi_a}
=
\mathrm{Tr}_a
\left[
X_{AR}X_{P}X_{\rm{Bkg}}\,
\widetilde{\mathcal W}_{-(N_\phi-1)}^{m_{N_\phi-1}}
\cdots
\widetilde{\mathcal W}_{0}^{m_0}
\right].
\label{eq:MPS_interm}
\end{equation}
This is the orbital dependent MPS in Eq.~\eqref{eq:MPS_orbital_dependant} of the main text.

\subsection{Translation-invariant form}

We now group the $N_\phi=N_1N_2$ hybrid Wannier orbitals into $N_2$
blocks of $N_1$ orbitals. Introducing the operator
\begin{equation}
\widetilde{\mathcal O}_{\mathbb T}\propto
(X_PX_{\rm Bkg})^{1/N_2}
\end{equation}
allows us to relate the vertex operators in
different blocks and construct an $X_2$-independent block tensor.
We then factor $\widetilde{\mathcal O}_{\mathbb T}$ into $N_1$ pieces to
obtain the final orbital independent tensors within each block. 

Since $X_{\rm P}$ and $X_{\rm Bkg}$ do not commute, we evaluate their
product using the Baker--Campbell--Hausdorff formula. From the expression
for $L_0$ in Eq.~\eqref{eq:app:L_0}, we have
\begin{equation}
[\varphi_0,L_0]=ia_0.
\end{equation}
It then follows that
\begin{align}
\left(X_{\rm P}X_{\rm Bkg}\right)^{1/N_2}
&=
\left(
e^{2\pi i\tau_{\mathbb T} L_0+\pi i\tau_{\mathbb T} N_\phi\sqrt{\nu}\,a_0}
e^{-i\sqrt{\nu}N_\phi\varphi_0}
\right)^{1/N_2}
\nonumber\\
& =
e^{2\pi i\tau_{\mathbb T} \frac{L_0}{N_2}-i\sqrt{\nu}N_1\varphi_0} = e^{i\pi\tau_{\mathbb T} \sqrt{\nu}\frac{N_1}{N_2}a_0} e^{2\pi i \tau_{\mathbb T}\frac{L_0}{N_{2}}}e^{-iN_1\sqrt{\nu}\varphi_0},
\end{align}
where we used $N_\phi=N_1N_2$. Here and below, $\propto$ denotes
equality up to a configuration-independent scalar that can be absorbed
into the normalization of the state.

To implement a translation by one block of $N_1$ orbitals, we define
\begin{equation}
\widetilde{\mathcal O}_{\mathbb T}
\equiv
\left(X_{\rm P}X_{\rm Bkg}\right)^{1/N_2}
 = e^{i\pi\tau_{\mathbb T} \sqrt{\nu}\frac{N_1}{N_2}a_0} e^{2\pi i \tau_{\mathbb T}\frac{L_0}{N_{2}}}e^{-iN_1\sqrt{\nu}\varphi_0}.
\label{eq:O_translation_definition}
\end{equation}

The relevant conjugation property is
\begin{equation}
\widetilde{\mathcal O}_{\mathbb T}
\widetilde{\mathcal W}_{-j}
\widetilde{\mathcal O}_{\mathbb T}^{-1}
=
\widetilde{\mathcal W}_{-j+N_1},
\label{eq:vertex_operator_translation_new}
\end{equation}
or, equivalently, in the $(k_u,X_2)$ basis,
\begin{equation}
\widetilde{\mathcal O}_{\mathbb T}
\widetilde{\mathcal W}_{k_u,X_2}
\widetilde{\mathcal O}_{\mathbb T}^{-1}
=
\widetilde{\mathcal W}_{k_u,X_2-1}.
\label{eq:vertex_operator_translation_X_2basis_new}
\end{equation}
To prove Eq.~\eqref{eq:vertex_operator_translation_X_2basis_new}, we start by analyzing the transformation of $e^{-i\pi \tau_{\mathbb T} \frac{(k_u+rN_1)^2}{N_{\phi}}}\mathcal{V}_{-(k_u+rN_1)}$ under conjugation by $\widetilde{\mathcal{O}}_{\mathbb{T}}$:
\begin{align}
\widetilde{\mathcal{O}}_{\mathbb{T}}e^{-i\pi \tau_{\mathbb T} \frac{(k_u+rN_1)^2}{N_{\phi}}}\mathcal{V}_{-(k_u+rN_1)}\widetilde{\mathcal{O}}_{\mathbb{T}}^{-1} &= e^{-i\pi \tau_{\mathbb T} \frac{(k_u+rN_1)^2}{N_{\phi}}}e^{i\pi\tau_{\mathbb T} \sqrt{\nu}\frac{N_1}{N_2}a_0} e^{2\pi i \tau_{\mathbb T}\frac{L_0}{N_{2}}}e^{-iN_1\sqrt{\nu}\varphi_0}\mathcal{V}_{-(k_u+rN_1)}e^{iN_1\sqrt{\nu}\varphi_0}e^{-2\pi i \tau_{\mathbb T}\frac{L_0}{N_{2}}}e^{-i\pi\tau_{\mathbb T} \sqrt{\nu}\frac{N_1}{N_2}a_0}\nonumber\\
&= e^{-\frac{i\pi \tau_{\mathbb T}}{N_{\phi}}(k_u+(r-1)N_1)^2}\mathcal{V}_{-(k_u+(r-1)N_1)},
\label{eq:action_operator_new}
\end{align}
(see above equation C2 in~\cite{Benoit_2019}):
\begin{align}
&e^{\gamma^2 L_0}\mathcal{V}_{-j}e^{-\gamma^2 L_0} = e^{\gamma^2 j}\mathcal{V}_{-j}\nonumber\\
&e^{-i\sqrt{\nu}\varphi_0}\mathcal{V}_{-j}e^{i\sqrt{\nu}\varphi_0}=\mathcal{V}_{-j+1}\nonumber\\
&e^{\alpha\sqrt{\nu}a_0}\mathcal{V}_{-j} = e^{\alpha}\mathcal{V}_{-j}e^{\alpha\sqrt{\nu}a_0}.
\end{align}

Since the transformed vertex operator $\widetilde{\mathcal{W}}_{k_u,X_2}$ is given by a combination of $e^{-i\pi \tau_{\mathbb T} \frac{(k_u+rN_1)^2}{N_{\phi}}}\mathcal{V}_{-(k_u+rN_1)}$ (see Eq.~\eqref{eq:new_Vertex_operators_X_2}), we can now extend the action of $\widetilde{\mathcal O}_{\mathbb T}$ to $\widetilde{\mathcal{W}}_{k_u,X_2}$:

\begin{align}
\widetilde{\mathcal{O}}_{\mathbb{T}} \widetilde{\mathcal{W}}_{k_u,X_2}\widetilde{\mathcal{O}}_{\mathbb{T}}^{-1} &= \sum_{r=0}^{N_{2}-1} \widetilde{\mathcal{O}}_{\mathbb{T}}e^{-i\pi \tau_{\mathbb T} \frac{(k_u+rN_1)^2}{N_{\phi}}}\mathcal{V}_{-(k_u+rN_1)}\widetilde{\mathcal{O}}^{-1}_{\mathbb{T}}\widetilde{C}_{r,X_2}(k_u)\nonumber\\
&=\sum_{r=0}^{N_{2}-1} e^{-i\pi \tau_{\mathbb T} \frac{(k_u+(r-1)N_1)^2}{N_{\phi}}}\mathcal{V}_{-(k_u+(r-1)N_1)}\widetilde{C}_{r,X_2}(k_u)\nonumber\\
&= e^{-\frac{i\pi\tau_{\mathbb T}(k_u-N_1)^2}{N_{\phi}}}\mathcal{V}_{-k_u+N_1}\widetilde{C}_{0,X_2}(k_u)+\sum_{r=1}^{N_2-1}e^{-i\pi \tau_{\mathbb T} \frac{(k_u+(r-1)N_1)^2}{N_{\phi}}}\mathcal{V}_{-(k_u+(r-1)N_1)}\widetilde{C}_{r,X_2}(k_u).
\label{eq:interm_translation_invariant_mode}
\end{align}
The first term, with a positive index $\mathcal{V}_{-k_u+N_1}$, can be brought back into the range of negative indices using the periodicity of vertex operator modes on the torus (see Eq.~C3 in~\cite{Benoit_2019}):

\begin{equation}
\mathcal{V}_{\lambda+nN_{\phi}} = e^{2\pi i \tau_{\mathbb T}\left(n\lambda+\frac{n^2 N_{\phi}}{2}\right)}\mathcal{V}_{\lambda}.
\end{equation}
Setting $\lambda=-k_u+N_1$ and $n=-1$, we find:

\begin{equation}
e^{-i\pi\tau_{\mathbb T} \frac{(k_u-N_1)^2}{N_{\phi}}}\mathcal{V}_{N_1-k_u} = e^{-\frac{i\pi\tau_{\mathbb T}}{N_{\phi}}(k_u+N_{
\phi}-N_1)^2}\mathcal{V}_{-(k_u+N_\phi-N_1)}.
\label{eq:relation_vertex_mode}
\end{equation}
Plugging into Eq.~\eqref{eq:interm_translation_invariant_mode}, we obtain:

\begin{align}
\widetilde{\mathcal{O}}_{\mathbb{T}} \widetilde{\mathcal{W}}_{k_u,X_2}\widetilde{\mathcal{O}}_{\mathbb{T}}^{-1} &= e^{-\frac{i\pi\tau_{\mathbb T}}{N_{\phi}}(k_u-N_1+N_{\phi})^2}\mathcal{V}_{-k_u+N_1-N_{\phi}}\widetilde{C}_{0,X_2}(k_u)+\sum_{r=1}^{N_2-1}e^{-i\pi \tau_{\mathbb T} \frac{(k_u+(r-1)N_1)^2}{N_{\phi}}}\mathcal{V}_{-(k_u+(r-1)N_1)}\widetilde{C}_{r,X_2}(k_u)\nonumber\\
&= e^{-\frac{i\pi\tau_{\mathbb T}}{N_{\phi}}(k_u-N_1+N_{\phi})^2}\mathcal{V}_{-k_u+N_1-N_{\phi}}\widetilde{C}_{N_2,X_2}(k_u)+\sum_{r'=0}^{N_2-2}e^{-i\pi \tau_{\mathbb T} \frac{(k_u+r'N_1)^2}{N_{\phi}}}\mathcal{V}_{-(k_u+r'N_1)}\widetilde{C}_{r'+1,X_2}(k_u)\nonumber\\
&= \sum_{r'=0}^{N_2-1}e^{-i\pi \tau_{\mathbb T} \frac{(k_u+r'N_1)^2}{N_{\phi}}}\mathcal{V}_{-(k_u+r'N_1)}\widetilde{C}_{r',X_2-1}(k_u)\nonumber\\
&= \widetilde{\mathcal{W}}_{k_u,X_2-1}
\end{align}
where we have exploited the shift symmetry of the transformation coefficients $\widetilde{C}_{r,X_2}(k_u)$ in Eq.~\eqref{eq:property_C_tilde}. This completes the proof of Eq.~\eqref{eq:vertex_operator_translation_X_2basis_new} and hence of Eq.~\eqref{eq:vertex_operator_translation_new}.

This operator allows us to write a translation invariant MPS. We start by defining the following operator to simplify notation:

\begin{align}
&\widetilde{\mathcal{A}}_{\mathbb{T}}[\mathbf m_{X_2},X_2] = \widetilde{\mathcal W}_{-(X_2N_1+N_1-1)}^{m_{X_2,N_1-1}}
\cdots
\widetilde{\mathcal W}_{-(X_2N_1+1)}^{m_{X_2,1}}
\widetilde{\mathcal W}_{-X_2N_1}^{m_{X_2,0}},\nonumber\\
\text{ such that } & \,\widetilde{\mathcal{O}}_{\mathbb{T}}\widetilde{\mathcal{A}}_{\mathbb{T}}[\mathbf m_{X_2},X_2]\widetilde{\mathcal{O}}^{-1}_{\mathbb{T}} = \widetilde{\mathcal{A}}_{\mathbb{T}}[\mathbf m_{X_2},X_2-1],
\end{align}
with $\mathbf{m}_{X_2}$ given by Eq.~\eqref{eq:m_X2}.
Then the MPS for the ideal band in Eq.~\eqref{eq:MPS_interm} takes the following form:
\begin{align}
\braket{m_0\cdots m_{N_{\phi}-1}|\Psi_a} &=\mathrm{Tr}_{a}\Big(X_{AR}X_{P}X_{\rm{Bkg}} \widetilde{\mathcal{O}}^{-N_2}_{\mathbb{T}}\widetilde{\mathcal{O}}_{\mathbb{T}}\left(\widetilde{\mathcal{O}}_{\mathbb{T}}^{N_2-1}\widetilde{\mathcal{A}}_{\mathbb{T}}[\mathbf{m}_{N_2-1},N_2-1]\widetilde{\mathcal{O}}_{\mathbb{T}}^{-N_2+1}\right)\widetilde{\mathcal{O}}_{\mathbb{T}}\left(\widetilde{\mathcal{O}}^{N_2-2}_{\mathbb{T}}\widetilde{\mathcal{A}}_{\mathbb{T}}[\mathbf{m}_{N_2-2},N_2-2]\widetilde{\mathcal{O}}^{-N_2+2}_{\mathbb{T}}\right)\nonumber\\
&\widetilde{\mathcal{O}}_{\mathbb{T}}\left(\widetilde{\mathcal{O}}^{N_2-3}_{\mathbb{T}}\widetilde{\mathcal{A}}_{\mathbb{T}}[\mathbf{m}_{N_2-3},N_2-3]\widetilde{\mathcal{O}}^{-N_2+3}_{\mathbb{T}}\right)
\cdots\widetilde{\mathcal{O}}_{\mathbb{T}}\left(\widetilde{\mathcal{O}}_{\mathbb{T}}\widetilde{\mathcal{A}}_{\mathbb{T}}[\mathbf{m}_{1},1]\widetilde{\mathcal{O}}^{-1}_{\mathbb{T}}\right)\widetilde{\mathcal{O}}_{\mathbb{T}}\widetilde{\mathcal{A}}_{\mathbb{T}}[ \mathbf{m}_{0},0]\Big)\nonumber\\
&=\mathrm{Tr}_{a}\Big(X_{AR}X_{P}X_{\rm{Bkg}} \widetilde{\mathcal{O}}^{-N_2}_{\mathbb{T}}\widetilde{B}_{\mathbb{T}}[\mathbf{m}_{N_2-1}]\widetilde{B}_{\mathbb{T}}[\mathbf{m}_{N_2-2}]\widetilde{B}_{\mathbb{T}}[\mathbf{m}_{N_2-3}]\cdots \widetilde{B}_{\mathbb{T}}[\mathbf{m}_{1}]\widetilde{B}_{\mathbb{T}}[\mathbf{m}_{0}] \Big),
\label{app:eq:interm_MPS_ideal_2}
\end{align}
where
\begin{align}
\widetilde{B}_{\mathbb{T}}[\mathbf{m}_{X_2}] &= \widetilde{\mathcal{O}}_{\mathbb{T}}\widetilde{\mathcal{A}}_{\mathbb{T}}[\mathbf{m}_{X_2},0]\nonumber\\
&= \widetilde{\mathcal{O}}_{\mathbb{T}}\left(\widetilde{\mathcal{W}}_{-N_1+1}^{m_{X_2,N_1-1}}\cdots \widetilde{\mathcal{W}}^{m_{X_2,0}}_{0}\right).
\end{align}
To distribute the background charge more evenly, we define:
\begin{equation}
\widetilde{\mathcal{U}}_{\mathbb{T}} = e^{2\pi i \tau_{\mathbb T} \frac{L_0}{N_{\phi}}-i\sqrt{\nu}\varphi_0},
\end{equation}
so that $\widetilde{\mathcal{O}}_{\mathbb{T}} \propto \widetilde{\mathcal{U}}_{\mathbb{T}}^{N_1}$. The operator $\widetilde{\mathcal{U}}_{\mathbb{T}}$ allows us to write:
\begin{align}
\widetilde{B}_{\mathbb{T}}[\mathbf{m}_{X_2}] &=  \widetilde{\mathcal{O}}_{\mathbb{T}}\left(\widetilde{\mathcal{W}}_{-N_1+1}^{m_{X_2,N_1-1}}\cdots \widetilde{\mathcal{W}}^{m_{X_2,0}}_{0}\right)\nonumber
\\
&= \widetilde{\mathcal{U}}_{\mathbb{T}} (\widetilde{\mathcal{U}}_{\mathbb{T}}^{N_1-1}\widetilde{\mathcal{W}}_{-N_1+1}^{m_{X_2,N_1-1}} \widetilde{\mathcal{U}}_{\mathbb{T}}^{-N_1+1})\widetilde{\mathcal{U}}_{\mathbb{T}}(\widetilde{\mathcal{U}}_{\mathbb{T}}^{N_1-2}\widetilde{\mathcal{W}}_{-N_1+2}^{m_{X_2,N_1-2}} \widetilde{\mathcal{U}}_{\mathbb{T}}^{-N_1+2})\cdots \widetilde{\mathcal{U}}_{\mathbb{T}}(\widetilde{\mathcal{U}}_{\mathbb{T}}\widetilde{\mathcal{W}}_{-1}^{m_{X_2,1}} \widetilde{\mathcal{U}}_{\mathbb{T}}^{-1})\widetilde{\mathcal{U}}_{\mathbb{T}}\widetilde{\mathcal{W}}_{0}^{m_{X_2,0}}.
\end{align}
The transformation of a generic vertex operator under conjugation by $\widetilde{\mathcal{U}}_{\mathbb{T}}$ follows from an analogous calculation to Eq.~\eqref{eq:action_operator_new}:
\begin{align}
\widetilde{\mathcal{U}}_{\mathbb{T}}e^{-i\pi \tau_{\mathbb T} \frac{(k_u+rN_1)^2}{N_{\phi}}}\mathcal{V}_{-(k_u+rN_1)}\widetilde{\mathcal{U}}_{\mathbb{T}}^{-1}
&\propto e^{-\frac{i\pi \tau_{\mathbb T}}{N_{\phi}}(k_u-1+rN_1)^2}\mathcal{V}_{-(k_u-1+rN_1)}.
\end{align}
This shows that $\widetilde{\mathcal{U}}_{\mathbb{T}}$ decreases the mode index $k_u$ by one while adjusting the prefactor accordingly. Applying this repeatedly inside $\widetilde{B}_{\mathbb{T}}[\mathbf{m}_{X_2}]$ yields:
\begin{align}
\widetilde{B}_{\mathbb{T}}[\mathbf{m}_{X_2}]&= \widetilde{\mathcal{U}}_{\mathbb{T}}\overline{\mathcal{W}}_{0}^{m_{X_2,N_1-1}}(N_1-1)\widetilde{\mathcal{U}}_{\mathbb{T}}\overline{\mathcal{W}}_{0}^{m_{X_2,N_1-2}}(N_1-2)\cdots \widetilde{\mathcal{U}}_{\mathbb{T}}\overline{\mathcal{W}}_{0}^{m_{X_2,1}}(1)\widetilde{\mathcal{U}}_{\mathbb{T}}\overline{\mathcal{W}}_{0}^{m_{X_2,0}}(0),
\end{align}
where the shifted operators $\overline{\mathcal{W}}_{0}(k_u)$ are defined by:
\begin{align}
\widetilde{\mathcal{U}}^{k_u}_{\mathbb{T}} \widetilde{\mathcal{W}}_{-k_u}\widetilde{\mathcal{U}}_{\mathbb{T}}^{-k_u} 
&= \sum_{r=0}^{N_2-1}e^{-i\pi \tau_{\mathbb T} \frac{(rN_1)^2}{N_{\phi}}}\mathcal{V}_{-rN_1}\widetilde{C}_{r,0}(k_u)\nonumber\\
&= \overline{\mathcal{W}}_{0}(k_u),
\end{align}
valid for all $k_u\in \{0,\cdots, N_1-1\}$. Because the original mode vertex operators in $\overline{\mathcal{W}}_{0}(k_u)$ are identical for all $k_u$, the computation of the $\widetilde{B}_{\mathbb{T}}$ matrices becomes more efficient, with only the $\widetilde{C}_{r,0}(k_u)$ components changing from one term of the sum to another.

Finally, simplifying the product of the operators $X_{AR}X_{P}X_{\rm{Bkg}} \widetilde{\mathcal{O}}^{-N_2}_{\mathbb{T}}$ gives us:

\begin{align}
X_{AR}X_{P}X_{\rm{Bkg}} \widetilde{\mathcal{O}}^{-N_2}_{\mathbb{T}} 
&= X_{AR}X_{P}X_{\rm{Bkg}}(X_{P}X_{\rm{Bkg}})^{-1}\nonumber\\
&= X_{AR}
\end{align}

Thus, the final translation-invariant MPS becomes:

\begin{align}
\braket{m_0\cdots m_{N_{\phi}-1}|\Psi_a} & = \mathrm{Tr}_{a}\left(X_{AR}  \widetilde{B}_{\mathbb{T}}[\mathbf{m}_{N_2-1}]\widetilde{B}_{\mathbb{T}}[\mathbf{m}_{N_2-2}]\widetilde{B}_{\mathbb{T}}[\mathbf{m}_{N_2-3}]\cdots \widetilde{B}_{\mathbb{T}}[\mathbf{m}_{1}]\widetilde{B}_{\mathbb{T}}[\mathbf{m}_{0}]\right) \\ 
&= \mathrm{Tr}_{a}\left( X_{AR} \prod_{X_2 = N_2-1}^{0} \prod_{k_u=N_1-1}^{0} B_{k_u}^{(m_{X_2,k_u})}\right),
\end{align}
with $B_{k_u}^{(m_{X_2,k_u})} = \widetilde{\mathcal{U}}_{\mathbb{T}} \overline{\mathcal{W}}_0^{(m_{X_2,k_u})} (k_u)$. This is Eq.~\eqref{eq:final_MPS_ideal} of the main text.

\section{Choice of vertex-mode representatives}
\label{app:numerical_torus}

The exact CFT construction of the ideal-band Laughlin MPS on the torus
is derived in Appendix~\ref{app:sec:app_ideal_band_MPS}. Its auxiliary
CFT Hilbert space is infinite-dimensional and must be truncated in
numerical calculations. We use a cutoff $P_{\max}$ on the conformal dimension of the auxiliary states, with the corresponding CFT quantum numbers defined in Eq.~\eqref{eq:cft_Q_eta_quantum_numbers}. The accuracy of the resulting finite-dimensional MPS therefore depends on how efficiently the relevant vertex modes are represented within the truncated auxiliary space. Although the resulting MPS is independent of this choice before truncation, different choices can converge very differently with $P_{\max}$. In this appendix, we explain the centered choice of mode representatives used in the numerical overlap calculations of Sec.~\ref{sec:numerical_validation_torus} and show that it avoids the artificial plateaus obtained with the conventional choice of representatives.

The freedom in the choice of vertex-mode representatives follows from
the quasi-periodicity of the CFT modes on the torus. Inside the torus
conformal block, modes whose indices differ by $N_\phi$ are related by
Eq.~\eqref{eq:periodicity_mode}. Together with the Gaussian prefactor
entering the weighted modes $\mathcal W_{-s}$ defined in
Eq.~\eqref{eq:W_-s_mode}, this gives
\begin{equation}
    \left(X_{\rm P}X_{\rm Bkg}\right)^{-1}
    \mathcal W_{-s}
    \left(X_{\rm P}X_{\rm Bkg}\right)
    =
    \mathcal W_{-(s+N_\phi)} .
    \label{app:eq:periodicity_covariant}
\end{equation}
Since $X_{\rm P}X_{\rm Bkg}$ appears inside the auxiliary-space trace of the torus MPS in Eq.~\eqref{eq:MPS_interm}, cyclicity of the trace implies that representatives related by $s\to s+N_\phi$ give the same exact MPS.

This freedom applies directly to the ideal-band vertex modes of
Eq.~\eqref{eq:new_Vertex_operators_X_2}. In Appendix~\ref{app:sec:app_ideal_band_MPS}, the sum is written using $r=0,\ldots,N_2-1$, with $s=k_u+rN_1$. Since $N_\phi=N_1N_2$, shifting $r\to r+nN_2$ changes the mode index by $nN_\phi$. Moreover, the coefficients are periodic in $r$,
\begin{equation}
\widetilde C_{r+N_2,X_2}(k_u)
=
\widetilde C_{r,X_2}(k_u).
\end{equation}
The same exact vertex operator may therefore be written using any
window of $N_2$ consecutive values of $r$,
\begin{equation}
\widetilde{\mathcal W}_{k_u,X_2}
    =
    \sum_{r=r_{\rm min}}^{r_{\rm min}+N_2-1}
    e^{-i\pi\tau_{\mathbb T}
    \frac{(k_u+rN_1)^2}{N_\phi}}
    \mathcal V_{-(k_u+rN_1)}
    \widetilde C_{r,X_2}(k_u),
    \label{app:eq:branch_freedom}
\end{equation}
for any $r_{\rm min}\in\mathbb Z$. All such choices are equivalent before truncation of the CFT auxiliary space.

At finite $P_{\max}$, however, the different choices are not numerically equivalent. Since $[L_0,\mathcal V_{-s}]=s\mathcal V_{-s}$, modes with larger $|s|$ connect auxiliary states whose conformal dimensions differ by larger amounts and are therefore more strongly affected by a fixed $P_{\max}$ cutoff. The conventional choice $r=0,\ldots,N_2-1$ can consequently introduce unnecessarily large mode indices. For example, the coefficient represented by $r=N_2-1$ may equivalently be represented by $r=-1$, while the corresponding mode indices are
\begin{equation}
    s=k_u+(N_2-1)N_1
    \qquad\text{and}\qquad
    s=k_u-N_1,
\end{equation}
respectively.

For the numerical calculations, we therefore use the centered set of
representatives
\begin{equation}
    r=
    -\left\lfloor\frac{N_2}{2}\right\rfloor,
    \ldots,
    \left\lceil\frac{N_2}{2}\right\rceil-1 .
    \label{app:eq:centered_r_window}
\end{equation}
This choice keeps the mode indices entering Eq.~\eqref{app:eq:branch_freedom} small while leaving the exact MPS unchanged, and substantially improves convergence with $P_{\max}$.

The effect is illustrated in Table~\ref{tab:centered_r_overlap} for $N_1=3$, $N_2=4$, $\tau_{\mathbb T}=i$, and the $\nu=1/3$ Laughlin state, using the K\"ahler potential defined in Eq.~\eqref{eq:kaehler_first_harmonic} with $s_1=0.1$. We compare the MPS with exact diagonalization and report the $1-|\braket{\Psi_{\rm MPS}|\Psi_{\rm ED}}|^2$.

\begin{table}[t]
    \centering
    \begin{tabular}{ccc}
        \hline\hline
        $P_{\max}$
        & $r_{\rm min}=0$
        & $r_{\rm min}=-\lfloor N_2/2\rfloor$
        \\
        \hline
        $6$  & $2.5\times10^{-5}$  & $1.4\times10^{-7}$  \\
        $8$  & $2.5\times10^{-5}$  & $7.0\times10^{-11}$ \\
        $9$  & $2.5\times10^{-5}$  & $1.2\times10^{-11}$ \\
        $10$ & $1.2\times10^{-6}$  & $2.5\times10^{-15}$ \\
        $11$ & $5.6\times10^{-10}$  & --- \\
        $12$ & $2.8\times10^{-10}$ & --- \\
        \hline\hline
    \end{tabular}
    \caption{
    $1-|\braket{\Psi_{\rm MPS}|\Psi_{\rm ED}}|^2$
    as a function of the CFT cutoff $P_{\max}$ for the conventional
    and centered choices of representatives in the torus vertex-mode
    sum, for the K\"ahler deformation of Eq.~\eqref{eq:kaehler_first_harmonic} with $s_1=0.1$.
    }
    \label{tab:centered_r_overlap}
\end{table}

With the conventional choice $r_{\rm min}=0$, the convergence exhibits pronounced plateaus as $P_{\max}$ is increased. These plateaus arise because physically equivalent coefficients are associated with unnecessarily large mode indices and are therefore not represented accurately until larger values of $P_{\max}$ are reached. With the centered representatives, the relevant mode indices remain smaller and the convergence becomes smooth, reaching the accuracy of the reference calculation at substantially smaller $P_{\max}$. We observe the same behavior for $(N_1,N_2)=(3,3)$ and $(4,3)$.

\section{Infinite cylinder}
\label{app:sec:app_ideal_band_MPS_cylinder}

The torus construction of Sec.~\ref{sec:torus_mps_ideal} and
Appendix~\ref{app:sec:app_ideal_band_MPS} admits a well-defined decompactification limit, which yields an exact MPS for the Laughlin state in an ideal band on the infinite cylinder. Exact CFT-based MPS representations of fractional quantum Hall states on the cylinder have been developed in Refs.~\cite{Mong_2012,Benoit_2019}. The infinite-cylinder geometry is particularly suitable for iDMRG and provides direct access to the orbital entanglement spectrum and the correlation length through the transfer-matrix formalism~\cite{Pollman_2013,Benoit_2019}.

Throughout this appendix, we keep $N_1$, the number of magnetic unit cells around the cylinder circumference, fixed and take $N_2\to\infty$ at fixed magnetic unit cell. The circumference $L_1$, the magnetic length $\ell_B$ and the magnetic-unit-cell modular parameter $\tau$ remain fixed.

\subsection{Decompactification of the one-particle basis}

We first obtain the one-particle basis on the infinite cylinder by
taking the $N_2\to\infty$ limit of the torus construction of
Appendix~\ref{app:Hybrid_wannier_function_ideal_band}. In particular, we
consider the cylinder limits of the magnetic Bloch states
Eq.~\eqref{eq:single_particle_new_translations} and of the
hybrid Wannier states Eq.~\eqref{eq:hybrid_ideal_band}, together with
the corresponding change of basis derived in
Eq.~\eqref{eq:transformation_matrix_C}.

In this limit, the discrete magnetic Bloch momentum associated with
translations along the $v$ direction becomes continuous. We therefore
introduce
\begin{equation}
    K_v
    =
    \frac{2\pi k_v}{N_2},
    \qquad
    K_v\in\mathbb R/2\pi\mathbb Z,
    \label{eq:cyl_Kv}
\end{equation}
while $k_u=0,\ldots,N_1-1$ remains discrete. We denote the
corresponding ideal-band magnetic Bloch states by
$\ket{\widetilde{\psi}_{k_u,K_v}}$ and choose the cylinder
normalization
\begin{equation}
    \braket{
        \widetilde{\psi}_{k'_u,K'_v}
        |
        \widetilde{\psi}_{k_u,K_v}
    }
    =
    \delta_{k_u,k'_u}\,
    2\pi\delta(K_v-K'_v).
    \label{eq:cyl_bloch_normalization}
\end{equation}

To write the cylinder limit of
Eq.~\eqref{eq:single_particle_new_translations}, we introduce the
normalized LLL orbitals on the cylinder,
\begin{equation}
    f_s^{\mathbb C}(w)
    = \frac{2^{1/4}}{\sqrt{N_1}\tau_2^{1/4}}
    e^{-\pi\tau_2v^2}
    e^{2\pi i\frac{s}{N_1}\frac{w}{\ell_1}}
    e^{i\pi\tau\left(\frac{s}{N_1}\right)^2},
    \qquad
    s\in\mathbb Z.
    \label{eq:cyl_f_s}
\end{equation}
We use the superscript $\mathbb C$ to distinguish these functions from
the torus theta functions $f_s(w)$ of
Eq.~\eqref{app:eq:f_s_i_MPS}. With this convention, the cylinder
magnetic Bloch states read
\begin{equation}
    \widetilde{\psi}_{k_u,K_v}(w)
    =
    \frac{e^{-\widetilde\rho(u,v)}}
    {\sqrt{I_{\mathbb C}(k_u,K_v)}}
    \sum_{r\in\mathbb Z}
    e^{-irK_v}
    f_{k_u+rN_1}^{\mathbb C}(w).
    \label{eq:cyl_single_particle}
\end{equation}

The normalization factor $I_{\mathbb C}(k_u,K_v)$ is the cylinder
limit of the torus normalization $I(k_u,k_v)$. Using the Fourier
coefficients $w_{G_u,G_v}$ introduced in
Eq.~\eqref{eq:fourier_transform_varying_B}, we define
\begin{equation}
    I_{\mathbb C}(k_u,K_v)
    \equiv
    \lim_{\substack{N_2\to\infty\\
    2\pi k_v/N_2\to K_v}}
    I(k_u,k_v),
    \label{eq:cyl_I_definition}
\end{equation}
which gives
\begin{equation}
    I_{\mathbb C}(k_u,K_v)
    =
    \sum_{G_u,G_v\in\mathbb Z}
    w_{G_u,G_v}\,
    e^{iG_uK_v}
    e^{i\pi\tau G_u^2}
    e^{-2\pi iG_vk_u/N_1}
    e^{-\frac{\pi}{2\tau_2}
    \left(\tau G_u-G_v\right)^2}.
\label{eq:cyl_I}
\end{equation}
In the uniform LLL, $I_{\mathbb C}(k_u,K_v)=1$.

We now take the same limit in the hybrid Wannier construction. Recall that the torus hybrid Wannier states in Eq.~\eqref{eq:hybrid_ideal_band} contain the accumulated phase $\prod_{j=1}^{k_v}\Lambda(k_u,j)$. We define its cylinder limit by
\begin{equation}
    \Lambda_{\mathbb C}(k_u,K_v)
    \equiv
    \lim_{\substack{N_2\to\infty\\
    2\pi k_v/N_2\to K_v}}
    \prod_{j=1}^{k_v}
    \Lambda(k_u,j).
    \label{eq:cyl_Lambda}
\end{equation}
Similarly, the torus Wilson loop becomes
\begin{equation}
    W_{\mathbb C}(k_u)
    \equiv
    \lim_{N_2\to\infty}
    W(k_u)
    =
    \Lambda_{\mathbb C}(k_u,2\pi).
    \label{eq:cyl_W}
\end{equation}
The cylinder hybrid Wannier center $x_2(k_u)$ is then defined through
\begin{equation}
    W_{\mathbb C}(k_u)
    =
    e^{2\pi i x_2(k_u)},
    \label{eq:cyl_wannier_center}
\end{equation}
with $x_2(k_u)$ defined modulo an integer. 

The discrete sum over $k_v$ becomes
\begin{equation}
    \frac{1}{N_2}
    \sum_{k_v=0}^{N_2-1}
    \longrightarrow
    \int_0^{2\pi}
    \frac{dK_v}{2\pi}.
\end{equation}
Taking the limit of Eq.~\eqref{eq:hybrid_ideal_band} therefore gives
the cylinder hybrid Wannier states
\begin{equation}
    \ket{\phi_{k_u,X_2}}
    =
    \int_0^{2\pi}
    \frac{dK_v}{2\pi}\,
    \Lambda_{\mathbb C}(k_u,K_v)
    e^{i\left(X_2-x_2(k_u)\right)K_v}
    \ket{\widetilde{\psi}_{k_u,K_v}},
    \qquad
    X_2\in\mathbb Z .
    \label{eq:cyl_hybrid_wannier}
\end{equation}
With this convention, the state $\ket{\phi_{k_u,X_2}}$ is centered at $x_2(k_u)-X_2$. Thus the finite set $X_2=0,\ldots,N_2-1$ on the torus becomes an infinite set $X_2\in\mathbb Z$ on the cylinder.

We finally take the cylinder limit of the transformation between the
LLL and hybrid Wannier bases. Substituting
Eq.~\eqref{eq:cyl_single_particle} into
Eq.~\eqref{eq:cyl_hybrid_wannier}, we obtain
\begin{equation}
    \phi_{k_u,X_2}(w)
    =
    e^{-\widetilde\rho(u,v)}
    \sum_{r\in\mathbb Z}
    C_{X_2,r}(k_u)\,
    f_{k_u+rN_1}^{\mathbb C}(w),
    \label{eq:cyl_hybrid_wannier_LLL}
\end{equation}
where the cylinder limit of
Eq.~\eqref{eq:transformation_matrix_C} is
\begin{equation}
    C_{X_2,r}(k_u)
    =
    \int_0^{2\pi}
    \frac{dK_v}{2\pi}\,
    \frac{
        \Lambda_{\mathbb C}(k_u,K_v)
    }{
        \sqrt{I_{\mathbb C}(k_u,K_v)}
    }
    e^{i\left(X_2-r-x_2(k_u)\right)K_v}.
    \label{eq:cyl_C_coefficients}
\end{equation}
As on the torus, the integer labels enter only through their
difference. The coefficients therefore satisfy
\begin{equation}
    C_{X_2-1,r}(k_u)
    =
    C_{X_2,r+1}(k_u).
    \label{eq:cyl_C_shift}
\end{equation}

We define the inverse coefficients using the same notation as in
Appendix~\ref{app:Hybrid_wannier_function_ideal_band},
\begin{equation}
    \widetilde C_{r,X_2}(k_u)
    \equiv
    [C(k_u)^{-1}]_{r,X_2},
\end{equation}
so that
\begin{equation}
    e^{-\widetilde\rho(u,v)}
    f_{k_u+rN_1}^{\mathbb C}(w)
    =
    \sum_{X_2\in\mathbb Z}
    \widetilde C_{r,X_2}(k_u)
    \phi_{k_u,X_2}(w).
    \label{eq:cyl_inverse_transformation}
\end{equation}
The inverse coefficients satisfy the cylinder analog of
Eq.~\eqref{eq:property_C_tilde},
\begin{equation}
    \widetilde C_{r+1,X_2}(k_u)
    =
    \widetilde C_{r,X_2-1}(k_u).
    \label{eq:cyl_Ctilde_shift}
\end{equation}
Since $r,X_2\in\mathbb Z$ on the infinite cylinder, this relation may
equivalently be written as
\begin{equation}
    \widetilde C_{r,X_2}(k_u)
    =
    \widetilde C_{r-X_2,0}(k_u).
    \label{eq:cyl_Ctilde_difference}
\end{equation}

\subsection{Vertex modes and the cylinder translation operator}

We now construct the CFT vertex modes associated with the cylinder
hybrid Wannier orbitals. Using the cylinder mode expansion Eq.~\eqref{eq:Vel_modeexp_cylinder} together with the LLL orbitals $f_s^{\mathbb C}(w)$ introduced in Eq.~\eqref{eq:cyl_f_s}, we obtain, up to an $s$-independent normalization,
\begin{equation}
    \mathcal V_{\rm el}(w)
    =
    e^{\frac{y^2}{2\ell_B^2}}
    \sum_{s\in\mathbb Z}
    e^{-i\pi\tau_{\mathbb C}s^2}
    f_s^{\mathbb C}(w)\,
    \mathcal V_{-s},
    \label{eq:cyl_Vel}
\end{equation}
where
\begin{equation}
    \tau_{\mathbb C}
    =
    \frac{\tau}{N_1^2}.
    \label{eq:tau_cylinder}
\end{equation}
Unlike on the torus, the mode index now runs over all
$s\in\mathbb Z$. In particular, there is no identification of modes
whose indices differ by $N_\phi$, since the second periodic direction
has been decompactified.

We next express Eq.~\eqref{eq:cyl_Vel} in the hybrid Wannier basis.
Writing
\begin{equation}
    s=k_u+rN_1,
    \qquad
    k_u=0,\ldots,N_1-1,
    \qquad
    r\in\mathbb Z,
\end{equation}
and using the inverse change of basis
Eq.~\eqref{eq:cyl_inverse_transformation}, the ideal-band vertex modes
are
\begin{equation}
    \widetilde{\mathcal W}^{\mathbb{C}}_{k_u,X_2}
    =
    \sum_{r\in\mathbb Z}
    e^{-i\pi\tau_{\mathbb C}(k_u+rN_1)^2}
    \mathcal V_{-(k_u+rN_1)}
    \widetilde C_{r,X_2}(k_u).
    \label{eq:cyl_Wtilde}
\end{equation}
This is the cylinder counterpart of
Eq.~\eqref{eq:new_Vertex_operators_X_2}, with the finite sum
$r=0,\ldots,N_2-1$ replaced by $r\in\mathbb Z$.

We now determine how these modes transform under translation along the
Wannier chain. On the torus this translation is implemented by the
operator appearing in Eq.~\eqref{eq:U_torus}. On the cylinder there is
no second non-contractible cycle, and the corresponding operator reduces to
\begin{equation}
    \widetilde{\mathcal U}_{\mathbb C}
    =
    e^{2\pi i\tau_{\mathbb C}L_0-i\sqrt{\nu}\varphi_0}.
    \label{eq:cyl_U}
\end{equation}
Equivalently, defining
\begin{equation}
    p=e^{2\pi i\tau_{\mathbb C}},
\end{equation}
one may write, up to an overall scalar factor,
\begin{equation}
    \widetilde{\mathcal U}_{\mathbb C}
    \propto
    p^{L_0+\sqrt{\nu}a_0/2}
    e^{-i\sqrt{\nu}\varphi_0}.
\end{equation}

Using the CFT mode relations of
Eq.~\eqref{eq:action_operator_new}, one obtains
\begin{equation}
    \widetilde{\mathcal U}_{\mathbb C}\,
    e^{-i\pi\tau_{\mathbb C}s^2}
    \mathcal V_{-s}\,
    \widetilde{\mathcal U}_{\mathbb C}^{-1}
    =
    e^{-i\pi\tau_{\mathbb C}(s-1)^2}
    \mathcal V_{-(s-1)},
    \qquad
    s\in\mathbb Z.
    \label{eq:cyl_shift}
\end{equation}
Applying this relation $N_1$ times to Eq.~\eqref{eq:cyl_Wtilde}, and using Eq.~\eqref{eq:cyl_Ctilde_shift}, gives
\begin{equation}
    \widetilde{\mathcal U}_{\mathbb C}^{\,N_1}
    \widetilde{\mathcal W}^{\mathbb{C}}_{k_u,X_2}
    \widetilde{\mathcal U}_{\mathbb C}^{-N_1}
    =
    \widetilde{\mathcal W}^{\mathbb C}_{k_u,X_2-1}.
    \label{eq:cyl_translation}
\end{equation}
This is the cylinder counterpart of
Eq.~\eqref{eq:vertex_operator_translation_X_2basis_new}.
In contrast with the torus derivation, the shifted index
$r\to r-1$ always remains within the range $r\in\mathbb Z$.
No quasi-periodicity relation for the CFT modes is therefore required.

As on the torus, it is useful to distribute the translation operator
over the $N_1$ orbitals of one magnetic-unit-cell block. Following
Eq.~\eqref{eq:block_B_fine_definition}, we define
\begin{equation}
    \overline{\mathcal W}^{\mathbb{C}}_{0}(k_u)
    =
    \widetilde{\mathcal U}_{\mathbb C}^{\,k_u}
    \widetilde{\mathcal W}^{\mathbb{C}}_{k_u,0}
    \widetilde{\mathcal U}_{\mathbb C}^{-k_u}.
    \label{eq:cyl_Wbar_definition}
\end{equation}
Using Eq.~\eqref{eq:cyl_shift}, this becomes
\begin{equation}
    \overline{\mathcal W}^{\mathbb{C}}_{0}(k_u)
    =
    \sum_{r\in\mathbb Z}
    e^{-i\pi\tau_{\mathbb C}(rN_1)^2}
    \mathcal V_{-rN_1}
    \widetilde C_{r,0}(k_u).
    \label{eq:cyl_Wbar}
\end{equation}
Thus, as in the torus construction, the CFT modes
$\mathcal V_{-rN_1}$ are common to all $k_u$, while the dependence on
the orbital within the magnetic unit cell is entirely contained in
the coefficients $\widetilde C_{r,0}(k_u)$.

\subsection{The cylinder MPS}

We can now assemble the translation-invariant MPS on the infinite
cylinder. For the fermionic Laughlin state, the occupation of each
hybrid Wannier orbital is $m\in\{0,1\}$. We therefore define
\begin{equation}
    \overline{\mathcal W}^{\mathbb C,(0)}_{0}(k_u)
    =
    \mathbb I,
    \qquad
    \overline{\mathcal W}^{\mathbb C,(1)}_{0}(k_u)
    =
    \overline{\mathcal W}^{\mathbb C}_{0}(k_u),
    \label{eq:cyl_Wbar_occupation}
\end{equation}
where $\overline{\mathcal W}^{\mathbb C}_{0}(k_u)$ is given in
Eq.~\eqref{eq:cyl_Wbar}. The local MPS tensors are then
\begin{equation}
    B_{k_u}^{(m)}
    =
    \widetilde{\mathcal U}_{\mathbb C}\,
    \overline{\mathcal W}^{\mathbb C,(m)}_{0}(k_u),
    \qquad
    m\in\{0,1\}.
    \label{eq:cyl_B}
\end{equation}
This has the same form as the torus tensor
Eq.~\eqref{eq:local_B_ideal}, but the tensors now form an infinite
periodic sequence along the hybrid Wannier chain.

The local tensors in Eq.~\eqref{eq:cyl_B} define the MPS directly in
the thermodynamic limit along the infinite hybrid Wannier chain. For a
Fock configuration, we write schematically
\begin{equation}
    \braket{\{m_{X_2,k_u}\}|\Psi}
    =
    \bra{L}
    \cdots
    B_{k_u}^{(m_{X_2,k_u})}
    B_{k_u'}^{(m_{X_2',k_u'})}
    \cdots
    \ket{R},
    \label{eq:cyl_MPS}
\end{equation}
where the tensors are ordered according to the hybrid Wannier orbital ordering used in Eq.~\eqref{eq:final_MPS_ideal}. In the infinite system, $\bra{L}$ and $\ket{R}$ denote the dominant left and right fixed points of the transfer matrix over one unit cell~\cite{Pollman_2013,Benoit_2019}.

The local tensor depends on the orbital position only through $k_u$.
Hence only $N_1$ distinct local tensors occur, repeated periodically
along the hybrid Wannier chain.

The auxiliary CFT space is graded by the charge $Q$, with $N=Q+q/2\in\mathbb Z$ as defined in Eq.~\eqref{eq:cft_shifted_charge}. The local tensor
changes the charge according to 
\begin{equation}
    Q\to Q-1 \qquad (m=0),
    \qquad
    Q\to Q+q-1 \qquad (m=1).
\end{equation}
Thus, independently of the occupation,
\begin{equation}
    Q\to Q-1 \pmod q
\end{equation}
at every orbital. The auxiliary charge class therefore returns to
itself after $q$ orbitals. On the other hand, the ideal-band tensors
repeat after $N_1$ orbitals because they depend on the position along
the chain only through $k_u$. The full iMPS unit cell must respect
both periodicities and therefore contains
\begin{equation}
    N_{\rm cell}
    =
    \operatorname{lcm}(N_1,q)
    =
    \frac{N_1q}{\gcd(N_1,q)}
\end{equation}
orbitals.

At a chosen reference bond, the $q$ possible values of the shifted charge $N$ modulo modulo $q$ give $q$ inequivalent choices for the offset of this charge cycle.
These label the $q$ anyon-flux sectors of the Laughlin state on the
infinite cylinder~\cite{Pollman_2013}.

\subsection{Truncation of the auxiliary space}
\label{app:subsec:cylinder_truncation}

The exact cylinder MPS has an infinite-dimensional CFT auxiliary
space. For numerical calculations, we truncate this space at a
maximal conformal dimension $P_{\max}$. Using the eigenvalues of $L_0$ given in Eq.~\eqref{eq:cft_Q_eta_quantum_numbers}, we retain the auxiliary states satisfying
\begin{equation}
    \frac{Q^2}{2R^2}
    +
    |\eta|
    \leq
    P_{\max}.
    \label{eq:cyl_aux_truncation}
\end{equation}
Thus, the same cutoff restricts both the allowed $U(1)$ charges and the descendant levels. We denote by $\Pi_{\rm aux}$ the projector onto
the resulting finite auxiliary space. The numerical MPS tensors are therefore
\begin{equation}
    B_{k_u}^{(m)}
    =
    \Pi_{\rm aux}\,
    \widetilde{\mathcal U}_{\mathbb C}\,
    \overline{\mathcal W}^{\mathbb C,(m)}_{0}(k_u)\,
    \Pi_{\rm aux}.
    \label{eq:cyl_B_truncated}
\end{equation}

Although the vertex mode
$\overline{\mathcal W}^{\mathbb C}_{0}(k_u)$ in Eq.~\eqref{eq:cyl_Wbar} contains a formal sum over $r\in\mathbb Z$, the CFT truncation already restricts the set of modes that can contribute: a mode $\mathcal V_{-rN_1}$ contributes only if it has a nonzero matrix element between two auxiliary states retained by $\Pi_{\rm aux}$. Since the truncated auxiliary space is finite, only finitely many values of $r$ have nonzero matrix representations.

In the numerical implementation, the coefficients
$\widetilde C_{r,0}(k_u)$ are obtained from an auxiliary finite-$N_2$ hybrid Wannier construction. We use a centered set of $N_2$
representatives,
\begin{equation}
    -\left\lfloor\frac{N_2}{2}\right\rfloor
    \leq r \leq
    \left\lceil\frac{N_2}{2}\right\rceil-1,
\end{equation}
and choose $N_2$ sufficiently large to contain all cylinder modes
supported by the $P_{\max}$-truncated auxiliary space.

Convergence is checked by increasing $P_{\max}$ until the transfer-matrix spectrum and the observables of interest are stable within the desired accuracy.

\section{Numerical limitations of the exact MPS construction}
\label{app:numerical_instabilities}

As pointed out in Sec.~\ref{sec:numerical_cylinder}, the exact MPS construction involves a few challenges due to numerical instabilities that we detail in this appendix. The core problem is the range of the matrix elements in the MPS that once translated to the transfer matrix can go beyond the 64-bit float precision that we use for our calculations.

These numerical instabilities become visible as the conformal-dimension cutoff $P_{\max}$ is increased, since higher values of $P_{\max}$ allow contributions from increasingly large $|r|$ sectors in the MPS tensors. Although these additional terms are needed for the convergence of the MPS, their inclusion can lead to numerical instabilities in the transfer matrix. 

\subsection{Range of $r$}
\label{app:ranger}

To understand this limitation, we first determine the range of $r$ sectors accessible for a given $P_{\max}$ and cylinder circumference $N_1$. As discussed in Appendix~\ref{app:cft}, the auxiliary CFT states $\ket{Q,\eta}$ are eigenstates of the Virasoro zero mode $L_0$, with conformal dimensions given by Eq.~\eqref{eq:cft_Q_eta_quantum_numbers}. Introducing the integer label $N=Q+q/2$, corresponding to a shift of the $U(1)$ charge label used in the numerical implementation, these conformal dimensions can be expressed as in Eq.~\eqref{eq:conformal_dimension}
\begin{equation}
h_{N,\eta}=\frac{(N-q/2)^2}{2q}+|\eta|,
\qquad |\eta|=\sum_i\eta_i.
\end{equation}
A given state is retained if its conformal weight satisfies
\begin{equation}
h_{N,\eta}\leq P_{\max}+\frac{1}{2}.
\end{equation}
We refer to the auxiliary states associated with the column and row indices of an MPS tensor as the incoming and outgoing states, respectively. Their corresponding shifted charge labels are denoted by $N_{\rm in}$ and $N_{\rm out}$. For a given incoming charge $N_{\rm in}$, the truncation condition implies
\begin{equation}
0\leq|\eta_{\rm in}|
\leq P_{\max}+\frac12
-\frac{(N_{\rm in}-q/2)^2}{2q}.
\end{equation}
Since $|\eta_{\rm in}|$ is an integer, we define the maximum allowed descendant level as
\begin{equation}
\ell_{\rm in}^{\max}
=
\left\lfloor
P_{\max}+\frac12
-\frac{(N_{\rm in}-q/2)^2}{2q}
\right\rfloor,
\end{equation}
where $\lfloor x\rfloor$ denotes the greatest integer not exceeding $x$. Analogously, for the outgoing charge $N_{\rm out}$,
\begin{equation}
\ell_{\rm out}^{\max}
=
\left\lfloor
P_{\max}+\frac12
-\frac{(N_{\rm out}-q/2)^2}{2q}
\right\rfloor.
\end{equation}
The matrix elements of the occupied MPS tensor obey the selection rules in Refs.~\cite{Mong_2012,Bernevig_2013,Bernevig_2013_2,Crepel_2018}
\begin{equation}
N_{\rm out}=N_{\rm in}+q-1,\qquad|\eta_{\rm out}|=|\eta_{\rm in}|+rN_1-N_{\rm in}.
\end{equation}
For a given $r$ to be allowed by the CFT truncation, there must exist an incoming descendant level such that both the incoming and outgoing states belong to the truncated Hilbert space:
\begin{equation}
\begin{aligned}
0&\leq|\eta_{\rm in}|\leq\ell_{\rm in}^{\max},\\
0&\leq|\eta_{\rm in}|+rN_1-N_{\rm in}
\leq\ell_{\rm out}^{\max}.
\end{aligned}
\end{equation}
Combining these conditions, we obtain
\begin{equation}
-\ell_{\rm in}^{\max}\leq rN_1-N_{\rm in}\leq \ell_{\rm out}^{\max},
\end{equation}
which gives the following bounds on the allowed values of $r$:
\begin{equation}
\left\lceil\frac{N_{\rm in}-\ell_{\rm in}^{\max}}{N_1}\right\rceil\leq r\leq\left\lfloor\frac{N_{\rm in}+\ell_{\rm out}^{\max}}{N_1}\right\rfloor.
\end{equation}
Here, $\lceil x\rceil$ denotes the smallest integer greater than or equal to $x$. To determine the full range of accessible $r$ sectors, we take the union over all incoming charges compatible with the CFT truncation. For the fermionic Laughlin state with $q=3$, the minimum and maximum values of $N_{\rm in}+|\eta_{\rm out}|-|\eta_{\rm in}|$ allowed by the conformal-dimension cutoff are $-P_{\max}$ and $P_{\max}+1$, respectively. Since the selection rule requires this quantity to equal $rN_1$, we obtain
\begin{equation}
-\left\lfloor\frac{P_{\max}}{N_1}\right\rfloor\leq r\leq\left\lfloor\frac{P_{\max}+1}{N_1}\right\rfloor.
\label{app:eq:r_range_Pmax_N1}
\end{equation}
Consequently, a positive $r=r_{\max}$ sector first becomes accessible at $P_{\max}=r_{\max} N_1-1$, while the corresponding $r=-r_{\max}$ sector requires $P_{\max}=r_{\max} N_1$.

\subsection{Matrix-element magnitudes}

Having determined which $r$ sectors are accessible at a given $P_{\max}$, we now examine the magnitudes of the corresponding cylinder-tensor matrix elements of Eq.~\eqref{eq:cyl_B}.
Using the shifted-charge basis $\ket{N,\eta}$ introduced above, we write
$\widetilde{\mathcal U}_{\mathbb C}=p^{L_0+\sqrt{\nu}a_0/2}e^{-i\sqrt{\nu}\varphi_0}$ with $|p|=e^{-\gamma_{\rm cyl}^2}$ and $\gamma_{\rm cyl}^2=2\pi\tau_2/N_1^2$ (see Eq.~\eqref{eq:app_gamma_cyl}). Using the chiral-boson commutation relations introduced in Appendix~\ref{app:cft}, $e^{-i\sqrt{\nu}\varphi_0}$ lowers $N$ by one without changing $\eta$, while $p^{L_0+\sqrt{\nu}a_0/2}$ acts diagonally on the state. The empty-orbital tensor therefore has matrix elements
\begin{equation}
\bra{N',\eta'}B^{(0)}_{k_u}\ket{N,\eta}
=\delta_{N',N-1}\,\delta_{\eta',\eta}\;p^{\,\omega(N',\eta')},
\qquad
\omega(N,\eta)=\frac{(N-\frac q2)(N-\frac q2+1)}{2q}+|\eta| .
\label{app:eq:B0_element}
\end{equation}
For the occupied-orbital tensor, the selection rules of Appendix~\ref{app:ranger} select a single term of the sum over $r$ in Eq.~\eqref{eq:cyl_Wbar},
\begin{equation}
\bra{N',\eta'}B^{(1)}_{k_u}\ket{N,\eta}
=\delta_{N',N+q-1}\;
p^{\,\omega(N',\eta')}\;
e^{-i\pi\tau r^2}\;
\widetilde C_{r,0}(k_u)\;
\mathcal A_{\eta',\eta},
\qquad
rN_1=N+|\eta'|-|\eta|.
\label{app:eq:B1_element}
\end{equation}
In particular, the matrix element vanishes if $N+|\eta'|-|\eta|$ is not a multiple of $N_1$. Here $\mathcal A_{\eta',\eta}$ denotes the matrix element of the electron vertex-operator mode $\mathcal V_{-rN_1}$ between auxiliary states of charges $N$ and $N+q$, with $r$ fixed by the selection rule above~\cite{Mong_2012,Bernevig_2013}. 
Denoting by $n_j$ and $n'_j$ the multiplicities of the part $j$ in $\eta$ and $\eta'$, respectively, it factorizes as 
\begin{equation}
\mathcal A_{\eta',\eta}=\prod_{j\geq1}D^{(j)}_{n'_j,n_j},
\qquad
D^{(j)}_{n',n}
=\sum_{k=0}^{\min(n,n')}
\frac{(-1)^{n-k}\sqrt{n!\,n'!}}{k!\,(n-k)!\,(n'-k)!}
\left(\frac{q}{j}\right)^{\frac{n+n'}{2}-k},
\label{app:eq:oscillator_factor}
\end{equation}
which reduces to $\mathcal A_{\eta,\emptyset}=(-1)^{\ell(\eta)}\mathcal A_{\emptyset,\eta}=\sqrt{q^{\ell(\eta)}/\epsilon_\eta}$ when one of the two states is a primary, with $\ell(\eta)$ the number of parts of $\eta$ and $\epsilon_\eta$ defined in Eq.~\eqref{eq:cft_Q_eta_basis}. Using $|e^{-i\pi\tau r^2}|=e^{\pi\tau_2r^2}=e^{\gamma_{\rm cyl}^2(rN_1)^2/2}$, the magnitude of Eq.~\eqref{app:eq:B1_element} is
\begin{equation}
\left|\bra{N+q-1,\eta'}B^{(1)}_{k_u}\ket{N,\eta}\right|
=\exp\left\{\gamma_{\rm cyl}^2\left[\frac{(rN_1)^2}{2}-|\eta'|-\frac{(N+\frac q2-1)(N+\frac q2)}{2q}\right]\right\}
\left|\widetilde C_{r,0}(k_u)\right|\,
\left|\mathcal A_{\eta',\eta}\right| .
\label{app:eq:B1_magnitude}
\end{equation}
The three factors play different roles. The CFT matrix element $\mathcal A_{\eta',\eta}$ is independent of the geometry and of the K\"ahler potential and is at most of order one for the descendant levels considered here. The coefficients $\widetilde C_{r,0}(k_u)$ decay approximately exponentially with $|r|$ (see Fig.~\ref{fig:Ctilde_decay}). This decay cannot compensate the Gaussian growth $e^{\pi\tau_2r^2}$ of the first factor, which arises from the inverse normalization of the LLL orbital located $r$ magnetic unit cells away from the hybrid Wannier orbital.

Equations~\eqref{app:eq:B0_element}--\eqref{app:eq:B1_magnitude} hold for arbitrary $N_1$ and K\"ahler potential. 
However, the Gaussian factor $e^{\pi\tau_2r^2}$ is absent whenever $\widetilde C_{r,0}(k_u)\propto\delta_{r,0}$. This occurs for any K\"ahler potential that is invariant along the $u$ direction, $\widetilde\rho=\widetilde\rho(v)$, independently of its strength and of $N_1$. Indeed, the weight $e^{-2\widetilde\rho(v)}$ then has no Fourier component along $u$, so the normalization $I_{\mathbb C}(k_u,K_v)$ of Eq.~\eqref{eq:cyl_I} is independent of $K_v$, and the coefficients $\widetilde C_{r,0}(k_u)=\sqrt{I(k_u)}\,\delta_{r,0}$ satisfy exactly Eq.~\eqref{eq:app_diagonal_Ctilde}. Consequently, only the $r=0$ term of Eq.~\eqref{eq:cyl_Wbar} survives, regardless of the range of $r$ allowed by $P_{\max}$. The resulting tensors are those of the uniform LLL with the occupied ones rescaled by $\sqrt{I(k_u)}$ (see Eq.~\eqref{eq:app_B_diagonal}). Conversely, Fourier components of $e^{-2\widetilde\rho}$ with $G_u\neq0$ introduce a dependence of $I_{\mathbb C}(k_u,K_v)$ on $K_v$, generating nonzero-$r$ coefficients $\widetilde C_{r,0}(k_u)$.

The case $N_1=1$ is instructive. There is then a single momentum label $k_u=0$, and the sum in Eq.~\eqref{eq:cyl_Wbar} includes all integer modes $\mathcal V_{-r}$, with sectors $-P_{\max}\leq r\leq P_{\max}+1$ accessible according to Eq.~\eqref{app:eq:r_range_Pmax_N1}. Nevertheless, for a $u$-invariant K\"ahler potential, only the $r=0$ mode contributes, and the occupied tensor differs from that of the uniform LLL only by the constant factor $\sqrt{I(0)}$. For a fixed number of electrons, this constant rescaling changes only the overall normalization of the many-body state. In particular, the conventional exact MPS construction of Laughlin states in the LLL~\cite{Mong_2012,Bernevig_2013} involves only the $\mathcal V_0$ mode in the occupied tensor and does not exhibit the numerical limitation associated with nonzero-$r$ contributions discussed here.

\paragraph{Elements of order one.} The tensor elements that carry the root configuration have $r=0$ and connect primary states. For instance,
\begin{equation}
\bra{q-1,\emptyset}B^{(1)}_{k_u}\ket{0,\emptyset}=p^{\frac{q-2}{8}}\,\widetilde C_{0,0}(k_u),
\label{app:eq:B1_reference}
\end{equation}
with magnitude $e^{-\gamma_{\rm cyl}^2(q-2)/8}|\widetilde C_{0,0}(k_u)|$. More generally, since $\omega(N,\eta)\geq-1/(8q)$, the exponential prefactor for $r=0$ is bounded by $e^{\gamma_{\rm cyl}^2/(8q)}$. Thus, the magnitudes of the $r=0$ tensor elements are bounded by $e^{\gamma_{\rm cyl}^2/(8q)}|\widetilde C_{0,0}(k_u)|\,|\mathcal A_{\eta',\eta}|$, while those of $B^{(0)}_{k_u}$ are bounded by $e^{\gamma_{\rm cyl}^2/(8q)}$. In the uniform LLL, where $\widetilde C_{r,0}=\delta_{r,0}$, the potentially large Gaussian factors associated with nonzero $r$ are absent.

\paragraph{Largest elements.} To identify the matrix elements that can become large, we first maximize the exponential factor in Eq.~\eqref{app:eq:B1_magnitude} at fixed $r\neq0$. For $r<0$, the maximum occurs when the outgoing state is a primary state, $\eta'=\emptyset$, with $|\eta|=|r|N_1+N$. For $r>0$, the roles are reversed: the incoming state is a primary, $\eta=\emptyset$, with $|\eta'|=rN_1-N$. For odd $q$, the corresponding exponent is maximized at $N=-(q-1)/2$ and $N=(q+1)/2$, respectively. These configurations yield the matrix-element magnitudes
\begin{align}
M_{r<0}(k_u)&=
\exp\left\{\gamma_{\rm cyl}^2\left[\frac{(rN_1)^2}{2}+\frac{1}{8q}\right]\right\}
\left|\widetilde C_{r,0}(k_u)\right|\,
a_q\!\left(|r|N_1-\tfrac{q-1}{2}\right),
\label{app:eq:largest_negative_r}
\\
M_{r>0}(k_u)&=
\exp\left\{\gamma_{\rm cyl}^2\left[\frac{(rN_1-1)^2}{2}+\frac{1}{8q}\right]\right\}
\left|\widetilde C_{r,0}(k_u)\right|\,
a_q\!\left(rN_1-\tfrac{q+1}{2}\right),
\label{app:eq:largest_positive_r}
\end{align}
where $a_q(n)=\max_{|\eta|=n}\sqrt{q^{\ell(\eta)}/\epsilon_\eta}$ is the largest CFT matrix element connecting a primary to a descendant at level $n$. This factor remains of order one for the levels considered here. For equal $|r|$, the exponential prefactor in the positive-$r$ expression is smaller by $e^{-\gamma_{\rm cyl}^2(|r|N_1-1/2)}$. This difference arises because the outgoing state is a primary for $r<0$, whereas for $r>0$ it is a descendant with level of order $rN_1$. Since $a_q(n)$ varies slowly with $n$, a neighboring value of $N$ may give a slightly larger matrix element when $\gamma_{\rm cyl}^2$ is small, but this changes the estimates in Eqs.~\eqref{app:eq:largest_negative_r} and~\eqref{app:eq:largest_positive_r} by a factor of order one.

The states entering Eqs.~\eqref{app:eq:largest_negative_r} and~\eqref{app:eq:largest_positive_r} have maximal conformal dimensions $|r|N_1+1/(8q)$ and $rN_1-1+1/(8q)$, respectively. They are therefore precisely the states that make the sector $r$ accessible at the thresholds found in Appendix~\ref{app:ranger}: these potentially large matrix elements are allowed as soon as the corresponding sector becomes available. Since $\gamma_{\rm cyl}^2(rN_1)^2/2=\pi\tau_2r^2$ does not depend on $N_1$, the largest accessible $|r|$ determines the scale of the Gaussian factors entering the tensors, although the actual magnitudes also depend on $\widetilde C_{r,0}(k_u)$ and the CFT matrix elements. When the largest matrix elements are dominated by the most negative accessible $r$ sector, we can estimate
\begin{equation}
\max\left|B^{(1)}\right|\simeq a_q\left(r_{\max}N_1-\frac{q-1}{2}\right)\,e^{\pi\tau_2r_{\max}^2+\gamma_{\rm cyl}^2/(8q)}\,\max_{k_u}\left|\widetilde C_{-r_{\max},0}(k_u)\right|,
\qquad
r_{\max}=\left\lfloor\frac{P_{\max}}{N_1}\right\rfloor.
\label{app:eq:dynamic_range}
\end{equation}
The Gaussian factor grows rapidly with $r_{\max}$ and increases abruptly whenever $P_{\max}$ crosses a multiple of $N_1$, potentially leading to much larger tensor matrix elements.

\paragraph{Smallest elements.} The exponential factors are bounded from below by the conformal-dimension cutoff. The elements of $B^{(0)}_{k_u}$ and the exponential prefactor of the $r=0$ elements of $B^{(1)}_{k_u}$ are never smaller than approximately $e^{-\gamma_{\rm cyl}^2P_{\max}}$. Smaller nonzero elements can arise from the CFT matrix elements of Eq.~\eqref{app:eq:oscillator_factor}, which have exact zeros (e.g. $D^{(q)}_{1,1}=0$) and take values such as $\sqrt{q^n/n!}$ for $\eta=(1^n)$. The small CFT matrix elements are already present in the uniform LLL, where the construction is stable, and they play no role in the instability. The relevant separation of scales is thus illustrated by the ratio between Eq.~\eqref{app:eq:dynamic_range} and the elements of order one of Eq.~\eqref{app:eq:B1_reference}.

\subsection{Testing the numerical accuracy}

We can now apply the previous results to a concrete case. In Sec.~\ref{sec:numerical_cylinder}, we consider $N_1=6$ where numerical difficulties arise when higher-$|r|$ contributions are included. The $r=+3$ contribution first becomes accessible at $P_{\max}=17$, while both $r=\pm3$ contributions are allowed for $P_{\max}\geq 18$. The numerical difficulties associated with these contributions depend on the strength of the K\"ahler deformation $s_1$. As shown in Fig.~\ref{fig:Ctilde_decay}, increasing $s_1$ broadens the distribution of these coefficients, enhancing the contribution from higher $|r|$ sectors. For example, at $s_1=5$ and $P_{\max}=18$, the largest absolute matrix elements associated with $r=+3$ and $r=-3$ reach approximately $1.6\times10^8$ and $3.5\times10^9$, respectively. Compared with the $r=0$ matrix elements of order one, this corresponds to a separation of scales exceeding seven orders of magnitude. As such, for large values of $s_1$, numerical instabilities limit the accuracy achievable with the exact MPS, preventing us from reaching sufficiently large $P_{\max}$ to include the higher-$|r|$ contributions needed to match the numerical accuracy of iDMRG. These large matrix elements can become problematic when constructing the MPS transfer matrix, whose entries involve products of MPS matrix elements. In particular, contributions of order $10^9$ in the MPS tensors can give rise to transfer-matrix entries of order $10^{18}$. This can lead to a loss of numerical accuracy in double-precision calculations, particularly when determining the dominant eigenvalue and its associated eigenvectors, which are needed to construct the canonical MPS.

\begin{figure*}[t]
    \centering
    \includegraphics[width=\columnwidth]{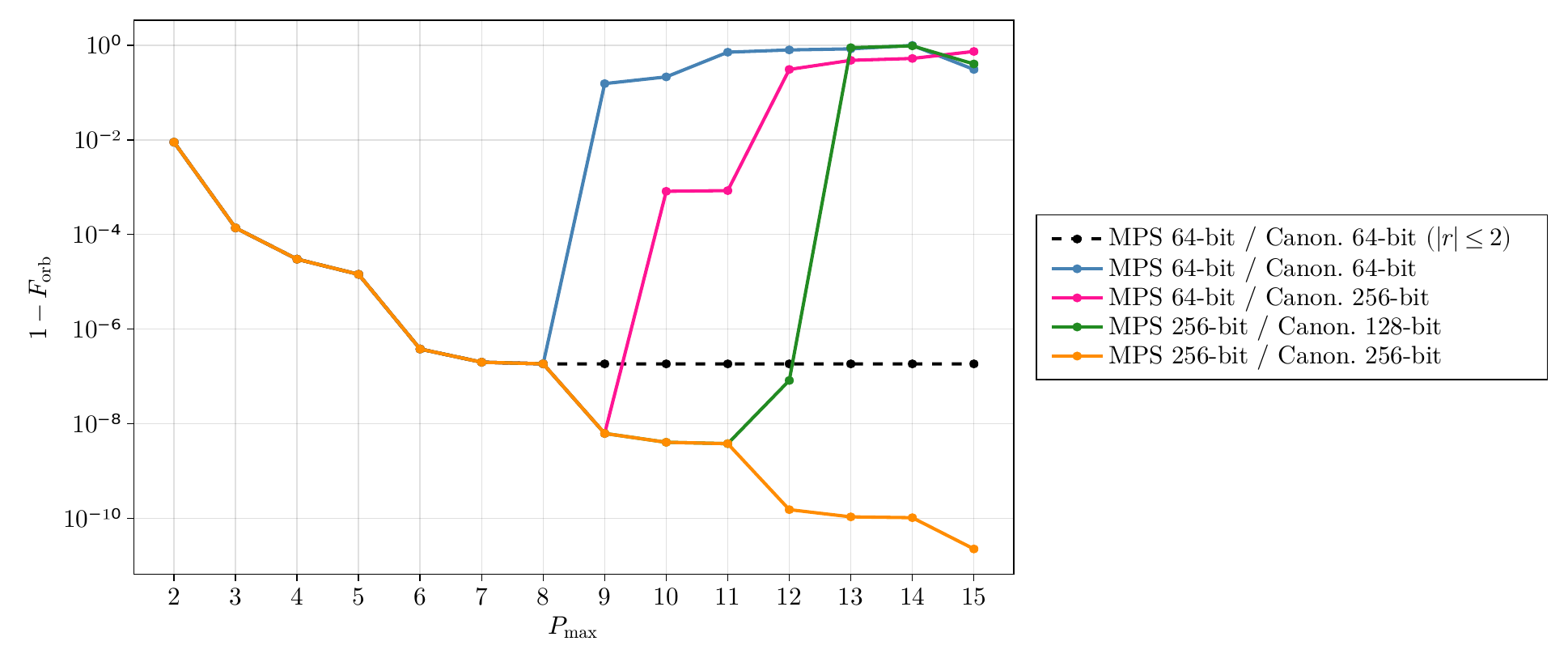}
    \caption{\textbf{Effect of numerical precision on the exact MPS overlap.}
Infidelity between the exact MPS and the iDMRG state as a function of the conformal-dimension cutoff $P_{\max}$, for $N_1=3$, $N_2=18$, and $s_1=5$, averaged over the three topological sectors. The curves compare different numerical precisions (indicated precision is for real floating point numbers) used to construct the MPS matrix elements in Python (MPS) and to perform the subsequent canonicalization in Julia (Canon.).
The blue curve uses 64-bit precision in both the Python and Julia calculations.
The pink curve uses 64-bit precision for the MPS construction and 256-bit precision for the canonicalization.
The green curve uses 256-bit precision for the MPS construction and 128-bit precision for the canonicalization.
The orange curve uses 256-bit precision for both the MPS construction and the canonicalization.
The dashed black curve uses 64-bit precision in both calculations, but retains only the contributions with $|r|\leq 2$ in the MPS construction.
The canonicalization convergence tolerance is $10^{-12}$ for the blue curve and $10^{-16}$ for the pink, green, and orange curves.
Increasing the precision in both stages postpones the numerical instabilities and allows the infidelity to reach approximately $10^{-10}$ at $P_{\max}=14$. 
    }
    \label{app:fig:high_precision}
\end{figure*}

Increasing the numerical accuracy beyond 64-bit floating-point arithmetic becomes computationally demanding when the bond dimension is large (for example, at $P_{\max}=17$, the total dimension summed over the three topological sectors reaches 7492). Since the problem occurs even at small $N_1$, we can illustrate the issue more directly using a smaller circumference. In Fig.~\ref{app:fig:high_precision}, for $N_1=3$, $N_2=18$, and $s_1=5$, we compare the overlap obtained using different numerical precisions. When we cap to $|r| \le 2$, we get the same saturation of the infidelity (around $10^{-7}$) due to the missing contributions in the exact MPS. Here, the $r=+3$ and $r=-3$ contributions first become accessible at $P_{\max}=8$ and $9$, respectively, while the $r=+4$ and $r=-4$ contributions become accessible at $P_{\max}=11$ and $12$, respectively.

The different curves in Fig.~\ref{app:fig:high_precision} allow us to distinguish two sources of numerical instability: the construction of the exact MPS matrix elements and the subsequent canonicalization involving the transfer matrix. When standard double precision is used for both calculations (blue curve), the infidelity increases at $P_{\max}=9$, due to numerical instabilities in the canonicalization arising from the large transfer-matrix elements. Increasing the precision of the canonicalization to 256 bits while retaining double precision for the MPS matrix elements (pink curve) improves the agreement, but the infidelity deteriorates again at $P_{\max}=10$, as the numerical accuracy becomes limited by the construction of the MPS tensors themselves. Using higher precision for the matrix elements and extended precision for the canonicalization (green curve) allows the infidelity to remain small up to $P_{\max}=12$, before numerical instabilities reappear at $P_{\max}=13$. Finally, using 256-bit precision for both the MPS matrix elements and the canonicalization (orange curve) allows the infidelity to decrease to approximately $10^{-10}$ at $P_{\max}=14$. These results show that increasing the numerical precision in both stages is necessary to reach larger $P_{\max}$ without the numerical instabilities encountered at lower precision.

\section{Analytical interpretation of the entanglement modulation}
\label{app:entropy_interpretation}

In this appendix, we give an analytical interpretation of the cut-dependent entanglement entropy discussed in Sec.~\ref{subsec:entanglement_entropy}. We focus on the simpler case in which the K\"ahler potential varies only along the cylinder axis, $\widetilde\rho=\widetilde\rho(v)$. In this case the hybrid Wannier transformation simplifies considerably, allowing the effect of the K\"ahler modulation on both the orbital occupations and the entanglement entropy to be followed explicitly. This simplification is special to the one-directional deformation. For a general $\widetilde\rho(u,v)$, different LLL orbitals are mixed. Nevertheless, we find numerically that the orbital occupations exhibit the same qualitative spatial modulation in the one- and two-directional cases. This suggests that the mechanism derived below remains relevant for the full K\"ahler deformation, while the additional orbital mixing changes the quantitative details.

\subsection{One-directional K\"ahler deformation and orbital occupations}
\label{app:one_directional_kaehler}

We first consider an arbitrary K\"ahler potential $\widetilde\rho(v)$. Since the weight entering the single-particle normalization,
\begin{equation}
e^{-2\widetilde\rho(v)}
=
\sum_{G_v\in\mathbb Z}
w_{G_v}e^{2\pi iG_vv},
\end{equation}
has no Fourier components along the $u$ direction, the cylinder normalization factor $I_{\mathbb C}(k_u,K_v)$ introduced in Appendix~\ref{app:sec:app_ideal_band_MPS_cylinder} becomes independent of the continuous momentum $K_v$. We therefore write $I_{\mathbb C}(k_u,K_v)\equiv I(k_u)$, with
\begin{equation}
I(k_u)
=
\sum_{G_v\in\mathbb Z}
w_{G_v}
e^{-2\pi iG_vk_u/N_1}
e^{-\pi G_v^2/(2\tau_2)} .
\label{eq:app_I_ku}
\end{equation}

The same simplification occurs in the hybrid Wannier transformation. Starting from the general inverse transformation coefficients derived in Appendix~\ref{app:Hybrid_wannier_function_ideal_band} and taking the cylinder limit discussed in Appendix~\ref{app:sec:app_ideal_band_MPS_cylinder}, the one-directional deformation gives,
\begin{equation}
    \widetilde C_{r,X_2}(k_u)
    =
    \sqrt{I(k_u)}\,\delta_{r,X_2}.
    \label{eq:app_diagonal_Ctilde}
\end{equation}
Thus each hybrid Wannier orbital is associated with a single LLL orbital, the K\"ahler deformation does not mix different values of $r$.

This has a particularly simple consequence for the cylinder MPS constructed in Appendix~\ref{app:sec:app_ideal_band_MPS_cylinder}. Using Eq.~\eqref{eq:app_diagonal_Ctilde} in the ideal-band vertex operator, the sum over CFT modes collapses to a single term. The local tensors
therefore reduce to
\begin{equation}
    B_{k_u}^{(m)}
    =
    I(k_u)^{m/2} B^{(m)},
    \qquad
    m=0,1,
    \label{eq:app_B_diagonal}
\end{equation}
where $B^{(m)}$ is the corresponding tensor of the uniform Laughlin MPS. The auxiliary-space structure is therefore unchanged, the K\"ahler deformation only multiplies the occupied component by the factor $\sqrt{I(k_u)}$.

Let $h=k_u+N_1X_2$ denote the orbital label along the cylinder and define $I_h\equiv I(k_u)$ and $\epsilon_h\equiv\log I_h=\epsilon(k_u)$, with $\epsilon(k_u)\equiv\log I(k_u)$. Equation~\eqref{eq:app_B_diagonal} then implies the following relation between the many-body states:
\begin{equation}
    \ket{\Psi_{\rm ideal}}
    \propto
    \exp\left[
        \frac{1}{2}\sum_h
        \epsilon_h\hat n_h
    \right]
    \ket{\Psi_{\rm L}},
    \label{eq:app_diagonal_manybody}
\end{equation}
where $\hat n_h$ is the occupation operator of orbital $h$. Notice that a spatially uniform $I_h$ contributes only an overall normalization at fixed particle number, so only its variation along the orbital chain changes the normalized many-body state.

Equation~\eqref{eq:app_diagonal_manybody} also gives a direct relation
between the normalization factors and the orbital occupations.
Differentiating an expectation value with respect to
$\epsilon_{h'}$ gives the exact identity
\begin{equation}
    \frac{\partial\langle\hat n_h\rangle_{I}}
         {\partial\epsilon_{h'}}
    =
    \langle\hat n_h\hat n_{h'}\rangle_{I}
    -
    \langle\hat n_h\rangle_{I}
    \langle\hat n_{h'}\rangle_{I} .
\label{eq:app_exact_density_response}
\end{equation}
Here the subscript $I$ denotes expectation values in the ideal band state. For a weak modulation around the uniform Laughlin state, this becomes
\begin{equation}
    \delta\langle\hat n_h\rangle
    =
    \sum_{h'}
    \left(
        \langle\hat n_h\hat n_{h'}\rangle_{\rm L}
        -\nu^2
    \right)
    \delta\epsilon_{h'} .
    \label{eq:app_linear_density_response}
\end{equation}
Because the reference state is translation invariant, each Fourier
component responds independently. Defining
\begin{equation}
    \chi(\kappa)
    =
    \sum_{\Delta h} e^{-i\kappa \Delta h}
    \left(
        \langle\hat n_{\Delta h}\hat n_0\rangle_{\rm L}
        -\nu^2
    \right),
    \label{eq:app_chi}
\end{equation}
we obtain
\begin{equation}
    \delta n(\kappa)=\chi(\kappa)\,\delta\epsilon(\kappa).
    \label{eq:app_fourier_response}
\end{equation}
The response coefficient is non-negative, since it may equivalently
be written as
\begin{equation}
    \chi(\kappa)
    =
    \frac{1}{N_{\mathrm{orb}}}
    \langle
        \delta\hat n_\kappa^\dagger
        \delta\hat n_\kappa
    \rangle_{\rm L}
    \geq 0,
    \label{eq:app_chi_positive}
\end{equation}
where $N_{\mathrm{orb}}$ is the number of orbitals in the one-dimensional orbital
chain.
A weak Fourier component of $\log I_h$ therefore produces an
occupation modulation with the same wavevector and, for
$\chi(\kappa)>0$, the same phase.

For the first-harmonic deformation mentioned in the main text,
\begin{equation}
    \widetilde\rho(v)
    =
    \frac{s_1}{2\pi}\cos(2\pi v),
    \label{eq:app:cossine_deformation}
\end{equation}
Eq.~\eqref{eq:app_I_ku} gives, to first order in $s_1$,
\begin{equation}
    \epsilon(k_u)
    =
    \log I(k_u)
    =
    -\frac{s_1}{\pi}
    e^{-\pi/(2\tau_2)}
    \cos\left(\frac{2\pi k_u}{N_1}\right)
    +O(s_1^2).
    \label{eq:app_lambda_cosine}
\end{equation}
Since $\epsilon_h=\epsilon(k_u)$ with $k_u=h\bmod N_1$, the corresponding occupation modulation is
\begin{equation}
    \delta\langle\hat n_{h}\rangle
    =
    -\frac{s_1}{\pi}
    e^{-\pi/(2\tau_2)}
    \chi\left(\frac{2\pi}{N_1}\right)
    \cos\left(\frac{2\pi k_u}{N_1}\right)
    +O(s_1^2).
    \label{eq:app_occupation_cosine}
\end{equation}
Thus, within linear response, the orbital occupation follows the same $k_u$ dependence as $\epsilon(k_u)=\log I(k_u)$. In the next subsection we place these quantities in the spatial ordering of the hybrid Wannier orbitals in order to compare them with the cut-dependent entanglement entropy. Although the diagonal form~\eqref{eq:app_diagonal_manybody} no longer holds for a K\"ahler potential varying in both directions, we find numerically that the same qualitative occupation modulation persists.

\subsection{Local effective-circumference interpretation}
\label{app:effective_circumference}

We now use Eq.~\eqref{eq:app_diagonal_manybody} to obtain a local interpretation of the cut dependence of the entanglement entropy. The tensor order of the infinite MPS follows the spatial ordering of the hybrid Wannier orbitals. We denote by $j\in\mathbb Z$ the position in this ordered chain and by $h(j)=k_u(j)+N_1X_2(j)$ the corresponding unwrapped hybrid Wannier label. We then define $\epsilon_j\equiv\epsilon_{h(j)}=\log I(k_u(j))$, where $k_u(j)$ is the momentum label of the $j$th orbital.
\begin{equation}
    \epsilon_j=\log I(k_u(j)),
\end{equation}
where $k_u(j)$ is the momentum label associated with the $j$th hybrid Wannier orbital.

The cut between orbitals $c$ and $c+1$ is assigned the chain coordinate
\begin{equation}
    y_c=c+\frac{1}{2}.
\end{equation}
Here $y_c$ is a coordinate along the ordered MPS chain and should not be confused with the real-space coordinate along the cylinder. To gain qualitative insight into the cut dependence of the entanglement entropy, we introduce a smooth interpolation $\epsilon(y)$ and consider its local quadratic expansion around the cut position $y_c$,
\begin{equation}
    \epsilon(j)
    \simeq
    \epsilon(y_c)
    +
    \epsilon'(y_c)(j-y_c)
    +
    \frac{1}{2}\epsilon''(y_c)(j-y_c)^2 .
    \label{eq:app_lambda_expansion}
\end{equation}
When extended over the orbital chain, the constant term is proportional to the total particle number, while the linear term is proportional to the conserved orbital momentum along the compact direction. For the Laughlin state in a fixed sector on the cylinder, these terms contribute only overall factors and can therefore be absorbed into the MPS gauge. Within the local quadratic approximation, the first term that changes the quadratic dependence on the orbital index is thus the one proportional to $\epsilon''(y_c)$.

To relate this term to the cylinder circumference, recall the Gaussian structure of the Laughlin CFT MPS on the cylinder~\cite{Mong_2012,Benoit_2019}, reviewed in Appendix~\ref{app:sec:app_ideal_band_MPS_cylinder}. We define
\begin{equation}
    \gamma_{\rm cyl}^2
    =
    \left(
        \frac{2\pi\ell_B}{L_1}
    \right)^2 .
    \label{eq:app_gamma_cyl}
\end{equation}
A normalized cylinder LLL orbital with integer orbital label $s$ contains a Gaussian normalization factor proportional to $\exp(-\gamma_{\rm cyl}^2s^2/2)$. When the Laughlin conformal block is expanded in the normalized orbital basis, the coefficient of an occupied orbital therefore contains the inverse factor $\exp(+\gamma_{\rm cyl}^2s^2/2)$. The integer cylinder-orbital label $s$ differs from the spatial chain index $j$ only by an origin and a possible reversal of orientation. Consequently, the quadratic part is $\exp(\gamma_{\rm cyl}^2j^2/2)$, the remaining terms are linear and independent of $j$ and can again be absorbed into the MPS gauge.

Combining the Gaussian factor with the quadratic term in Eq.~\eqref{eq:app_lambda_expansion} changes the coefficient of $j^2$ according to
\begin{equation}
    \gamma_{\rm eff}^2(c)
    =
    \gamma_{\rm cyl}^2
    +
    \frac{1}{2}\epsilon''(y_c).
    \label{eq:app_gamma_eff}
\end{equation}
We associate this with an effective local circumference through
\begin{equation}
    \gamma_{\rm eff}^2(c)
    =
    \left(
        \frac{2\pi\ell_B}{L_{1,\rm eff}(c)}
    \right)^2 .
\end{equation}
Expanding to first order in the deformation gives
\begin{equation}
    L_{1,\rm eff}(c)
    \simeq
    L_1
    \left[
        1-
        \frac{\epsilon''(y_c)}
             {4\gamma_{\rm cyl}^2}
    \right].
    \label{eq:app_effective_circumference}
\end{equation}

Using the area-law convention of Eq.~\eqref{eq:area_law_entropy}, the local approximation amounts to replacing the circumference by $L_{1,\rm eff}(c)$. Since $L_1=N_1\ell_1$, this gives
\begin{equation}
    S(c)
    \simeq
    \alpha N_1
    \frac{L_{1,\rm eff}(c)}{L_1}
    -\gamma .
\end{equation}
Defining $\delta S(c)$ as the cut-dependent correction relative to the uniform Laughlin value, we obtain
\begin{equation}
    \delta S(c)
    \simeq
    -\alpha N_1
    \frac{\epsilon''(y_c)}
         {4\gamma_{\rm cyl}^2}.
    \label{eq:app_entropy_curvature}
\end{equation}

For the cosine deformation of Eq.~\eqref{eq:app:cossine_deformation}, the momentum labels must first be placed in the spatial order of the hybrid Wannier orbitals. Since $k_u$ is defined modulo $N_1$, we introduce an integer lift $\bar k_u(j)$ satisfying $\bar k_u(j)=k_u(j)\ \mathrm{mod}\ N_1$, chosen to vary continuously along the ordered chain. Locally, this may be written as
\begin{equation}
    \bar k_u(j)=k_0+\sigma j,
    \qquad
    \sigma=\pm1,
\end{equation}
where $k_0$ and $\sigma$ are fixed by the spatial ordering. Using Eq.~\eqref{eq:app_lambda_cosine}, a smooth interpolation along the ordered chain is then
\begin{equation}
    \epsilon(y)
    =
    -\frac{s_1}{\pi}
    e^{-\pi/(2\tau_2)}
    \cos\left[
        \frac{2\pi}{N_1}
        (k_0+\sigma y)
    \right]
    +O(s_1^2).
    \label{eq:app_lambda_spatial}
\end{equation}
It follows immediately that
\begin{equation}
    \epsilon''(y)
    =
    -\left(\frac{2\pi}{N_1}\right)^2
    \epsilon(y)
    +O(s_1^2).
    \label{eq:app_lambda_second}
\end{equation}

For the same deformation, Eq.~\eqref{eq:app_fourier_response} gives, after placing the orbitals in their spatial order,
\begin{equation}
    \delta n_j
    \equiv
    \delta\langle\hat n_{h(j)}\rangle
    =
    \chi\left(\frac{2\pi}{N_1}\right)
    \epsilon(j)
    +O(s_1^2).
    \label{eq:app_spatial_occupation}
\end{equation}
The entropy is defined on the bonds between neighboring orbitals, rather than on the orbitals themselves. To compare the two quantities, we therefore use the same smooth interpolation introduced above and denote by
\begin{equation}
    \delta n_{\rm cut}(c)
    \equiv
    \delta n(y_c),
\end{equation}
the interpolated occupation modulation evaluated at the position of the cut.

Using Eq.~\eqref{eq:app_lambda_second}, together with Eq.~\eqref{eq:app_gamma_cyl}, $L_1=N_1\ell_1$, and $\ell_1^2\tau_2=2\pi\ell_B^2$, Eq.~\eqref{eq:app_entropy_curvature} can be related directly to the occupation modulation within the local effective-circumference approximation. Whenever the linear occupation response is nonzero, $\chi(2\pi/N_1)>0$, we obtain
\begin{equation}
    \delta S(c)
    =
    \alpha N_1
    \frac{\pi}
    {2\tau_2\,
    \chi\left(2\pi/N_1\right)}
    \delta n_{\rm cut}(c)
    +O(s_1^2).
    \label{eq:app_entropy_occupation_relation}
\end{equation}
Equation~\eqref{eq:app_chi_positive} guarantees $\chi(2\pi/N_1)\geq0$, so any nonzero response has $\chi(2\pi/N_1)>0$. The proportionality coefficient in Eq.~\eqref{eq:app_entropy_occupation_relation} is therefore positive. Within the linear-response and local effective-circumference approximations, the cut-dependent entropy and the spatially ordered orbital occupation have the same spatial phase.

For the spatial ordering used in our numerical calculation, the momentum labels decrease along the ordered chain. For the $N_1=12$ calculation considered in Fig.~\ref{fig:entropy_cylinder}(a), this corresponds to $k_0=N_1/2$ and $\sigma=-1$. Eq.~\eqref{eq:app_lambda_spatial} therefore becomes
\begin{equation}
    \epsilon(y)
    =
    \frac{s_1}{\pi}
    e^{-\pi/(2\tau_2)}
    \cos\left(\frac{2\pi y}{N_1}\right)
    +O(s_1^2).
    \label{eq:app_lambda_spatial_ordered}
\end{equation}
The modulation is therefore largest near the boundary of the chosen MPS unit cell and smallest near its center. Since the entropy is in phase with $\epsilon(y)$, this reproduces the behavior seen in Fig.~\ref{fig:entropy_cylinder}(a): the entropy is largest for the cut near the unit-cell boundary, corresponding to $c=0$ in our convention, and decreases toward the middle of the unit cell, where it reaches its minimum.

As discussed in Sec.~\ref{subsec:entanglement_entropy}, the local quadratic approximation provides a qualitative description of the spatial phase of the entropy modulation, rather than a quantitative prediction of its amplitude.

The full two-dimensional K\"ahler deformation does not obey the diagonal simplification used in this derivation. Nevertheless, we find numerically that the same qualitative spatial modulation of the orbital occupations persists in the full deformation. This suggests that the one-directional calculation captures the dominant mechanism behind the observed cut dependence, while the additional orbital mixing modifies its quantitative form.

\section{Additional results for the correlation length}\label{app:correlation_length}

\subsection{Lattice limit}\label{app:lattice_limit}

The modulation of the K\"ahler potential redistributes the weight of the
many-body wave function within each unit cell. As the first harmonic $s_1$
increases, this weight concentrates around the minima of the K\"ahler
potential~\cite{iyer2026dispersionanyonblochbands,Eslam_2025}. In the limit
$s_1\to\infty$, the electrons are pinned to these minima, which form a
lattice. For the simplest cases such as a rectangular lattice, each unit cell
contains only one site and one flux quantum. There, since the Jastrow factor
forbids double occupancy, the Laughlin state at filling $\nu=1/q$ reduces to a
state of hard-core particles on this lattice, at a filling of $1/q$ particle
per site. The continuum problem then becomes a lattice problem, for which the
plasma analogy no longer guarantees screening and the correlation length has
to be computed explicitly.

The resulting state belongs to the family of lattice Laughlin states
constructed from conformal field theory correlators in
Refs.~\cite{Nielsen_2012,Tu_2014}, which generalize the Kalmeyer--Laughlin
state~\cite{Kalmeyer_1987}. On a lattice with sites at positions $z_j$ and
occupations $n_j\in\{0,1\}$, these states read
\begin{equation}
\psi_q^{\eta}(\{n_j\}) \propto \delta_n \prod_{j<k}(z_j-z_k)^{q n_j n_k}
\prod_{j\neq l}(z_l-z_j)^{-\eta n_l},
\label{eq:lattice_laughlin}
\end{equation}
where $\delta_n$ enforces $\sum_j n_j=\eta N/q$ for $N$ sites and $\eta$ is
the number of flux quanta per site. The last factor plays the role of the
Gaussian factor of the continuum wave function, which is recovered 
, up to a
phase, in the bulk of a regular lattice. The $s_1\to\infty$ limit of the ideal band
corresponds to $\eta=1$, while the continuum Laughlin state is recovered for
$\eta\to0$, as the lattice spacing becomes small compared to the magnetic length. The effect of the lattice on these states was investigated in
Ref.~\cite{Glasser_2016}, including an estimate of the correlation length
based on correlations between nearby sites. Here we focus on $q=3$ and $\eta=1$ and obtain a more precise estimate of the correlation length by resolving the long distance behavior of the density-density correlations $g(r)$ using Monte Carlo sampling.

We consider a rectangular lattice on a cylinder, with periodic boundary conditions along direction $1$ and open boundary conditions along direction $2$. 
We denote by $a_1$ and $a_2$ the lattice spacings along the two directions,
and by $N_1$ and $N_2$ the corresponding numbers of sites. The coordinates $z_j$ entering Eq.~\eqref{eq:lattice_laughlin} are related to the cylinder coordinates $w_j$ through the conformal map of Eq.~\eqref{eq:conformal_map}, with $L_1=N_1a_1$. The equivalent magnetic length $\ell_B$ is set by the flux density alone: Each unit cell is pierced by one flux quantum, leading to
$a_1 a_2 = 2\pi\ell_B^2$. We define the aspect ratio
$\alpha=a_1/a_2$, and we restrict to $\alpha\geq1$, i.e., the short bonds are
along the cylinder axis. Note that our results do not depend on choosing $\alpha\geq1$ over $\alpha\leq1$ (for large enough systems). We sample $|\psi_{3}^{1}|^2$ using the Metropolis
algorithm, and compute the pair correlation function
\begin{equation}
g(\mathbf{r}_i-\mathbf{r}_j)=\frac{\langle n_i n_j\rangle}{\rho^2},\qquad
i\neq j,
\label{eq:lattice_gr}
\end{equation}
where $\rho=1/3$ is the density per site. To minimize finite-size effects coming 
from the two
edges of the cylinder, we only keep pairs of sites that are both at a
distance larger than $d_{\rm edge}$ from the edges. The system sizes and the
number of Monte Carlo sweeps are given in Table~\ref{tab:lattice_sizes}. The
statistical error on $g-1$, obtained from independent Markov chains, is
around $10^{-6}$.

\begin{table}
\begin{tabular}{c|c|c|c|c|c}
Geometry & $N_1\times N_2$ & $L_2/\ell_B$ & $L_1/\ell_B$ &
$d_{\rm edge}/\ell_B$ & sweeps\\
\hline
$\alpha=1$ & $36\times36$ & $90.2$ & $90.2$ & $15.0$ & $5.3\times10^{10}$\\
$\alpha=1.25$ & $36\times40$ & $89.7$ & $100.9$ & $17.9$ & $5.8\times10^{10}$\\
$\alpha=1.5$ & $36\times36$ & $73.7$ & $110.5$ & $16.4$ & $5.6\times10^{10}$\\
$\alpha=2$ & $24\times60$ & $106.3$ & $85.1$ & $21.3$ & $5.8\times10^{10}$\\
Triangular & $36\times36$ & $84.0$ & $97.0$ & $16.3$ & $5.5\times10^{10}$\\
\end{tabular}
\caption{Cylinder geometries used for the lattice Laughlin state at $q=3$
and $\eta=1$. For each lattice geometry, we give the number of sites
along the open ($N_2$) and periodic ($N_1$) directions, the length and the
perimeter of the cylinder, the width $d_{\rm edge}$ of the region discarded
at each edge and the total number of Monte Carlo sweeps. For the triangular lattice, one of the bond directions runs along the periodic direction.}
\label{tab:lattice_sizes}
\end{table}

\begin{figure*}[t]
    \centering
    \includegraphics[width=\columnwidth]{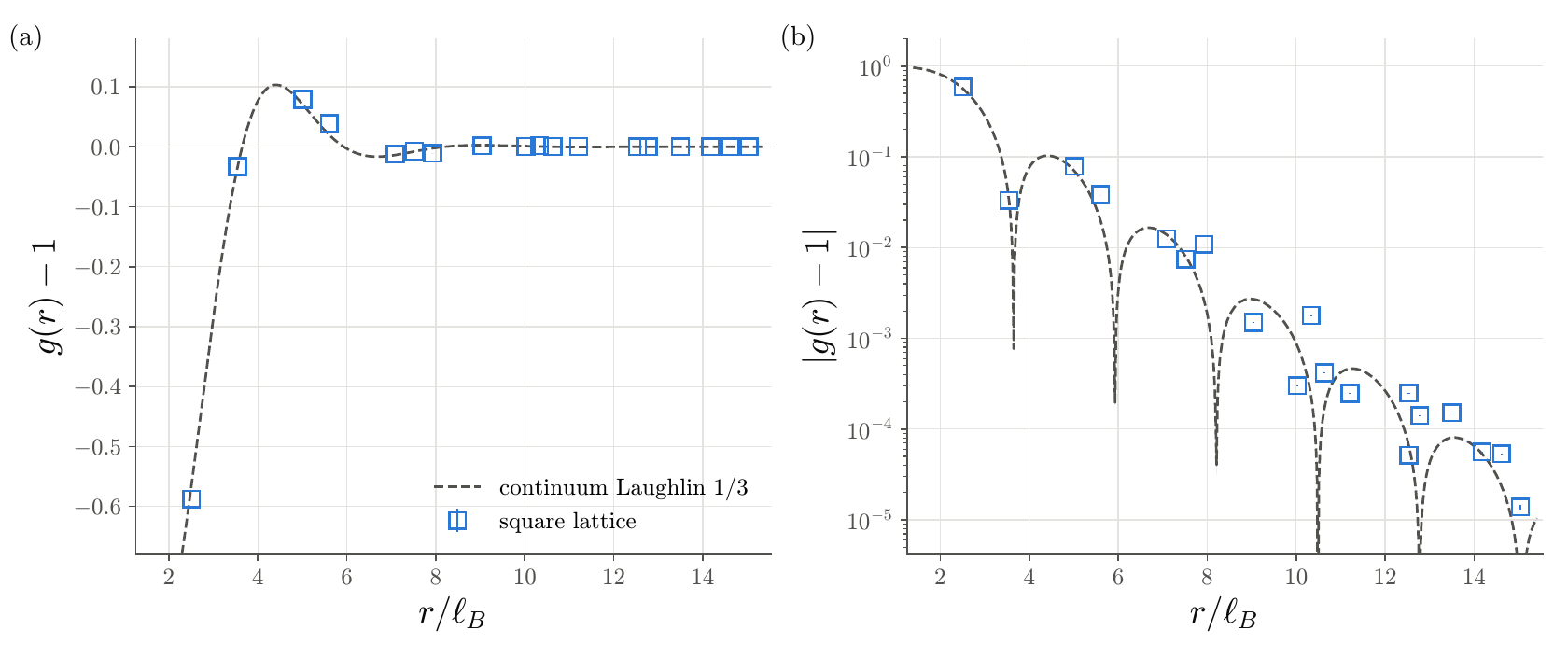}
    \caption{\textbf{Pair correlation function $g(r)-1$ for $s_1\rightarrow \infty$ on the square lattice.}
    The pair correlation function is evaluated on a square lattice on a cylinder with $N_1 \times N_2 = 36 \times 36$ sites and periodic boundary conditions along direction $1$. Panel (a) shows $g(r)-1$ and panel (b) displays $\left|g(r)-1\right|$ in log scale. Each symbol corresponds to one lattice direction. The dashed line is the pair correlation function of the Laughlin state $\nu=1/3$ in the LLL, obtained by Monte Carlo on a disk with $600$ particles and, beyond $r\simeq 9\ell_B$, from a fit to its asymptotic form. Since the lattice spacing is fixed by $a=a_1=a_2=\sqrt{2\pi}\ell_B$ (see e.g. Ref.~\cite{Liu2015}), the comparison does not involve any fitting parameter. The pair correlation is computed away from the edges of the cylinder. The error bars are smaller than the symbol size.
    }
    \label{app:fig:lattice_square}
\end{figure*}

The pair correlation function for the square lattice ($\alpha=1$) is shown in
Fig.~\ref{app:fig:lattice_square}, together with that of the continuum
Laughlin state. Through the plasma analogy, the latter is the pair
correlation function of the two-dimensional one-component plasma, whose
long-distance oscillations are well described by Eq.~\eqref{eq:asymptotic_correlations}~\cite{Levesque_2000}.

A fit of the Monte Carlo data to this form gives a wavelength
$2\pi/k=4.57\,\ell_B$ and a correlation length $\ell_{{\rm corr}}=1.380(2)\,\ell_B$, in
agreement with the value $1.381(1)\,\ell_B$ obtained from the transfer matrix
on the cylinder~\cite{Estienne2015}. The lattice results follow the
continuum ones: the correlation hole, the position and amplitude of the
oscillations and the overall exponential envelope are all reproduced without
any adjustable parameter. As opposed to the continuum, $g$ depends on the
direction of the separation and not only on its length. This is already
visible at short distance, and beyond $r\simeq10\,\ell_B$ the values along
different lattice directions are scattered around the continuum curve, while
still following its envelope. Fitting the correlations along a lattice axis to
a damped oscillation gives $\ell_{{\rm corr}}\simeq 1.2\text{--}1.3\,\ell_B$, the range reflecting
the choice of the power-law prefactor, while their decay beyond
$r=10\,\ell_B$ leads to $\ell_{{\rm corr}}=1.4(1)\,\ell_B$. Since the lattice spacing is larger than the correlation length, the correlations along a given direction fall below our statistical error after only a few sites, which prevents a more accurate determination.

\begin{figure*}[t]
    \centering
    \includegraphics[width=\columnwidth]{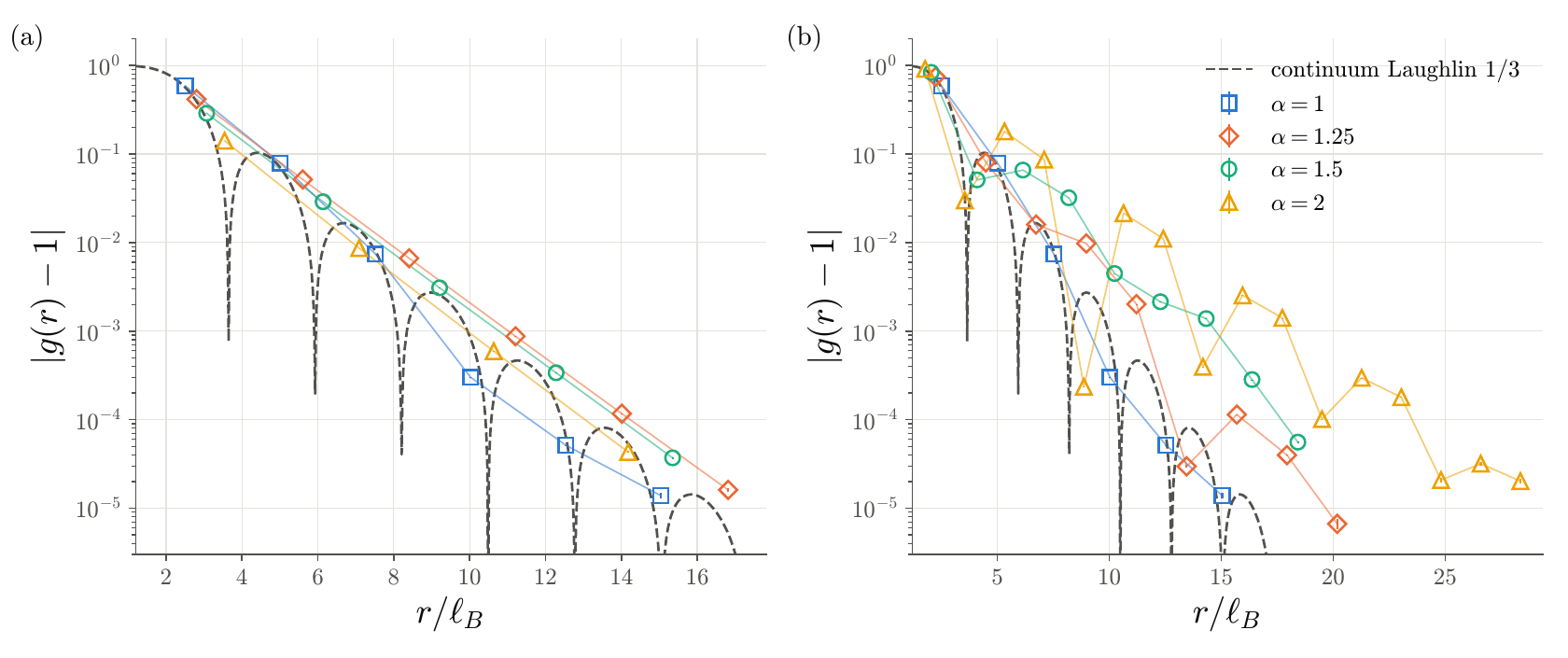}
    \caption{\textbf{Pair correlation function $\left|g(r)-1\right|$ for $s_1\rightarrow \infty$ on rectangular lattices.}
    The pair correlation function is evaluated along the two lattice axes for several aspect ratios $\alpha=a_1/a_2$, on the cylinders listed in Table~\ref{tab:lattice_sizes}. Panel (a) shows $\left|g(r)-1\right|$ along direction $1$ (long bonds) and panel (b) along direction $2$ (short bonds). For the square lattice ($\alpha=1$), the two directions are equivalent and the same data are displayed in both panels. The dashed line is the pair correlation function of the Laughlin state $\nu=1/3$ in the LLL, as in Fig.~\ref{app:fig:lattice_square}. We only show the values larger than $5\times10^{-6}$. The error bars are smaller than the symbol size and the solid lines are guides to the eye.
    }
    \label{app:fig:lattice_rectangular}
\end{figure*}

The good agreement between the continuum and the square lattice is, however, not a generic feature of lattice Laughlin states.
Indeed, as soon as we consider a rectangular
lattice with $\alpha>1$, the pair correlation function behaves in different
ways along the two directions. In Fig.~\ref{app:fig:lattice_rectangular}, we
show $g(r)$ for $\alpha=1$, $1.25$, $1.5$ and $2$ along directions $1$ and $2$. For $\alpha>1$, neither of them matches the continuum result.
Along direction $1$ (long bonds), $g(r)-1$ qualitatively agrees with the
square lattice. The period of the oscillation drifts from close to $2.5\,a_1$
at $\alpha=1$ down to $(2.0\pm0.2)\,a_1$ for $\alpha\geq1.25$. The decay
length is nevertheless close to the continuum correlation length: we find
$\ell_{{\rm corr},1}\simeq1.4(1)\,\ell_B$ for the three aspect ratios $\alpha>1$, without
any visible dependence on $\alpha$ while $a_1$ varies by $26\%$. Along the direction $2$ (short bonds), the correlations oscillate with a period that
increases with $\alpha$ ($2.78(5)\,a_2$, $2.90(2)\,a_2$ and $2.97(1)\,a_2$
for $\alpha=1.25$, $1.5$ and $2$), and decay much more slowly. For
$\alpha=1.5$ and $\alpha=2$, the decay is better captured by a pure
exponential. Discarding the power-law factor in
Eq.~\eqref{eq:asymptotic_correlations} gives $\ell_{{\rm corr},2}\simeq1.9\,\ell_B$ and
$\ell_{{\rm corr},2}\simeq2.5\,\ell_B$, respectively. For $\alpha=1.25$, we obtain
$\ell_{{\rm corr},2}\simeq 1.6\text{--}1.7\,\ell_B$ depending on the prefactor. For
completeness, we have also considered a triangular lattice, using the cylinder geometry specified in Table~\ref{tab:lattice_sizes}. There, the
correlation length is $\ell_{{\rm corr}}\simeq1.7\,\ell_B$, indicating once again that the
geometry does affect the rate of the exponential decay.  
These results demonstrate that, in the lattice limit, both the decay length and the oscillation wavelength of the Laughlin correlations depend on the lattice geometry. This contrasts with the isotropic correlations of the continuum Laughlin state in the LLL in the thermodynamic limit. The fact that the correlation length at large $s_1$ in Sec.~\ref{subsec:correlation} is close to the continuum value is therefore a geometry dependent result rather than a generic property of the ideal-band geometry.

\subsection{Correlation length for a one-directional K\"ahler deformation}
\label{app:correlation_length_1d}

\begin{figure}[t]
    \centering
    \includegraphics[width=\columnwidth]{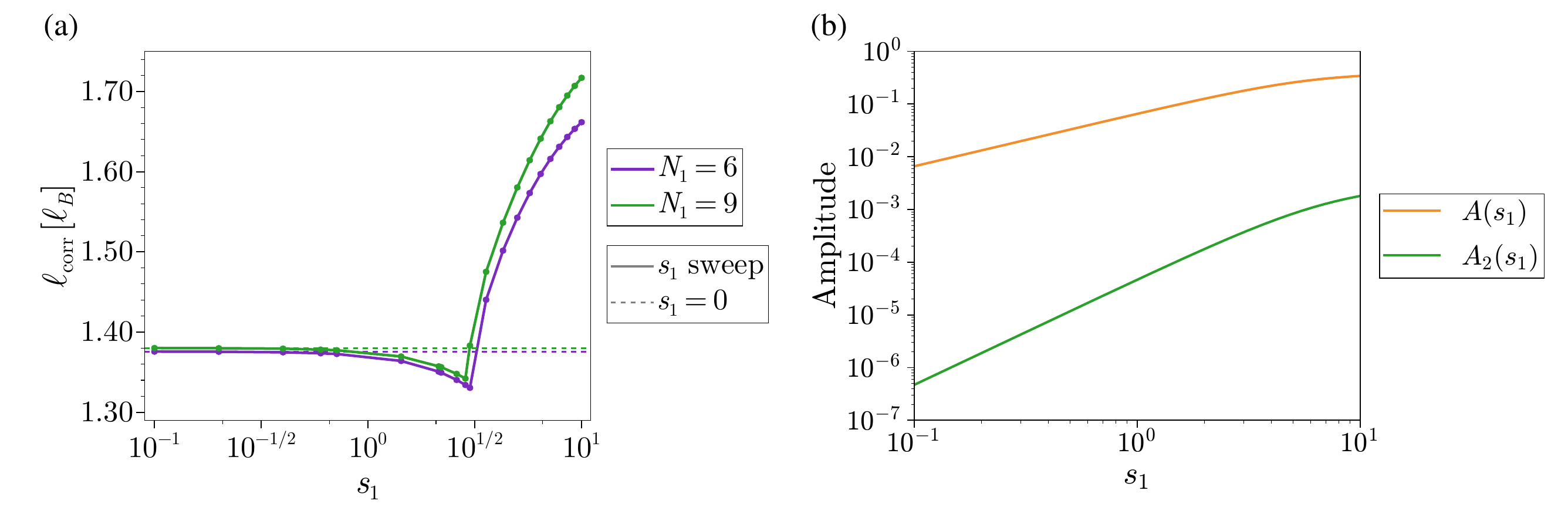}
    \caption{
\textbf{Correlation length and Fourier harmonic amplitudes for a one-directional K\"ahler deformation.}
(a) Correlation length $\ell_{\rm corr}$ extracted from the iDMRG transfer matrix using Eq.~\eqref{eq:correlation_length}, as a function of $s_1$ for $N_1=6$ and $9$ in a square unit cell. The iDMRG states are initialized from the root partitions, with a maximum bond dimension of $\chi=1000$ and a Schmidt truncation cutoff of $10^{-8}$.
(b) Amplitudes of the first and second Fourier harmonics, $A(s_1)$ and $A_2(s_1)$, as a function of $s_1$. The second harmonic is at least two orders of magnitude smaller than the first throughout the considered range of $s_1$.
}
    \label{app:fig:correlation_length_1d}
\end{figure}

Figure~\ref{app:fig:correlation_length_1d}(a) shows the correlation length obtained using iDMRG for $N_1=6$ and $9$ for the K\"ahler potential defined in Eq.~\eqref{eq:app:cossine_deformation}, which varies only along the $v$ direction. We observe the same qualitative behavior as when the K\"ahler potential varies along both the $u$ and $v$ directions (see Fig.~\ref{fig:correlation_length}): the correlation length initially decreases with increasing $s_1$, reaches a minimum, and then increases sharply, although the minimum occurs at a larger value of $s_1$. We therefore focus on this simpler case to gain analytical insight into the origin of the nonmonotonic behavior of $\ell_{\rm corr}$.

Our aim is to obtain an approximate analytical expression for $\ell_{\rm corr}(s_1)$ by performing perturbation theory around the uniform Laughlin state. As discussed below, the perturbation will be performed at the level of the Fourier coefficients of the exponential factor, thus $s_1$ does not have to be small per se. Following the discussion in Sec.~\ref{subsec:correlation}, we focus on the two subleading transfer-matrix eigenvalues $\omega_1$ and $\omega_2$ in the charge-neutral, zero-momentum sector associated with the intrinsic density oscillations of the Laughlin state. 
Away from the kink, the eigenvalues are distinct either in phase (for small $s_1$) or in magnitude (for large $s_1$) allowing for the nondegenerate perturbative approach. To capture these two cases, it is convenient to introduce
\begin{equation}
    \mathcal R=\sqrt{|\omega_1\omega_2|},
    \qquad
    \mathcal S=\frac{1}{2}
    \log\frac{|\omega_1|}{|\omega_2|},
    \label{eq:app:cl-common-splitting}
\end{equation}
where $|\omega_1| \geq |\omega_2|$. For simplicity, we consider cylinder with $\tau = i$ and circumferences for which $N_1$ is a multiple of three, so that $N_{\rm cell}=N_1$. Note that if $N_1$ is not a multiple of 3, one should use $N_{\rm cell}={\rm lcm} \left(N_1, 3\right)$ but the overall derivation follows the same key ideas. Using the definition of the correlation length $\ell_{\rm corr}$ in Eq.~\eqref{eq:correlation_length}, with the normalization $|\omega_0|=1$, we obtain
\begin{equation}
    \frac{a}{\ell_{\rm corr}}=-\log|\omega_1|
    =-\log\mathcal R-\mathcal S,
    \label{eq:app:cl-common-and-splitting}
\end{equation}
where $a=\sqrt{2\pi}\ell_B$ is the magnetic unit-cell spacing.
As long as the two eigenvalues form a complex-conjugate pair, their absolute values are identical and $\mathcal S=0$. In this regime, the correlation length is entirely determined by $\mathcal R$. Beyond coalescence, the two eigenvalues have different absolute values and $\mathcal S$ also contributes to the
correlation length. We now determine these two contributions separately.

The key to the analytical treatment below is that, whatever the value of $s_1$, the relative modulation of the normalization factors $I(k_u)$ across the magnetic unit cell remains small. This allows us to perform a perturbative expansion in the amplitude of its lowest harmonic, which dominates the higher harmonics, around the exact transfer matrix of the uniform Laughlin state. Note that no expansion in the circumference is involved, and $N_1$ enters only through the coefficients of this expansion.

\subsubsection{Normalization factors}\label{app:corr_one_d_norm_factors}

For the particular choice of the K\"ahler potential of Eq.~\eqref{eq:app:cossine_deformation}, the MPS tensors take the simple form given by Eq.~\eqref{eq:app_B_diagonal}. The Fourier coefficients of $e^{-2\widetilde{\rho}(v)}$ are given by
\begin{equation}
    w_{G_v}=(-1)^{G_v}\mathcal I_{G_v}(s_1/\pi),
\end{equation}
where $\mathcal I_n$ denotes the modified Bessel function of the first kind. Substituting these coefficients into Eq.~\eqref{eq:app_I_ku} and retaining only the first harmonic, we obtain, for $\tau=i$,
\begin{equation}
    \widehat I(k_u,s_1)
    \simeq
    1-A(s_1)\cos\left(\frac{2\pi k_u}{N_1}\right),
    \label{eq:app:correlation_length_amplitude}
\end{equation}
where
\begin{equation}
    A(s_1)=2e^{-\pi/2}
    \frac{\mathcal I_1(s_1/\pi)}
         {\mathcal I_0(s_1/\pi)},
\end{equation}
and $\widehat I(k_u,s_1)=I(k_u,s_1)/\mathcal I_0(s_1/\pi)$. As discussed in Appendix~\ref{app:one_directional_kaehler}, the orbital-independent factor $\mathcal I_0(s_1/\pi)$ can be absorbed into the normalization of the many-body wave function. The higher Fourier harmonics are strongly suppressed by the Gaussian factors in Eq.~\eqref{eq:app_I_ku}. In particular, the amplitude of the second harmonic,
\begin{equation}
    A_2(s_1)=2e^{-2\pi}
    \frac{\mathcal I_2(s_1/\pi)}
         {\mathcal I_0(s_1/\pi)},
\end{equation}
is several orders of magnitude smaller than $A(s_1)$, as shown in Fig.~\ref{app:fig:correlation_length_1d}(b). 
It is therefore convenient to use the amplitude $A(s_1)$ of the first harmonic as the perturbative parameter, rather than $s_1$ itself. 
For small $s_1$, we have
\begin{equation}
    A(s_1)=\frac{e^{-\pi/2}}{\pi}s_1+O(s_1^3),
\end{equation}
consistently with Eq.~\eqref{eq:app_lambda_cosine}. However, unlike $s_1$, $A(s_1)$ remains bounded at arbitrarily large deformations, with
\begin{equation}
    \lim_{s_1\to\infty}A(s_1)=2e^{-\pi/2}\simeq0.416.
\end{equation}
Its dependence on $s_1$ is shown in Fig.~\ref{app:fig:correlation_length_1d}(b). The fact that $A(s_1)$ remains relatively small throughout the deformation motivates a low-order perturbative expansion in $A(s_1)$ even for moderate (or large) values of $s_1$.

\subsubsection{Transfer matrix}\label{app:corr_one_d_transfer}

Using Eq.~\eqref{eq:app_B_diagonal}, the local transfer matrix $E_j(A)$ of Eq.~\eqref{eq:local_transfer_matrix} where $j=1,...,N_{\rm cell}$ (note that we make the dependence on $A$ explicit here), before normalizing the unit-cell transfer matrix, becomes, within the first-harmonic approximation,
\begin{equation}
    E_j(A) \simeq E_j(0)
    -A(s_1)\cos\left(\frac{2\pi k_u(j)}{N_1}\right)
    E_j^{(1)},
\label{eq:app:correlation_length_local_transfer}
\end{equation}
where $k_u(j)$ is the momentum label of the $j$th orbital in the spatially ordered MPS chain, $E_j(0)$ is the undeformed (i.e., $s_1=0$) local transfer matrix and $E_j^{(1)}=B_j^{(1)} \otimes \overline{B_j^{(1)}}$ is its contribution from an occupied orbital evaluated at $s_1=0$. 

We first consider the perturbative expansion of the full unit-cell transfer matrix defined in Eq.~\eqref{eq:unit_cell_transfer_matrix},
\begin{equation}
    E(A)=E_{N_{\rm cell}}\cdots E_2E_1=E(0)+A(s_1)E^{(1)}
    +A(s_1)^2E^{(2)}+O(A(s_1)^3),
\end{equation}
where $E^{(1)}$ and $E^{(2)}$ are the first- and second-order perturbative corrections to the unit-cell transfer matrix. Using Eq.~\eqref{eq:app:correlation_length_local_transfer}, we obtain
\begin{equation}
    E^{(1)}
    =-\sum_{j=1}^{N_{\rm cell}} \cos\left(\frac{2\pi k_u(j)}{N_1}\right)
     E_{N_{\rm cell}}(0)\cdots E_{j+1}(0)
    E_j^{(1)}
    E_{j-1}(0)\cdots E_1(0),
    \label{eq:app_transfer_first_order}
\end{equation}
and
\begin{align}
    E^{(2)}
    =\sum_{1\leq i<j\leq N_{\rm cell}}
    \cos\left(\frac{2\pi k_u(i)}{N_1}\right)
    \cos\left(\frac{2\pi k_u(j)}{N_1}\right)
    E_{N_{\rm cell}}(0)\cdots E_{j+1}(0)
    E_j^{(1)}
    E_{j-1}(0)\cdots E_{i+1}(0)
    E_i^{(1)}
    E_{i-1}(0)\cdots E_1(0).
    \label{eq:app_transfer_second_order}
\end{align}
Although the local transfer matrices are linear in $A(s_1)$ within the first-harmonic approximation, their product generates higher-order contributions. As can be seen from Fig.~\ref{app:fig:correlation_length_1d}(b), the second-harmonic amplitude $A_2(s_1)$ remains small compared to $A(s_1)^2$, which justifies the above second-order expansion.
At filling $\nu=1/3$, the undeformed Laughlin MPS is periodic under translations by three orbitals, up to a gauge transformation. The K\"ahler modulation preserves the periodicity of $N_{\rm cell}$ orbitals. As mentioned previously, we focus on the simpler case where $N_1$ is a multiple of three, so that $N_{\rm cell}=N_1=3M$. We write the orbital index as $j=3p+r$, with $p=0,\ldots,M-1$ and $r=1,2,3$. We define the right and left eigenvectors of the three-orbital transfer matrix at $s_1=0$ through
\begin{align}
    E_{3p+3}(0)E_{3p+2}(0)E_{3p+1}(0)
    |R_\alpha\rangle
    &=\mu_\alpha|R_\alpha\rangle,\\
    \langle L_\alpha|
    E_{3p+3}(0)E_{3p+2}(0)E_{3p+1}(0)
    &=\mu_\alpha\langle L_\alpha|,
\end{align}
with the biorthogonal normalization $\langle L_\alpha|R_\beta\rangle=\delta_{\alpha\beta}$. By the three-orbital periodicity, these relations are independent of $p$. Consequently, $|R_\alpha\rangle$ and $\langle L_\alpha|$ are also eigenvectors of the full undeformed unit-cell transfer matrix $E(0)$, with eigenvalues $\Lambda_\alpha(0)=\mu_\alpha^M$. The first-order correction to an isolated, nondegenerate eigenvalue of $E(0)$ is given by
\begin{equation}
    \Lambda_\alpha^{(1)}
    =\langle L_\alpha|E^{(1)}|R_\alpha\rangle.
\end{equation}
Splitting the sum in Eq.~\eqref{eq:app_transfer_first_order} according to $j=3p+r$ and using the above eigenvalue relations, we obtain
\begin{equation}
    \Lambda_\alpha^{(1)}
    =-\mu_\alpha^{M-1}
    \sum_{r=1}^{3}
    \langle L_\alpha|F_r|R_\alpha\rangle
    \sum_{p=0}^{M-1}
    \cos\left(\frac{2\pi k_u(3p+r)}{N_1}\right),
\end{equation}
where
\begin{equation}
    F_r=
    \begin{cases}
        E_3(0)E_2(0)E_1^{(1)}, & r=1,\\
        E_3(0)E_2^{(1)}E_1(0), & r=2,\\
        E_3^{(1)}E_2(0)E_1(0), & r=3.
    \end{cases}
\end{equation}
By the three-orbital periodicity, the matrix elements $\langle L_\alpha|F_r|R_\alpha\rangle$ are independent of $p$. Since $k_u(3p+r)=k_u(r)\pm 3p$ modulo $N_1$ and $N_1=3M$, we have
\begin{equation}
    \sum_{p=0}^{M-1}
    \cos\left(\frac{2\pi k_u(3p+r)}{N_1}\right)=0
\end{equation}
for each $r$ when $M>1$, which follows from the sum over the $M$th roots of unity. Consequently, for $N_1>3$, the first-order eigenvalue correction vanishes, $\Lambda_\alpha^{(1)}=0$. For $N_1=3$, the sum over $p$ contains only one term and the above cancellation does not occur. The first-order eigenvalue correction is therefore generically nonzero.

For $N_1>3$, we thus obtain the following expression for the eigenvalues $\Lambda_\alpha(A)$ of $E(A)$
\begin{equation}
    \Lambda_\alpha(A)
    =
    \Lambda_\alpha(0)
    +A(s_1)^2\Lambda_\alpha^{(2)}
    +O(A(s_1)^3).
\end{equation}
The second-order correction $\Lambda_\alpha^{(2)}$ includes both the contribution from $E^{(2)}$ and the contribution from the off-diagonal matrix elements of $E^{(1)}$, which in general do not vanish.
The normalized eigenvalues are consequently given by
\begin{equation}
    \omega_\alpha(A)
    =
    \frac{\Lambda_\alpha(A)}{\Lambda_0(A)}
    =
    \omega_\alpha(0)
    \left[
        1+A(s_1)^2(\beta_\alpha-\beta_0)+O(A(s_1)^3)
    \right],
\end{equation}
where
\begin{equation}
    \beta_\alpha=
    \frac{\Lambda_\alpha^{(2)}}{\Lambda_\alpha(0)}.
\end{equation}

\subsubsection{Corrections to the correlation length}\label{app:corr_one_d_corrections}

We now use the perturbative expansion derived above to determine the two contributions to the correlation length in Eq.~\eqref{eq:app:cl-common-and-splitting}. We first consider $\mathcal R$, which describes the common evolution of the two eigenvalue moduli. Using its definition in Eq.~\eqref{eq:app:cl-common-splitting} and the fact that $\omega_1(A) \omega_2(A)$ is real and positive for all $s_1$, we obtain
\begin{equation}
    -\log\mathcal R(A)
    =-\frac{1}{2}
    \left(
        \log|\omega_1(A)|
        +\log|\omega_2(A)|
    \right)
    =-\log\mathcal R(0)+CA(s_1)^2+O(A(s_1)^3),
\end{equation}
with
\begin{equation}
    C=\operatorname{Re}
    \left(
        \beta_0-\frac{\beta_1+\beta_2}{2}
    \right).
\end{equation}
Using the complex-conjugate relation between the two eigenvalues before coalescence, we have $\beta_2=\overline{\beta_1}$, so that the above expression simplifies to $C=\operatorname{Re}(\beta_0-\beta_1)$. 
Although the individual eigenvalues generally become nonanalytic at coalescence, their product remains analytic, provided that the pair remains isolated from the rest of the transfer-matrix spectrum. Consequently, $-\log\mathcal R$ evolves smoothly through coalescence as long as neither eigenvalue vanishes. Since $A(s_1)$ remains relatively small throughout the deformation, we approximate this contribution by retaining its quadratic term both before and after coalescence. Equation~\eqref{eq:app:cl-common-and-splitting} therefore takes the form
\begin{equation}
    \frac{a}{\ell_{\rm corr}(s_1)}
    \simeq
    \frac{a}{\ell_{\rm corr}(0)}
    +CA(s_1)^2-\mathcal S.
    \label{eq:app:cl-quadratic-and-splitting}
\end{equation}
The initial decrease of the correlation length with increasing $s_1$, observed in Fig.~\ref{app:fig:correlation_length_1d}(a), is consistent with a positive value of $C$.

Unlike $\mathcal R$, the splitting $\mathcal S$ develops a nonanalytic dependence on $A(s_1)$ at coalescence. It vanishes as long as the eigenvalues form a complex-conjugate pair and becomes nonzero when they split along the real axis. To describe this behavior, we must identify a quantity that remains analytic through coalescence and from which $\mathcal S$ can be obtained in both regimes. As discussed in Sec.~\ref{subsec:correlation}, at $s_1=0$, the phases of $\omega_1$ and $\omega_2$ are given by $\pm k_0a$ modulo $2\pi$, where $k_0$ is the wavevector of the intrinsic density oscillations of the Laughlin state at the considered circumference. Measuring the phase deviations with respect to $\pi$, as illustrated in Fig.~\ref{fig:transfer_spectrum}(a), we write
\begin{equation}
    \arg\omega_{1,2}(0)=\pi\mp\delta,
    \qquad
    \delta=|k_0a-\pi|,
    \label{eq:app:omega_argument}
\end{equation}
where $\delta$ measures the deviation from the commensurate wavevector $\pi/a$, for which the oscillation wavelength is $2a$. Since the two eigenvalues approach and coalesce on the negative real axis, we introduce
\begin{equation}
    \mathcal D(A)
    =
    \frac{1}{4}
    \left[
        \log(-\omega_1(A))
        -\log(-\omega_2(A))
    \right]^2,
    \label{eq:app:cl_discriminant}
\end{equation}
where the minus sign allows us to choose a common branch of the logarithm that is analytic in the vicinity of coalescence. Before coalescence, the two eigenvalues have identical absolute values and the difference between their logarithms is purely imaginary. Consequently, $\mathcal D(A)$ is negative. After coalescence, the two eigenvalues are real and negative, and the difference between their logarithms is real. In this regime, $\mathcal D(A)=\mathcal S^2$. Both regimes can therefore be described by
\begin{equation}
    \mathcal S=\operatorname{Re}\sqrt{\mathcal D(A)}.
\end{equation}
Like the product of the two eigenvalues, $\mathcal D$ is a symmetric analytic function of the pair and therefore remains analytic through coalescence, provided that the pair remains isolated from the rest of the transfer-matrix spectrum and that the logarithms remain well defined on the chosen branch. We can therefore follow the same strategy as for $\mathcal R$ and expand $\mathcal D$ to quadratic order in $A(s_1)$, while retaining the square-root dependence of $\mathcal S$.

Using the phase convention of Eq.~\eqref{eq:app:omega_argument}, for which $\log(-\omega_1(0))$ has a negative imaginary part, the perturbative expansion of the difference between the two logarithms gives
\begin{equation}
    \frac{1}{2}
    \left[
        \log(-\omega_1(A))
        -\log(-\omega_2(A))
    \right]
    =-i\delta
    +\frac{A(s_1)^2}{2}(\beta_1-\beta_2)
    +O(A(s_1)^3).
\end{equation}
Substituting this expansion into Eq.~\eqref{eq:app:cl_discriminant}, we obtain
\begin{equation}
    \mathcal D(A)
    =
    -\delta^2+K^2A(s_1)^2+O(A(s_1)^3),
\end{equation}
where
\begin{equation}
    K^2
    =
    -i\delta(\beta_1-\beta_2)
    =
    \delta\operatorname{Im}(\beta_1-\beta_2).
\end{equation}
The last equality follows from the reality of
$\mathcal D$, which implies that $\beta_1-\beta_2$ is purely imaginary. Since $A(s_1)$ remains relatively small throughout the deformation, we retain the quadratic contribution to $\mathcal D$ without expanding the square root. We thus obtain
\begin{equation}
    \mathcal S
    \simeq
    \operatorname{Re}\sqrt{K^2A(s_1)^2-\delta^2}.
    \label{eq:app:correlation_length_splitting}
\end{equation}
A positive value of $K^2$ describes the approach of the two eigenvalues towards the negative real axis. Beyond coalescence, the square root becomes real and describes the splitting of their absolute values. Substituting Eq.~\eqref{eq:app:correlation_length_splitting} into Eq.~\eqref{eq:app:cl-quadratic-and-splitting}, we obtain
\begin{equation}
    \frac{a}{\ell_{\rm corr}(s_1)}
    \simeq
    \frac{a}{\ell_{\rm corr}(0)}
    +CA(s_1)^2
    -\operatorname{Re}
    \sqrt{K^2A(s_1)^2-\delta^2},
    \label{eq:app:correlation_length_1d_analytical}
\end{equation}
where $C$, $K$ and $\delta$ depend on the cylinder circumference $N_1$. We assume that these coefficients converge to finite values in the limit $N_1\to\infty$. The quadratic contribution accounts, for $C>0$, for the initial decrease of the correlation length, while the square-root contribution accounts for its sharp increase beyond coalescence. Their competition thus provides an analytical description of the mechanism discussed in Sec.~\ref{subsec:correlation}. Although the amplitude $A(s_1)$ remains bounded for arbitrarily large $s_1$, the accuracy of this approximation is limited by the higher-order corrections neglected in the perturbative expansion. Moreover, the derivation assumes that the same pair of eigenvalues continues to determine the correlation length.

\subsubsection{Locking and commensuration}
\label{app:corr_one_d_locking}

The discriminant $\mathcal D$ introduced in Eq.~\eqref{eq:app:cl_discriminant} also provides, in the one-directional case, an analytical description of the incommensurate-to-commensurate crossover discussed in Sec.~\ref{subsec:correlation}. Using the phase convention of Eq.~\eqref{eq:app:omega_argument}, before coalescence the phases of the two transfer-matrix eigenvalues are given, within the quadratic approximation, by 
\begin{equation}
    \arg\omega_{1,2}(A)
    \simeq \pi\mp\sqrt{\delta^2-K^2A(s_1)^2}
    \quad (\mathrm{mod}\ 2\pi).
\end{equation}
Since the oscillation wavevector is related to the phase of the transfer-matrix eigenvalue by $ka=\arg\omega$ modulo $2\pi$, the two eigenvalues coalesce when $KA(s_1)=\delta$ within this approximation, at which point the incommensurability $\sqrt{\delta^2-K^2A(s_1)^2}$ vanishes and the oscillation wavevector locks to $\pi/a$. Beyond coalescence, both eigenvalues are real and negative, so that
\begin{equation}
    \arg\omega_{1,2}(A)
    =\pi \quad (\mathrm{mod}\ 2\pi).
\end{equation}
The corresponding oscillation wavelength $2\pi/k=2a$ is therefore exactly twice the magnetic unit-cell spacing, and the leading density correlations alternate in sign between successive magnetic unit cells.

The locking of the oscillation wavevector and the sharp increase of the correlation length thus have a common origin in the coalescence of the two transfer-matrix eigenvalues. Before coalescence, the imaginary part of $\sqrt{\mathcal D}$ determines the deviation of the oscillation wavevector from its commensurate value in units of $1/a$, while after coalescence, its real part determines the splitting of the eigenvalue moduli. The same square-root nonanalyticity therefore governs both the incommensurate-to-commensurate crossover and the sharp increase of the correlation length.

\end{document}